\documentclass[a4paper, 11pt]{article}
\usepackage{subcaption}
\usepackage{physics}
\usepackage{heppub}
\pdfoutput=1
\usepackage{slashed}

\newcommand{\rescalethreeplots}{0.33\textwidth}

\newcommand{\ord}[1]{\mathcal{O}(#1)}

\newcommand{\Ddelta}[2][]{\delta^{#1}\!\left(#2\right)}
\newcommand{\s}[1]{\slashed #1}
\DeclareMathOperator*{\argmax}{arg\, max}
\DeclareMathOperator*{\argmin}{arg\, min}
\newcommand{\smallparallel}{%
    {\mathrel{\vcenter{\hbox{\scalebox{1}[0.55]{$\parallel$}}}}}%
}
\newcommand{\spar}{\smallparallel}
\newcommand{\vmu}{{\vphantom{\mu}}}

\newcommand{\df}{\mathrm{d}}
\newcommand{\img}{\mathrm{i}}

\renewcommand{\O}{\mathcal{O}}
\newcommand{\M}{\mathcal{M}}
\renewcommand{\L}{\mathcal{L}}

\newcommand{\calF}{\mathcal{F}}
\newcommand{\cP}{\mathcal{P}}

\newcommand{\GeV}{\, \mathrm{GeV}}
\newcommand{\TeV}{\, \mathrm{TeV}}

\newcommand{\nn}{\nonumber}

\renewcommand{\L}{\mathcal{L}}

\newcommand{\Ecm}{E_\mathrm{cm}}

\newcommand{\born}{\mathrm{born}}
\renewcommand{\real}{\mathrm{real}}
\newcommand{\virt}{\mathrm{virt}}
\newcommand{\nonf}{\mathrm{nonf}}

\newcommand{\incl}{\mathrm{incl}}

\newcommand{\pythia}{{\textsc{Pythia}}}
\newcommand{\photos}{{\textsc{Photos}}}
\newcommand{\winhac}{{\textsc{Winhac}}}
\newcommand{\horace}{{\textsc{Horace}}}
\newcommand{\kkmchh}{{\textsc{KKMC-hh}}}

\title{\boldmath
Born-Projected Leptons and Angular Decomposition in Drell-Yan Beyond Leading
Order Electroweak
}

\author{Roger Balsach,}
\emailAdd{roger.balsach@desy.de}

\author{Giulia Marinelli}
\emailAdd{giulia.marinelli@desy.de}

\author{and Frank J.~Tackmann}
\emailAdd{frank.tackmann@desy.de}

\affiliation{%
Deutsches Elektronen-Synchrotron DESY, Notkestr. 85, 22607 Hamburg, Germany%
}

\abstract{%
We set up a framework to combine QCD and electroweak (EW) corrections to systematically
achieve the highest possible precision for the Drell-Yan process.
It allows combining high-precision resummed QCD predictions for the production
with the highest available EW corrections to production and decay. Its key
ingredients are the well-known EW pole approximation as well as
the concept of Born-projected leptons, which
we discuss and study in detail. Born-projected leptons are theoretically well-defined
pseudo-observables, which can serve as drop-in replacements for the ``MC-Born''
leptons currently used in experimental analyses.
They admit, also beyond LO EW decays, a LO-like angular decomposition,
which is an essential ingredient in high-precision analyses of
Drell-Yan, including determinations of the $W$-boson mass
and weak mixing angle.
They avoid the large enhancement of QED FSR corrections to leptonic
observables present for bare and dressed leptons. In particular, they preserve
the lineshape and transverse-momentum spectrum of the resonance.
The associated angular coefficients receive well-defined QED FSR corrections that are
small and calculable at fixed order. To illustrate this,
we explicitly calculate them analytically to NLO.
}

\date{December 9, 2026}

\preprint{\vbox{%
\hbox{DESY-26-119}}
}

\begin{document}

\maketitle

\section{Introduction}
\label{sec:intro}

Differential measurements of leptonic observables in neutral and charged-current
Drell-Yan, $p p \, {\to} \, Z/\gamma^* \, {\to} \,\, \ell \ell$ and
$p p \, {\to} \, W \, {\to} \,\, \ell \nu$, are a
cornerstone of the LHC electroweak precision program, having reached sub-percent
precision~\cite{Aad:2011fp, Aad:2012wfa, Aad:2014xaa, Aad:2015auj, Aad:2015uau,
Aad:2016izn, Aaboud:2017ffb, Aad:2019wmn, ATLAS:2023lsr, ATLAS:2024nrd,
ATLAS:2025mlt, Chatrchyan:2011wt, Khachatryan:2015oaa, Khachatryan:2015paa,
Khachatryan:2016nbe, Sirunyan:2017igm, Sirunyan:2019bzr, CMS:2024lrd,
LHCb:2015mad, LHCb:2016fbk, LHCb:2025msn, LHCb:2026biq}.
They are the key inputs for precision determinations of the $W$-boson mass and
width~\cite{Aaboud:2017svj, LHCb:2021bjt, CDF:2022hxs, ATLAS:2024erm, CMS:2024lrd, LHCb:2025msn},
the weak mixing angle~\cite{Aad:2015uau, Sirunyan:2018swq, LHCb:2024ygc}, and
the strong coupling constant~\cite{Camarda:2022qdg, ATLAS:2023lhg, Cridge:2025wwo}.
For this purpose, a precise and detailed
understanding of the required theoretical predictions is absolutely essential
at the current and future experimental precision. Hence, precision measurements
also serve a dual purpose as crucial benchmarks for stress-testing theoretical
predictions and to constrain relevant nonperturbative QCD parameters.
Since the vast majority of events are produced at invariant masses
near the resonance and small transverse momentum, these phase-space regions are
of particular importance.

A common and useful physical picture for the Drell-Yan process is as
separate subprocesses for the production of a color-singlet vector boson
and its subsequent decay.
At leading order this separation is exact, and due to the different nature of
initial and final states, it also holds to good
approximation for higher-order corrections.

Large QCD corrections arise exclusively from the production process, which is
typically the focus of QCD calculations, either in the strict
on-shell limit or including off-shell effects with a LO EW decay.
The inclusive and differential Drell-Yan production cross sections have been
computed up to N$^3$LO~\cite{%
    Altarelli:1979ub, Hamberg:1990np,
    Anastasiou:2003ds, Melnikov:2006kv, Catani:2009sm, Catani:2010en,
    Duhr:2020seh, Duhr:2020sdp, Chen:2021vtu, Duhr:2021vwj,
    Chen:2022cgv, Chen:2022lwc,
    Neumann:2022lft, Baglio:2022wzu, Campbell:2023lcy%
}.
QCD corrections to the initial state are dominated by soft
and collinear initial-state radiation (ISR), which give the vector boson a small
recoil and determine the shape of its transverse momentum spectrum. Their resummation
to very high precision (N$^4$LL) has been achieved and studied by many groups~\cite{Billis:2021ecs, Re:2021con, Ju:2021lah, Chen:2022cgv, Neumann:2022lft, Camarda:2023dqn, Moos:2023yfa, Piloneta:2024aac, Billis:2024dqq}.

The NLO (and partial higher-order)
EW corrections for both charged and neutral-current Drell-Yan have been calculated a long time
ago~\cite{Baur:1998kt, Dittmaier:2001ay, Baur:2004ig, Arbuzov:2005dd, CarloniCalame:2006zq,
Baur:2001ze, Zykunov:2005tc, CarloniCalame:2007cd, Arbuzov:2007db, Dittmaier:2009cr}.
The dominant EW corrections are due to QED final-state radiation (FSR)
to the $V$ decay process. These are often
included in experimental analyses via dedicated programs, which also account for the
dominant effects from multiple photon emissions beyond NLO,
such as \photos~\cite{Barberio:1993qi, Golonka:2005pn, Davidson:2010ew},
\winhac~\cite{Placzek:2003zg}, \horace~\cite{CarloniCalame:2003ux, CarloniCalame:2006zq, CarloniCalame:2007cd},
or \kkmchh~\cite{Jadach:2016zsp, Jadach:2017sqv}.
Due to this dominance of QED FSR corrections, by far the dominant mixed
QCD$\times$EW corrections stem from the product of QCD corrections to the
production process and EW corrections to the decay process~\cite{Dittmaier:2015rxo, Dittmaier:2024row},
followed by genuinely mixed corrections to the production process, which have been
computed at fixed $\ord{\alpha_s \alpha}$~\cite{deFlorian:2018wcj, Delto:2019ewv, Bonciani:2016wya, Bonciani:2019nuy, Bonciani:2020tvf, Bonciani:2021iis, Cieri:2020ikq, Buccioni:2020cfi, Behring:2020cqi}. The remaining
nonfactorizable corrections are also known in some cases~\cite{Dittmaier:2020vra, Dittmaier:2014qza, Bonciani:2021zzf, Armadillo:2022bgm, Buccioni:2022kgy, Armadillo:2024nwk, Armadillo:2024ncf}. They tend to be numerically small for various reasons and are phenomenologically not relevant in the vicinity of the resonance ~\cite{Dittmaier:2015rxo, Bonciani:2021zzf, Dittmaier:2024row}.

Several programs exist that combine NLO QCD and EW corrections and also with
parton-shower resummation, e.g.,~\cite{Bondarenko:2022mbi, Placzek:2003zg, Barze:2012tt, Barze:2013fru, Chiesa:2024qzd, Belloni:2026vnv, Flower:2026lui}.
Combining the available high-order QCD resummations with EW corrections has been
carried out primarily for the production process and QED ISR corrections~\cite{Cieri:2018sfk, Bacchetta:2018dcq, Billis:2019evv, Autieri:2023xme, Autieri:2025tho}, where it is conceptually straightforward.
A first step toward a more complete inclusion of EW corrections, including QED FSR,
was recently taken in \refcite{Buonocore:2024xmy}.

On the experimental side, in high-precision analyses of $W$ and $Z$
production, it is absolutely mandatory to account for both QCD corrections to
the production and QED FSR corrections to the decay including
beyond-NLO effects from multiple photon emissions. In practice, this means the
theoretical modeling currently has to rely on a separate treatment of
production and decay. Typically, the production is modelled by QCD tools
including resummation and fixed-order corrections at the highest available order
with a LO EW decay. The Monte Carlo (MC) ``Born leptons'' of the QCD model are
then passed to dedicated programs like \photos\ to model the decay including QED
FSR corrections. Often, the associated MC-Born leptons then also serve as the
truth layer at which the measurements are reported and further interpreted. In
effect,
the QED FSR corrections (as modelled e.g.\ by \photos) are ``removed''
by the measurement. This is the case for any measurements relying on the angular
decomposition of the LO EW decay. This includes all explicit measurements of the
corresponding angular coefficients in $W$ and $Z$ production as well as their subsequent
interpretations, such as the determination of the weak mixing angle from the
$A_4$ coefficient or the measurements of the inclusive (nonfiducial) $p_T^W$ and
$p_T^Z$ spectra.

The angular decomposition encodes the spin correlations between production and
decay and therefore plays a key role in the theoretical modelling in
high-precision analyses, including in particular $W$-mass measurements. While
the associated angular coefficients are known to NNLO in
QCD~\cite{Collins:1977iv, Lam:1978pu, Hagiwara:1984hi, Korner:1990im,
Mirkes:1992hu, Mirkes:1994eb, Gauld:2017tww, Lyubovitskij:2024civ,
Camarda:2026kdu} and also including EW
corrections~\cite{Frederix:2020nyw, Pellen:2022fom}, a critical issue remains,
namely that the angular decomposition naively does not hold beyond LO EW.

To achieve a complete description of the Drell-Yan process at the highest
possible precision, an important open problem is thus to combine QCD resummed
predictions, angular correlations, and EW corrections at the highest available
precision. One of our goals in this paper is to set up a framework for
systematically doing so.

The physical picture of production times decay can be formalized by separating
the cross section into
a production-decay factorized part and a remaining nonfactorizable part,
schematically,
\begin{equation} \label{eq:schematic}
\sigma = W \otimes L + \sigma_\nonf
\,.\end{equation}
Here, the hadronic and leptonic tensors $W$ and $L$ are defined to encode the factorized production
and decay subprocesses and their associated higher-order corrections, whilst the
nonfactorizable remainder, $\sigma_\nonf$, is simply defined by the difference to the full
result. This separation allows us, at least in principle, to include and combine
the dominant QCD and EW corrections
to production and decay to their respective highest available order even if the full result
is not available to the same order.
To be useful in practice, the key point is that the factorized part must be well
defined beyond LO EW and such that QCD and EW corrections to both $W$
and $L$ can be systematically and largely independently calculated to high precision.
At the same time, the nonfactorizable remainder should be small, and ideally
parametrically suppressed, so it can -- to a good first approximation -- be neglected.
Whenever a specific nonfactorizable contribution becomes nonnegligible at a certain target
precision, it can then be added as a small correction to the dominant factorized
contribution.

To achieve this, we generalize the LO EW factorized setup commonly assumed by QCD calculations
beyond LO EW by combining it with the concept of the pole approximation, which is
well known in the EW literature~\cite{Baur:1998kt, Dittmaier:2001ay, Dittmaier:2014qza, Denner:2019vbn}.
Another key ingredient will be the concept of Born-projected
leptons, which were briefly discussed already in \refcite{Ebert:2020dfc}
but, to our knowledge, have not
been further studied yet. Some of their key features we will discuss are:
\begin{itemize}
\item They provide a theoretical (truth-level) lepton definition
in the presence of QED ISR
and FSR that preserves the $W \otimes L$ factorization.
Hence, they facilitate the above combination of QCD and EW corrections
to production and decay.
\item They provide a theoretically well-defined notion of ``Born'' leptons that
can be used in place of MC-Born leptons in experimental analyses. Formally,
they can be considered as theoretically well-defined pseudo-observables.
\item They lead to Born-like decay kinematics. As a result, they admit a LO-like
angular decomposition beyond LO EW decays. Furthermore, they effectively eliminate otherwise large
QED FSR corrections to important leptonic observables, such as the dilepton
invariant mass and transverse momentum, the forward-backward asymmetry, and the
lepton transverse momentum.
\item They allow calculating analytically the remaining small QED FSR corrections
to the leptonic tensor at fixed order. As a corollary,
they can serve as a reference baseline for computations for other lepton
definitions via a projection-to-Born method.
\end{itemize}

Due to the importance of the QED FSR corrections, after setting up the general
framework, our focus in this paper will be to study Born-projected
leptons in more detail from both a theoretical and practical point of view.
We leave the inclusion of other EW corrections as well as the combination with
the QCD resummation on the production side for future work.

Our paper is organized as follows. In \sec{theory} we discuss the general
framework, making \eq{schematic} concrete.
In \sec{bornproj} we discuss the Born-projected leptons and the generalized angular
decomposition in more detail.
In \sec{result} we present numerical results comparing the performance of
Born-projected leptons to bare and dressed leptons for several relevant
leptonic observables.
In \sec{calculation} we present the analytic calculation of the leptonic tensor
for Born-projected leptons at NLO QED. We conclude in \sec{conclusions}.

\section{Theory Framework}
\label{sec:theory}

\subsection{Cross Section Factorization}

We consider the Drell-Yan-like process $pp \to V(q) X(p_X) \to L(q) X(p_X)$,
where an electroweak gauge boson $V = \gamma,Z,W^\pm$ with momentum $q$ and
virtuality $q^2$ is created in the $s$-channel and subsequently decays into a
color-neutral (``leptonic'') final state $L$ with total momentum $q$,
accompanied by an hadronic final state $X$ with total momentum $p_X$.

We are interested in the cross section $\sigma(\O)$ for a generic
measurement $\O$ performed on the leptonic final state. Its
measurement function $\O(\Phi)$ can contain both
delta functions to measure a differentiable observable as well as theta functions
to impose phase-space cuts.
We write the full cross section as the sum of two terms,
\begin{equation} \label{eq:lep-hadr-fact}
\sigma(\O)
= \underbrace{\,\frac{1}{2 \Ecm^2} \sum_{VV'} \int\!\dd[4]{q} W_{VV'\,\mu \nu}(q)\, L_{VV'}^{\mu \nu}(q, \O)\,}_{\text{production-decay factorized}}
\,+\,
\underbrace{\,\,\sigma_\nonf(\O)\,\,}_{\text{nonfactorizable}}
\,,\end{equation}
where the first term is the factorized part containing all contributions that
can be factorized into $V$ production and decay. The nonfactorizable second
term, $\sigma_\nonf$, contains all remaining contributions that cannot be
factorized in this way, such as initial-final interference effects or
nonresonant contributions, which we will come back to later.

The leptonic tensor in \eq{lep-hadr-fact} contains all corrections to the $V$
decay process. It is given by
\begin{align} \label{eq:leptonic-tensor}
\L_{VV'}^{\mu\nu}(\Phi_L)
& = \M_{V \to L}^{\mu *}(\Phi_L) \M_{V' \to L}^{\nu \vmu}(\Phi_L)
\nn\\
L^{\mu \nu}_{VV'}(q, \O)
&= \int\! \dd{\Phi_L} \!(q)\, \L_{VV'}^{\mu\nu}(\Phi_L) \, \O(\Phi_L)
\,,\end{align}
where $\Phi_L$ denotes the leptonic phase space, and $\M^\mu_{V \to L}$
describes the propagation and subsequent decay of $V$ into the leptonic
final state $L$, i.e., it is given by the (resonant) propagator factor times
the actual decay amplitude.

The hadronic tensor contains all the dynamics of the creation of $V$ together
with the hadronic final state $X$. It is given by
\begin{equation} \label{eq:hadronic_tensor}
W_{VV'}^{\mu \nu}(q, P_A, P_B)
= \sum_X \int\!  \dd{\Phi_X} \!(p_X)\, \Ddelta[4]{P_A + P_B - q - p_X}
\mel{pp}{J^{\dagger \mu}_V}{X}\!\! \mel{X}{J^\nu_{V'}}{pp}
\,,\end{equation}
where $\mel{X}{J_V^\mu}{pp}$ is the hadronic matrix element of the electroweak current
$J_V^\mu$ responsible for producing $V$.
We have assumed that the measurement only depends on $\Phi_L$ and not on
the hadronic phase space $\Phi_X$, so
the sum and integral in \eq{hadronic_tensor} are fully inclusive over all possible
final states $X$. As a result $W_{\mu\nu}$ only depends on the vector-boson
momentum $q$ as well as the momenta $P_A$ and $P_B$ of the incoming protons.
For ease of notation, we will mostly suppress the dependence on $VV'$ and on $P_{A,B}$
in the following.

If in addition to $\Phi_L$ the observable also depends on $\Phi_X$, the
measurement itself breaks the factorization of the otherwise factorizable
contributions. To account for this, we can write such a nonfactorizable
measurement as the sum of a purely leptonic measurement plus a nonfactorizable
correction,
\begin{equation} \label{eq:DeltaO_nonf}
\O(\Phi_L, \Phi_X) = \O(\Phi_L) + \Delta\O_\nonf(\Phi_L, \Phi_X)
\,.\end{equation}
The obvious and natural choice for $\O(\Phi_L)$ is to take $\O(\Phi_L) \equiv
\O(\Phi_L, 0)$ such that
\linebreak
$\Delta\O_\nonf(\Phi_L, \Phi_X) = \O(\Phi_L, \Phi_X) -
\O(\Phi_L, 0)$, though in principle any IR-safe choice of $\O(\Phi_L)$ would
suffice. The contribution due to the nonfactorizable correction,
$\Delta\O_\nonf(\Phi_L, \Phi_X)$, will then be part of $\sigma_\nonf$, to be
discussed in \sec{nonfactorizable}.

At leading order in the EW interactions, the production-decay factorization is
exact and $\sigma_\nonf$ vanishes to all orders in QCD.%
\footnote{This obviously holds as long as the LO EW decay is into a
color-neutral final state $L$. For hadronic decays, such as $V\to q\bar q'$,
gluon exchange between the initial and final states, albeit strongly suppressed
due to $V$ being color neutral, will appear at sufficiently high order and
contribute to $\sigma_\nonf$.}
All QCD corrections to the $V$ production process are encoded in
$W_{\mu\nu}$, while $L_{\mu\nu}$ contains the LO EW
decay. This is our standard setup when performing the higher-order resummation
of initial-state QCD corrections, see \refscite{Ebert:2020dfc, Billis:2024dqq}
for more details.

To extend this to higher orders in the EW interactions (including also mixed
QCD$\times$EW corrections), we use the standard pole approximation
(PA)~\cite{Baur:1998kt, Dittmaier:2001ay, Dittmaier:2014qza, Denner:2019vbn} to
obtain a well-defined and gauge-invariant separation into production, decay, and
nonfactorizable corrections. That is, $W_{\mu\nu}$ and $L_{\mu\nu}$ are defined
to contain the factorizable corrections to production and decay in the PA. The
nonfactorizable corrections in the PA as well as all nonresonant corrections
beyond the PA are contained in $\sigma_\nonf$.

We follow the usual nomenclature
to distinguish between photonic (real and virtual) corrections and virtual weak corrections.
For the former, QED ISR and QED FSR refer to contributions with real or virtual photons
coupling only to the initial or final states, respectively.%
\footnote{%
    For neutral-current Drell-Yan, this classification is obvious.
    For charged-current Drell-Yan, a photon coupling to the intermediate $W$
    resonance can be decomposed by partial fractioning into the sum of
    two terms that can be associated with the initial and final states,
    respectively~\cite{Berends:1984qa, Denner:2019vbn}.%
}
Similarly, virtual weak corrections can be separated into factorizable
corrections to the production and decay vertices and remaining nonresonant
contributions. The various EW corrections enter in \eq{lep-hadr-fact} as follows:
\begin{itemize}
\item \emph{QED FSR}
corrections are part of $L_{\mu\nu}$ and constitute its dominant corrections.
In particular, real FSR photons are part of $\Phi_L$ and contribute to the
lepton definition and the leptonic observable encoded in $\O(\Phi_L)$.

\item \emph{QED ISR}
corrections are part of $W_{\mu\nu}$. In particular, real ISR photons belong
to the hadronic final state $\Phi_X$. Thus, in the factorized limit, by definition, they
are never clustered with the leptons or contribute to the leptonic observable.
Hence, the same inclusive treatment used for QCD corrections also applies to QED ISR.
This makes it conceptually straightforward to extend the initial-state QCD
resummation to QCD$\times$QED
by including QED corrections to all resummation ingredients.
This also accounts for all photon-induced channels for $V$ production,
i.e., those
corresponding to QCD topologies where an incoming gluon can be replaced by a photon.

\item \emph{QED initial-final interference (IFI)}
corrections, i.e., any contributions
where real or virtual photons connect the
initial and final states, contribute to $\sigma_\nonf$.

\item \emph{Nonresonant photon-induced} corrections, e.g., $\gamma\gamma\to L$
without an intermediate resonant $V$, are part of $\sigma_\nonf$.

\item \emph{Weak decay vertex} corrections are included in $L_{\mu\nu}$.

\item \emph{Weak production vertex} corrections are included in $W_{\mu\nu}$.
Conceptually, they are analogous to the hard virtual QCD corrections (at
least as long as we are in the resonance region where $q^2 \sim m_V^2$ and we
do not have to worry about electroweak logarithms of $m_V^2/q^2$).
For the resummation at small $q_T$, they appear as corrections to the hard function.

\item \emph{Self-energy} corrections to the intermediate $V$ boson are by definition
accounted for in the resonant limit ($q^2 \to m_V^2$) by the resonant propagator factor
included in $L_{\mu\nu}$. That is, they are absorbed into the
physical masses and widths appearing in the propagator by using the on-shell (pole)
renormalization scheme.
Any nonresonant remainders of self-energy corrections contribute to $\sigma_\nonf$.

\item \emph{Weak box-type} corrections are genuinely nonresonant and contribute to $\sigma_\nonf$.

\end{itemize}

The dominant QCD$\times$EW corrections at fixed $\ord{\alpha_s\alpha}$
are known to arise from the $\ord{\alpha_s}$ QCD corrections to the production
times the $\ord{\alpha}$ EW corrections to the decay.
The key point is that by systematically organizing the electroweak corrections
around the PA in this way, any such mixed terms are automatically accounted for.
Moreover, the QCD part of such production$\times$decay corrections can be
included to the highest available theoretical accuracy.

\subsection{Measurement and Lepton Definition}
\label{sec:lepton_definitions}

We start by separating the leptonic measurement into two parts,
\begin{align} \label{eq:O_PhiL}
\O(\Phi_L)
&= \int\!\dd[4]P_1\dd[4]P_2\, \delta^4[P_1 - \cP_1(\Phi_L)]\,\delta^4[P_2 - \cP_2(\Phi_L)]\, \O(P_1, P_2)
\,,\end{align}
where $\cP_{1,2}(\Phi_L)$ contain the lepton definition, i.e., they specify how
the observed lepton
momenta $P_1$ and $P_2$ are constructed from the full leptonic phase space $\Phi_L$.
The actual leptonic observables and cuts in terms of $P_{1,2}$ are
implemented by $\O(P_1, P_2)$.
For example, to measure the dilepton invariant mass, $m_{\ell\ell}$, and
transverse momentum, $p_T^{\ell\ell}$, we would have
\begin{equation}
\O(P_1, P_2)
= \delta[m_{\ell \ell}^2 - (P_1 + P_2)^2] \,
  \delta(p_T^{\ell \ell} - |\vec P_{T, 1} + \vec P_{T, 2}|)
\,.\end{equation}
Inserting \eq{O_PhiL} into the leptonic tensor in \eq{leptonic-tensor},
we can write it as (suppressing the dependence on $VV'$ for now)
\begin{equation} \label{eq:LO_LP1P2}
L^{\mu \nu}(q, \O)
= \int\!\dd[4]P_1\dd[4]P_2\, L^{\mu \nu}(q, P_1, P_2)\, \O(P_1, P_2)
\,,\end{equation}
where the leptonic tensor for observing the leptons $P_{1,2}$ is
\begin{equation} \label{eq:LP1P2}
L^{\mu \nu}(q, P_1, P_2)
= \int\!\dd{\Phi_L} \!(q)\, \L^{\mu \nu}(\Phi_L)\,
\delta^4[P_1 - \cP_1(\Phi_L)]\,\delta^4[P_2 - \cP_2(\Phi_L)]
\,,\end{equation}
which is simply $L^{\mu\nu}(q, \O \equiv \{\cP_1, \cP_2\})$.
Similarly, inserting \eq{LO_LP1P2} into \eq{lep-hadr-fact},
we can write the full cross section for $\O$ as
\begin{align} \label{eq:sigmaO_sigmaP1P2}
\sigma(\O) &= \int\!\dd[4]P_1\dd[4]P_2\, \sigma_{\rm fact}(P_1, P_2)\, \O(P_1, P_2) + \sigma_\nonf(\O)
\,,\end{align}
where the factorizable cross section for measuring $P_{1,2}$ is given by
\begin{align} \label{eq:xs-fact}
\sigma_{\rm fact}(P_1, P_2)
&= \frac{1}{2\Ecm^2} \sum_{VV'} \int\!\dd[4]{q}\, W_{VV'\,\mu\nu}(q)\, L_{VV'}^{\mu\nu}(q, P_1, P_2)
\,,\end{align}
which we will focus on in the following.
The key question we will address is the precise lepton definition in $\cP_{1,2}(\Phi_L)$,
for which it is sufficient to consider $L^{\mu\nu}(q, P_1, P_2)$ and $\sigma_{\rm fact}(P_1, P_2)$.
The results for any observable $\O$ derived from $P_{1,2}$ can then be obtained by
integrating against $\O(P_1, P_2)$ as in \eqs{LO_LP1P2}{sigmaO_sigmaP1P2}.

\subsubsection{Leading Order Decay and Angular Decomposition}

It is instructive to first review the case of a leading-order 2-body
decay $Z \! \to \! \ell^+ \ell^-$ or $W \! \to \ell \nu$.
At leading order, $\Phi_L = \{p_1, p_2\}$ contains only the momenta $p_{1, 2}$
of the leptons. The corresponding 2-body phase-space measure is
\begin{equation}
\dd{\Phi_L(q)}
= \frac{\dd[4]{p_1}}{(2\pi)^3}\frac{\dd[4]{p_2}}{(2\pi)^3}\,\delta_+(p_1^2)\, \delta_+(p_2^2)\, (2\pi)^4\delta^4(q - p_1 - p_2)
\,,\end{equation}
where as usual $\delta_+(p^2) = \delta(p^2)\,\theta(p_0)$, and for simplicity
we have neglected the lepton masses.

At leading order, we have the trivial lepton definition
\begin{equation}
\text{LO decay:}\qquad\qquad
\cP_1(\{p_1, p_2\}) = p_1
\,, \qquad
\cP_2(\{p_1, p_2\}) = p_2
\,.\end{equation}
Plugging this into \eq{LP1P2}, the $\delta$ functions cancel the $\dd[4]p_1\dd[4]p_2$ of the 2-body
phase-space integration, so we are left with
\begin{align} \label{eq:Fmunu_LO}
L^{\mu \nu}(q, P_1, P_2)
&= \L^{\mu\nu}(\{P_1, P_2\})\,
\frac{\delta_+(P_1^2)}{(2\pi)^3}\,\frac{\delta_+(P_2^2)}{(2\pi)^3}\, (2\pi)^4\delta^4(q - P_1 - P_2)
\nn\\
&\equiv F^{\mu\nu}(P_1, P_2)\, \delta^4(q - P_1 - P_2)
\,,\end{align}
and the cross section reduces to
\begin{align} \label{eq:sigmaLO_P1P2}
\sigma_{\rm fact}(P_1, P_2)
&= \frac{1}{2\Ecm^2} \sum_{VV'} W_{VV'\,\mu\nu}(P_1 + P_2)\, F_{VV'}^{\mu\nu}(P_1, P_2)
\,.\end{align}

The 2-body phase space for $P_{1,2}$ can be parametrized by the total momentum
$q = P_1 + P_2$ plus two angles $(\theta, \varphi)$ that describe the orientation of the dilepton system
in the dilepton rest frame where the leptons are back-to-back. For example, we can
take them to be the spherical coordinates of $\vec P_1$ in that frame.
Hence, any function of $(P_1, P_2)$ can be equivalently written as a function
of $(q, \theta, \varphi)$. In particular, we can write \eq{sigmaLO_P1P2} equivalently as
\begin{equation} \label{eq:sigmaLO_thetaphi}
\sigma_{\rm fact}(q, \theta, \varphi)
\equiv \frac{\df\sigma_{\rm fact}}{\df^4 q\, \df\cos\theta\, \df\varphi}
= \frac{1}{2\Ecm^2} \sum_{VV'} W_{VV'\,\mu\nu}(q)\, F_{VV'}^{\mu\nu}(q, \theta, \varphi)
\,.\end{equation}
The angular decomposition now follows from \eq{sigmaLO_thetaphi} by further decomposing the
Lorentz tensor structure of $W_{\mu \nu}$ and $F_{\mu \nu}$.
The physical reason for them
being rank-2 tensors is the spin-1 nature of the exchanged vector boson.

For $W_{\mu\nu}(q)$ we
can perform a helicity decomposition
(see \sec{helicity-decomp} and e.g.\ \refcite{Ebert:2020dfc}),
\begin{equation} \label{eq:Wmunu_helicity}
W^{\mu \nu}(q)
= W^\vmu_\incl(q) \, \Pi_\incl^{\mu \nu}
+ \sum_{h = 0}^7 W^\vmu_h(q) \, \Pi_h^{\mu \nu}
\,,\end{equation}
where each Lorentz-scalar structure function $W_h(q)$ corresponds to a
specific vector-boson polarization in the amplitude and complex-conjugated amplitude.
The helicity projectors $\Pi_h^{\mu\nu}$ are constructed from the corresponding polarization
vectors, which in turn can be written in terms of the coordinate vectors
$(x^\mu, y^\mu, z^\mu)$ in the vector-boson rest frame [see \eq{helicity-proj}].

For $F_{\mu\nu}(q, \theta, \varphi)$, the angular dependence on $(\theta, \varphi)$
can be decomposed in terms of nine spherical harmonics
$g_i(\theta, \varphi)$ (see \secs{angular-decomp}{hel-ang-rel}),
\begin{equation} \label{eq:Fmunu_angular}
F^{\mu\nu}(q, \theta, \varphi)
= \frac{3}{16 \pi} \biggl[
\tilde \Pi_\incl^{\mu \nu} \, F^\vmu_\incl(q^2) \, (1 + \cos^2 \theta)
+ \sum_{i = 0}^7 \tilde \Pi_i^{\mu \nu} \, F^\vmu_i(q^2) \,
g^\vmu_i(\theta, \varphi)
\biggr]
\,.\end{equation}
Physically, this is a consequence of angular momentum conservation and corresponds
to the decomposition of a rank-2 tensor into its spin-0, spin-1, and spin-2 components.
The associated angular projectors $\tilde\Pi_i^{\mu\nu}$ are constructed from the
coordinate vectors in the dilepton frame where $(\theta, \varphi)$ are defined.

Since at leading order, the vector-boson rest frame ($\vec q = 0$)
and dilepton rest frame ($\vec P_1 + \vec P_2 = 0$) coincide, the two decompositions are
compatible, namely their respective projectors are defined in terms of a common
set of coordinates, so their contractions are essentially trivial. In fact, with
our choice of helicity and angular basis they are orthogonal and inverse to each other,
$\Pi_h^{\mu \nu} \tilde \Pi^\vmu_{i \, \mu \nu} = \delta^\vmu_{hi}$
for $h, i = \{\incl, 0, \ldots 7\}$.
Inserting the decompositions in \eqs{Wmunu_helicity}{Fmunu_angular} into
\eq{sigmaLO_thetaphi} then yields the standard (LO) angular
decomposition for the factorizable cross section
\begin{align} \label{eq:angular-decomp}
\sigma_{\rm fact}(q, \theta, \varphi)
&= \frac{3}{16 \pi}\biggl[\sigma_\incl(q) (1 + \cos^2\theta) + \sum_{i = 0}^7 \sigma_i(q)\, g_i(\theta, \varphi) \biggr]
\nn \\
&= \frac{3}{16 \pi}\, \sigma_\incl(q)\biggl[1 + \cos^2\theta + \sum_{i = 0}^7 A_i(q)\, g_i(\theta, \varphi) \biggr]
\,.\end{align}
Here, we defined the
helicity cross sections $\sigma_i$ and angular coefficients $A_i$ as
\begin{equation} \label{eq:ang_coeffs_LO}
\sigma_i(q) = \frac{1}{2\Ecm^2} \sum_{VV'} W_{i, VV'}(q) F_{i, VV'}(q^2)
\,,\qquad
A_i(q) = \frac{\sigma_i(q)}{\sigma_\incl(q)}
\,.\end{equation}

The key feature of \eq{angular-decomp} is that it separates to all orders in QCD
the decay kinematics, which is encoded in the known angular functions
$g_i(\theta, \varphi)$, from the QCD dynamics of the production process, which is encoded in
the nine helicity cross sections $\sigma_i$, or equivalently in $\sigma_\incl$ and
the eight angular coefficients $A_i$.
Effectively, the leptonic decay serves as a spin analyzer of the hadronic tensor:
By measuring the leptonic decay distributions and projecting out its angular
components one gains direct access to the polarization of the produced vector boson.
It is one of the main reasons that the angular decomposition
is extensively used by experimental analyses when studying the Drell-Yan process.
A coefficient of particular interest is $A_4$, which encodes the
forward-backward asymmetry, $A_{\rm FB}$, of the process and provides
an alternative to determine the weak mixing angle compared to
direct measurements of the $A_{\rm FB}$.

\subsubsection{Beyond LO: Bare and Dressed Leptons}
\label{sec:bareDressed}

Let us denote $\Phi_L = \{p_1, p_2, k_i\}$, where $p_{1,2}$ are again the bare
lepton momenta and $k_i$ are the momenta of additional FSR photons. The leptonic
phase-space measure $\df\Phi_L(q)$ now contains a $\delta$ function to enforce
the total momentum conservation
\begin{equation}
q = p_1 + p_2 + \sum_i k_i
\,.\end{equation}
For ``bare'' leptons, $\cP_{1,2}$ simply return the bare lepton momenta,
\begin{equation}
\text{bare leptons:}\qquad\qquad
\cP_1(\{p_1, p_2, k_i\}) = p_1
\,,\qquad
\cP_2(\{p_1, p_2, k_i\}) = p_2
\,.\end{equation}
For ``dressed'' leptons, each $k_i$ is added to $p_1$ or $p_2$ whenever it falls
within a certain angular distance $R$ to them, so the explicit measurement function
looks more complicated,
\begin{align}
\text{dressed leptons:}\qquad
\cP_{1,2}(\{p_1, p_2, k_i\})
&= p_{1,2} + \sum_i k_i\, \Theta[\Delta R(p_{1,2}, k_i) < R]
\,,\end{align}
where $\Delta R(p, k)$ measures the angular distance between $p$ and $k$.

In principle, these lepton definitions are well defined to all orders in QED.
However, for the theoretical modeling in high-precision experimental analyses
they are far from ideal because they do not fully
reconstruct the vector-boson momentum. That is, in contrast to the LO decay,
the dilepton momentum is no longer equal to the vector-boson momentum,
\begin{equation} \label{eq:dilepton_q_mismatch}
P_1 + P_2 \neq q
\,.\end{equation}
This has several important implications:
First, the dilepton invariant mass and transverse momentum now differ from
the corresponding vector-boson observables, $m_{\ell\ell}^2 \neq q^2$ and
$p_T^{\ell\ell} \neq q_T$. This results in events getting shifted out of
the peak of the distribution and a small relative
change in the peak region leads to a sizeable relative change outside of it.
As is well known, this kinematic effect is the underlying cause of the large
QED FSR corrections to these observables.
On the other hand, the vector-boson lineshape is known very precisely as a function of $q^2$.
Similarly, the observable that can be calculated and resummed very precisely in QCD
is $q_T$. Thus, the high theory precision achievable for $W_{\mu\nu}(q)$ as a function of $q$
gets spoiled by these large QED FSR corrections. The same effect
is also present for the lepton transverse momentum, $p_T^\ell$, around the
Jacobian peak, $p_T^\ell \sim Q / 2$.

For dressed leptons, also ISR photons will be clustered with a nearby lepton.
As a result, the leptonic measurement explicitly violates
the production-decay factorization. It furthermore imposes a nontrivial constraint on the
final state $X$ and thus invalidates the inclusive treatment of the QED ISR corrections
alongside the QCD ones. We can still consider dressed leptons
in the factorized limit as discussed around \eq{DeltaO_nonf}, such that they
are only dressed by QED FSR, while the nonfactorizable part of the full measurement
is moved to $\sigma_\nonf$. For bare leptons no photons are ever clustered with
the leptons, so the measurement preserves the factorization as well as the inclusive
treatment of QED ISR in $W_{\mu\nu}$. However, the disadvantage of bare leptons is
that the QED FSR corrections to lepton and dilepton observables
are maximally large, while they are somewhat mitigated for dressed leptons.

Another consequence of \eq{dilepton_q_mismatch} is that the dilepton
rest frame no longer coincides with the vector-boson rest frame, which makes it
not entirely obvious how to define suitable decay angles $(\theta, \varphi)$.
The angular distribution of the leptons in either frame is no longer directly
related to the vector-boson
polarization due to the information carried away by the unclustered photons.
In other words, the orientation of the leptons no longer describes
the overall orientation of the decay and so it is no longer
a suitable analyzer of the vector-boson polarization.
Mathematically, $L_{\mu\nu}(q, P_1, P_2)$ now depends on $3$ independent
momenta, which prevents its angular decomposition in terms of a finite
number of spherical harmonics.

As already pointed out in \refcite{Ebert:2020dfc}, the helicity decomposition of
$W_{\mu\nu}$ in terms of 9 independent
helicity components works regardless of the details of the decay, so we can still
define 9 \emph{helicity} cross sections,
\begin{align} \label{eq:sigmai_beyondLO}
\sigma_h(q, P_1, P_2)
= \frac{1}{2 \Ecm^2} \, W^\vmu_h(q) \, \Pi_h^{\mu \nu} L_{\mu \nu}(q, P_1, P_2)
\equiv \frac{1}{2\Ecm^2}\, W_h(q)\, L_h(q, P_1, P_2)
\,.\end{align}
The corresponding leptonic helicity projections $L_h(q, P_1, P_2)$ are well defined
and in principle calculable for an arbitrary decay. While they will suffer from similarly
large QED FSR corrections, they are universal in the sense that they
encode the QED FSR corrections to \emph{any} leptonic observable.
The complication is that they are now nontrivial functions in a high-dimensional
space because the dependence on the lepton momenta
$P_{1,2}$ no longer reduces to a simple angular dependence that can be factored
out, which might limit their usefulness in practice. Nevertheless, the helicity
cross sections in \eq{sigmai_beyondLO} are the closest analog of the
angular coefficients we can define for dressed and bare leptons. It would be
interesting in the future to study their QED corrections in more detail.

\subsubsection{Beyond LO: Born-Projected Leptons}
\label{sec:BPLs}

As we have discussed, the drawbacks for dressed and bare leptons are caused by the
fact that they do not fully reconstruct the vector-boson momentum.
A possible way to circumvent these, then, is to use a lepton definition that maintains
the Born-level relation $P_1 + P_2 = q$.
The MC-Born leptons achieve this simply by considering the leptons at the level of
the LO EW decay.
Another way to achieve this is the idea of Born-projected leptons~\cite{Ebert:2020dfc},
which are explicitly defined by requiring this Born-level relation to hold,
\begin{align} \label{eq:BPL_condition}
\text{Born-projected leptons:}\qquad
\cP_1(\{p_1, p_2, k_i\}) + \cP_2(\{p_1, p_2, k_i\}) &= p_1 + p_2 + \sum_i k_i
\,.\end{align}
To satisfy this condition, $\cP_{1,2}$ have to cluster all FSR photons with
one of the leptons. Hence, they effectively project the full leptonic final state
onto a Born-like state, $\Phi_L \to \Phi_B\{\cP_1(\Phi_L), \cP_2(\Phi_L)\}$.
Apart from the defining condition in \eq{BPL_condition},
the projections $\cP_{1,2}$ only have to be infrared
safe, which of course still leaves considerable freedom on their precise definition,
so Born-projected leptons really represent an entire class of possible lepton definitions
and we will discuss more concrete choices in \sec{def-bornproj}.

One particular choice is whether or not the reconstructed lepton momenta
satisfy the on-shell condition $P_{1,2}^2 = m_{1,2}^2$, with $m_{1,2}$ the physical
lepton masses. The projection is then either onto a true on-shell Born phase-space
point or else onto a generalized off-shell Born phase-space point. The differences
between these options are discussed in \sec{def-bornproj}. They are small and not
relevant for our present discussion -- the angular decomposition holds in either case.
The on-shell option is perhaps preferable to avoid possible ambiguities
in case the leptonic measurement $\O(P_1, P_2)$ is specified under the assumption
of on-shell lepton momenta, so we will implicitly assume it for now.

Using \eq{BPL_condition}, we can rewrite \eq{LP1P2} as
\begin{align}
L^{\mu \nu}(q, P_1, P_2)
&= \int\!\dd{\Phi_L(q)}\, \L^{\mu \nu}(\Phi_L)\,
\delta^4[P_1 - \cP_1(\Phi_L)]\, \delta^4(q - P_1 - P_2)
\nn\\
&\equiv F^{\mu\nu}(P_1, P_2)\, \delta^4(q - P_1 - P_2)
\,,\end{align}
where we have arbitrarily chosen to eliminate $\cP_2(\Phi_L)$.
Thus, the leptonic tensor takes the same form as for the LO decay in \eq{Fmunu_LO},
but with the reduced leptonic tensor $F^{\mu\nu}(P_1, P_2)$ now defined for arbitrary
decays as%
\footnote{Note that our definition here differs from \refcite{Ebert:2020dfc} by
an overall factor of $(2\pi)^2$.}
\begin{align} \label{eq:Fmunu_general}
F^{\mu \nu}(P_1, P_2)
&= \int\!\dd{\Phi_L(q)}\, \L^{\mu \nu}(\Phi_L)\,
\delta^4[P_1 - \cP_1(\Phi_L)]
\,.\end{align}
It is easy to see that for a LO decay with $\cP_1(\Phi_L) = p_1$ this agrees
with \eq{Fmunu_LO}.
Similarly, the factorized cross section $\sigma_{\rm fact}(P_1, P_2)$ has the identical
form as in \eq{sigmaLO_P1P2}.

The remaining discussion now proceeds completely analogous to the LO case, but
holds to all orders in the EW decay:
Since the dilepton and vector-boson rest frames coincide, we can
define the angles $(\theta, \varphi)$ as the spherical coordinates of $\vec P_1 = -\vec P_2$
in this common frame. If this frame is chosen to be the Collins-Soper frame~\cite{Collins:1977iv},
$(\theta, \varphi)$ provide a consistent generalization of the usual Collins-Soper angles
beyond LO~\cite{Ebert:2020dfc}. The dependence on $P_{1,2}$ can be fully parametrized
by $(q, \theta, \varphi)$, and we can write the cross section $\sigma_{\rm fact}(q, \theta, \varphi)$
as in \eq{sigmaLO_thetaphi}.
The helicity decomposition for $W_{\mu\nu}(q)$ remains the same as in \eq{Wmunu_helicity},
while $F^{\mu\nu}(q, \theta, \varphi)$
obeys an angular decomposition similar to \eq{Fmunu_angular} (see \sec{angular-decomp}),
\begin{align} \label{eq:Fmunu_angular_general}
F^{\mu\nu}(q, \theta, \varphi)
&= \frac{3}{16 \pi} \biggl[
\tilde \Pi_\incl^{\mu \nu} \, F^\vmu_\incl(q^2) \, (1 + \cos^2 \theta)
+ \sum_{i = 0}^7 \tilde \Pi_i^{\mu \nu} \, F^\vmu_i(q^2) \, g^\vmu_i(\theta, \varphi)
\nn\\ & \qquad\quad
+ \tilde \Pi_\incl^{\mu \nu} \, F_\spar(q^2) \, g_0(\theta, \varphi)
\biggr]
\,.\end{align}
Combining both then leads to the Born-projected angular decomposition
\begin{equation} \label{eq:angular-decomp-generalized}
\sigma_{\rm fact}(q, \theta, \varphi)
\equiv \frac{3}{16 \pi}\, \sigma_\incl(q)
\biggl[1 + \cos^2\theta + \sum_{i = 0}^7 A_i(q)\, g_i(\theta, \varphi) \biggr]
\,,\qquad
A_i(q) = \frac{\sigma_i(q)}{\sigma_\incl(q)}
\,,\end{equation}
with the angular cross sections for $i = \{\incl, 0, \ldots, 7\}$ given by
\begin{align} \label{eq:sigma_i}
\sigma_i(q)
&= \frac{1}{2\Ecm^2} \sum_{VV'}
\Bigl[W_{i, VV'}(q) F_{i, VV'}(q^2) + \delta_{i0}\, W_{\incl, VV'}(q)\, F_{\spar, VV'}(q^2)\Bigr]
\,.\end{align}
It was already derived in \refcite{Ebert:2020dfc}, and we will give a general proof in
\sec{bornproj}.

We stress that although \eq{angular-decomp-generalized} looks exactly like the
LO angular decomposition in \eq{angular-decomp}, it holds to all orders in the
EW decay thanks to the Born-projected lepton definition. There is an important
subtlety worth highlighting: Beyond LO, the helicity basis  can no longer be
made fully diagonal with respect to the commonly used angular basis for the
$g_i(\theta, \varphi)$, which we also adopt here [see \eq{g-func}]. Instead, the
$(\incl,0)$ components now get mixed up by the last term in
\eq{Fmunu_angular_general}.%
\footnote{As we will see in \sec{hel-ang-rel}, they remain
diagonal when using the actual spherical harmonics $Y_l^m(\theta, \varphi)$ for
the angular basis.}
Because of this, the helicity and angular cross sections
(defined for fixed helicity or angular component, respectively) are no longer in
one-to-one correspondence. This has the important side effect that
$\sigma_0(q)$, which at LO EW is power-suppressed at small $q_T$, starts to
receive leading-power QCD corrections from $W_\incl(q)$ at $\ord{\alpha}$.
Consequently, $A_0(q)$ no longer vanishes for $q_T\to 0$ but goes to a
small $\ord{\alpha}$ constant determined by $F_\spar(q^2)$.

The $F_i(q^2)$ can be written in terms of three underlying form factors $F_{\pm\spar}(q^2)$,%
\footnote{%
$F_0(q^2)$ in \refcite{Ebert:2020dfc} is called $F_\spar(q^2)$ here.}
\begin{align}
F_i(q^2)
=
\begin{cases}
F_+(q^2) + \frac{3}{2} F_\spar(q^2) \qquad & \text{for} \quad i = \incl
\,,\\
F_{+}(q^2) \qquad &\text{for}\quad i = 0,1,2,5,6
\,,\\
F_{-}(q^2) \qquad &\text{for}\quad i = 3,4,7
\,.\end{cases}
\end{align}
They are universal and encode all factorizable decay corrections (QED FSR and
weak vertex corrections), making it straightforward to include these for any
leptonic observables built from Born-projected leptons. The $F_\pm(q^2)$
contribute at LO, while $F_\spar(q^2)$ starts contributing at
$\ord{\alpha}$. We will show in \sec{calculation} that at NLO they can
be calculated fully analytically.

\subsubsection{Practical Considerations and Applications}
\label{sec:considerations}

High-precision experimental analyses necessitate an accurate modeling (or simulation)
of the vector boson lineshape and $q_T$ distribution as well as of the spin correlations between
production and decay because they influence other important distributions such as the lepton
transverse momentum and rapidity distributions.  Thus, the large QED FSR
corrections as well as the lack of an angular decomposition make it very
impractical to perform the modeling at the level of bare or dressed leptons.
Instead, the approach that is commonly used is to use MC-Born leptons as the
common truth layer at which the modeling is performed, i.e., at which theoretical
corrections as well as experimental constraints are applied.

MC-Born leptons are defined \emph{before} any QED FSR, which makes them
seemingly ill-defined. This is why they have received criticism from the theoretical side,
because one is forced to rely on the used MC program to have already accounted for QED FSR effects.
This makes it at best nonobvious how to correctly account for other corrections
(higher-order EW, mixed QCD$\times$EW, nonfactorizable) that are not included in the MC.
And this applies to adding further known corrections and also to
estimating theory uncertainties due to missing or unknown corrections.
For instance, while \photos\ accurately accounts for shape effects due to
multiple real photon emissions, it does not account for QED or weak
corrections to the cross-section normalization, which are meant to be provided
by the host calculation.

In contrast, Born-projected leptons are defined \emph{after} QED FSR, which makes
them well defined and independent of a particular MC program.
At the same time, they also reconstruct the full vector-boson momentum $q$ and as a
result admit an angular decomposition and do not suffer from large QED FSR corrections to
leptonic observables. Hence, they share the practical advantages of MC-Born leptons
but without their theoretical disadvantages.

Compared to bare or dressed leptons, Born-projected leptons cluster all FSR with
the lepton momenta. In this sense, they are the opposite of bare leptons (which
cluster none of the FSR). Since Born-projected leptons are by construction
inclusive in QED FSR, the QED corrections to leptonic observables are no
longer enhanced by soft or collinear photon emissions but
instead are of genuine $\ord{\alpha}$. We will see this explicitly in
our analytic results for the leptonic form factors in \sec{calculation} and also
demonstrate it for multiple photon emissions in our numerical results in
\sec{result}.

More specifically, the inclusive lineshape and $q_T$ spectrum receive no QED FSR
corrections except those related to the inclusive decay rate encoded
in $F_\incl(q^2)$. Similarly, all angular cross sections receive nontrivial QED corrections
to their normalizations encoded in $F_i(q^2)$, which do not cancel out in the angular
coefficients and thus also propagate into any derived observables like the transverse-mass
or any single-lepton distributions.
These corrections can be straightforwardly included using Born-projected leptons,
while it is not a priori obvious how to do so consistently for MC-Born leptons.
In particular, it seems rather doubtful to us that the new contribution to $A_0$
proportional to $W_\incl F_\spar$ can be correctly captured using \photos\
and MC-Born leptons.

In principle, one could try to interpret MC-Born leptons as a particular
definition of a Born projection. The issue is that their
definition is very complicated, as it is tied
to the specific MC program used to account for QED FSR
effects. More precisely, their associated Born projection would be given by the
\emph{inverse} map from the final phase-space point including all generated photon
emissions back to the original Born phase-space point.
This makes it practically unfeasible to work with, as the
inverse map is neither unique nor deterministic. Furthermore, it depends on
the specific details of the algorithm to generate emissions and to reshuffle
momenta at each emission step.
In contrast, our Born-projected leptons have a simple, unique, and universal
definition independent of any particular MC program that is used to model QED FSR.

To replace MC-Born leptons by Born-projected leptons in practice, one can utilize
the same MC sample that includes multi-photon FSR corrections from \photos\ or otherwise.
Instead of considering the pre-\photos\ MC-Born leptons, one considers
Born-projected leptons that are constructed from the post-\photos\ MC truth record.
They can then be used as the truth definition at which the measurements are
reported or further interpreted.
In experimental analyses that rely on an accurate theoretical modeling at the
MC or detector level, such as $W$-mass measurements,
the typical reweighting of the
MC sample to the best available theory predictions can be done at the level of
Born-projected leptons instead of MC-Born leptons. In this way, the EW
corrections to the angular cross sections discussed above can be consistently
incorporated while also keeping
intact multi-photon emission effects  already present in the MC for more
exclusive, detector-level observables.

On the theoretical side, Born-projected leptons can provide a convenient
reference definition with analytically calculable corrections. They can then be
used, for instance, in a projection-to-Born subtraction method to compute corrections
for any other lepton definition fully differential in the lepton kinematics.
To do so, we write the leptonic tensor as a difference to the Born-projected
one,
\begin{align}
L^{\mu\nu}(q, P_1, P_2)
&= F^{\mu\nu}(P_1, P_2)\,\delta(q - P_1 - P_2)
+ \int\!\df\Phi_L(q)\,\L^{\mu\nu}(\Phi_L)
\nn\\ &\quad \times
\Bigl\{\delta^4[P_1 - \cP_1(\Phi_L)]\delta^4[P_2 - \cP_2(\Phi_L)] - \delta^4[P_1 - \cP_1^B(\Phi_L)] \delta^4[q - P_1 - P_2] \Bigr\}
,\end{align}
where $\cP_{1,2}$ and $\cP_1^B$ refer to the nominal and Born-projected lepton
definitions,
respectively. The first term is the Born-projected leptonic tensor, which serves
as the integrated subtraction term now. Since both lepton definitions
must be IR safe, the measurement difference in curly brackets vanishes in the
infrared limit, so the leptonic phase-space integral can be evaluated
numerically in four dimensions. One could imagine, for example, computing the
leptonic helicity projections $L_h(q, P_1, P_2)$ in \eq{sigmai_beyondLO} in this
way.

Another option is to implement the subtraction directly for the leptonic
observable $\O$,
\begin{align}
L^{\mu\nu}(q, \O)
&= \int\!\df^4 P_1\, F^{\mu\nu}(P_1, q - P_1)\,\O(\{P_1, q - P_1\})
\nn\\ & \quad
+ \int\!\df\Phi_L(q)\,\L^{\mu\nu}(\Phi_L) \Bigl[\O(\Phi_L) -
\O\bigl(\bigl\{\cP^B_1(\Phi_L), \cP^B_2(\Phi_L)\bigr\}\bigr) \Bigr]
\,.\end{align}
The integral in the second term can again be evaluated numerically
in four dimensions. Whether the $P_1$ integral in the first term can be evaluated
analytically depends on $\O$, but its complexity is that of
the LO calculation of $\O$.

Another possibility would be to combine this subtraction with that of the
nonfactorizable measurement as in \eq{DeltaO_nonf}. The entire difference
would then be treated like the nonfactorizable cross section.
The advantage of performing the subtraction at the level of the leptonic tensor
is that the factorizable part of $\O$ still benefits from the highest available
precision for the hadronic tensor.

\subsection{Nonfactorizable Contributions}
\label{sec:nonfactorizable}

In this section, we address how to deal with the nonfactorizable remainder
$\sigma_\nonf$ in \eq{lep-hadr-fact}.

\subsubsection{General Strategy}

When two separate contributions are of very different numerical size, there can
be no substantial numerical cancellations between them. This implies that we can
treat them as independent and include them at different perturbative
orders. It also makes obvious practical sense to include a numerically small
contribution at a lower relative precision than the dominant one. This argument
holds regardless of the precise mechanism for the numerical suppression. The
key point is that it must be sufficiently generic -- not just accidental --
so it can be expected to hold at higher orders as well. Typically, the best way
to ensure this is to identify an underlying parametric suppression.

For example, this is exactly the strategy followed for the QCD predictions
at small $q_T$. Here, the dominant leading-power terms in the $q_T\to 0$ limit are
included at the highest available resumation order. The remaining power-suppressed terms in $q_T/Q$
are added at fixed order only, as their resummation is typically not known. In
this case, the power expansion in $q_T/Q$ provides the formal justification
for treating the different contributions independently.

We follow the same basic strategy here by treating the factorizable and
nonfactorizable contributions separately. In the resonance region, the factorizable terms are dominant and are
included to the highest available resummed order, while the nonfactorizable terms are
numerically suppressed and can thus be included at a lower theoretical accuracy.
Importantly, the deciding factor to what formal theoretical accuracy a certain contribution needs
to be included at a given target level of precision must be its actual theoretical precision.
This requires a meaningful and reliable estimate of the expected generic size of the
neglected terms at a given level of formal accuracy, which is possible for example
with the methods developed in \refcite{Tackmann:2024kci}.
The formal accuracy itself is only relevant to the extent that it can provide
some guidance in this estimate.

To discuss the relevant suppression mechanisms, we can distinguish three sources of
nonfactorizable corrections:
\begin{itemize}
\item In the resonant limit, i.e., within the PA, nonfactorizable corrections
arise from QED IFI with soft photons. For inclusive observables, they are
entirely negligible due to the cancellation between real and virtual
corrections~\cite{Dittmaier:2014qza, Dittmaier:2024row}. This cancellation only
gets spoiled when the measurement becomes sensitive to energy scales of order
the boson width and thus becomes able to resolve the associated real-emission soft
photons. At this point, the effects may no longer be negligible. A prime example
would be at sufficiently small $q_T\sim \Gamma_V$. It would be interesting to
study these effects in more detail, which we leave to the future.

\item Nonresonant corrections beyond the pole approximation are parametrically suppressed
by $\ord{\alpha \Gamma_V/m_V}$.
They start at $\ord{\alpha}$ because
the production-decay factorization is still trivial at LO EW so there is no reason yet
to expand around the resonant limit. At this order, $W_{\mu\nu}(q)$
contains the full off-shell production process,
whilst $L_{\mu\nu}(q)$ contains the off-shell LO EW decay. Similarly, the formally
nonresonant $\gamma\gamma$ channel and $Z\gamma$ interference can be easily included
in the factorized contribution at this order.
Beyond LO EW, genuine nonresonant corrections arise from IFI with hard photons
or weak bosons (weak boxes).
Due to their strong parametric suppression by $\Gamma_V/m_V$, they are expected
to be phenomenologically negligible. This is indeed confirmed by
explicit comparisons between the full off-shell and PA results at $\ord{\alpha_s\alpha}$,
which show that their difference is practically irrelevant in a broad
window around the resonance~\cite{Dittmaier:2015rxo, Bonciani:2021zzf, Dittmaier:2024row}.

\item As discussed in \eq{DeltaO_nonf}, nonfactorizable corrections to the
leptonic measurement, $\Delta\O(\Phi_L, \Phi_X)$, are induced when the
measurement has some dependence on the hadronic final state $X$. The numerical
size and possible parametric suppression of the effects obviously depend on the
details of the measurement. The two primary examples are lepton isolation cuts
and dressed leptons when photons from QED ISR are included in the dressing.
Since the latter is a pure phase-space effect, we can expect it to be suppressed
by $\ord{\alpha R^2}$ where $R$ is the dressing radius. Thus, it is most likely
negligible.

The isolation effects are already present at LO EW and primarily affect the
inclusive treatment of the hadronic tensor. Their parametric scaling in the
small-$q_T$ limit was analyzed in detail in \refcite{Ebert:2019zkb}. They scale
generically as $\ord{R^2}$ with some power-suppression in $q_T$ depending on the
specific isolation method. Hence, if necessary they can be included at fixed
order as part of the nonsingular corrections.

\end{itemize}

\subsubsection{Lepton Definition}

Born-projected leptons are explicitly defined in the factorized limit where we
can formally distinguish between the hadronic production and leptonic decay final state.
Therefore, beyond the factorized limit they must be considered as a form of pseudo-observable.
They can be used for measurements at the expense of including
some residual theory-model dependence in the measurement. In other words, they
can be used as an effective way to represent the experimental data with some amount of
interpretation already folded in.
In this approach the nonfactorizable corrections are effectively treated as a
``background'', which is either subtracted or neglected entirely, which
of course introduces some model dependence and an associated theory uncertainty into
the measurement.

Conceptually, this is analogous to other effects where one
has to make a compromise of introducing more or less theory-model dependence into the measurement
for the sake of a more or less simple truth-level definition. Typical examples are lepton isolation cuts or photon-induced contributions, which may or may not be included in the measurement.

Regarding the lepton definition, this is the choice one makes
when measurements are performed based on MC-Born leptons and the LO angular
decomposition. The problem is not so much that these are seemingly ill-defined beyond
LO EW. The problem is more that it is practically impossible to correctly interpret
them as pseudo-observables because their definition interpreted as a Born
projection is intractably complicated, as discussed before.

Once $\sigma_{\rm nonf}$ can no longer be neglected,  we need a suitable lepton
definition beyond the factorized limit, which allows us to obtain
$\sigma_{\rm nonf}$ at fixed order from the difference to the
full off-shell calculation.%
\footnote{%
Beyond fixed order, fully incorporating QCD and QED ISR and FSR resummations
into the nonfactorizable corrections will require some generalization of $q_T$
resummation to the full $2\to2$ dijet-like process, and which will also depend
on the specific lepton definition.}
One option is to fall back to dressed or bare leptons,
which however reintroduces their drawbacks discussed before.
Alternatively, one could generalize the definition of Born-projected leptons
to account for the incoming state as well, which will require a procedure for clustering
photons with both the final-state leptons as well as the initial state directions.
That is, the Born projection would now be onto a full $2\to 2$ Born phase-space point.
This makes it fully well defined also for initial-final interference effects.
An important requirement on this generalized Born projection would be that in the factorized
limit it reduces to a valid Born projection for the decay up to small nonfactorizable
corrections. One would hope that such generalized Born-projected leptons would still
avoid enhanced QED FSR corrections and minimize the effect of the FSR smearing out
the resonance peak. We leave these issues for future investigations.

\section{Born-Projected Leptons and Angular Decomposition}
\label{sec:bornproj}

In this section, we supply further details for the discussion of Born-projected
leptons in \sec{lepton_definitions} and derive the final results given there.
In \sec{def-bornproj}, we discuss in more depth the definition of Born-projected
leptons. In \sec{angular-decomp}, we provide a proof of the angular
decomposition of the leptonic tensor. In \sec{helicity-decomp}, we review the
helicity decomposition of the hadronic tensor. Finally in \sec{hel-ang-rel}, we
discuss their relation and derive the final angular decomposition of the cross
section.

\subsection{Definition of Born-Projected Leptons}
\label{sec:def-bornproj}

\subsubsection{Kinematics}
\label{sec:BPL-kinematics}

We start by collecting some relevant kinematical relations.
To describe the general two-body kinematics, we define two reference vectors
\begin{equation}
t^\mu = \frac{1}{Q} q^\mu = (1, \vec 0)_{\rm CS}
\,,\qquad
n_L^\mu = (0, \vec n_L)_{\rm CS}
\,,\end{equation}
where $Q \equiv \sqrt{q^2}$ and $(\ldots)_{\rm CS}$ denotes the momentum
components in the Collins-Soper frame. They satisfy
\begin{equation}
t^2 = 1,
\qquad
n_L^2 = - 1,
\qquad
t \cdot n_L = 0
\,.\end{equation}
In terms of these, the Born lepton momenta $P_{1,2}$ subject to the constraint
$q = P_1 + P_2$ are given by
\begin{gather} \label{eq:born-momenta}
P^\mu_{1, 2}
= \frac{Q}{2} \Bigl[
  x_{1, 2}(q^2, P_1^2, P_2^2) \, t^\mu
  \pm \lambda(q^2, P_1^2, P_2^2)\, n_L^\mu
\Bigr]
\,,\\
x_{1, 2}(q^2, P_1^2, P_2^2) = 1 + \frac{P_{1, 2}^2 - P_{2, 1}^2}{q^2}
\,,\qquad
\lambda(q^2, P_1^2, P_2^2) = \frac{1}{q^2}\sqrt{(q^2 - P_1^2 - P_2^2)^2 - 4 P_1^2 P_2^2}
\,.\nn
\end{gather}
Thus, $(P_1, P_2)$ are fully specified by $(q, \theta, \varphi, P_1^2, P_2^2)$,
where the Collins-Soper angles $(\theta, \varphi)$ are the spherical coordinates
of $\vec n_L$ in the Collins-Soper frame.
In the limit $P_{1,2}^2 = 0$ we have $x_{1,2}(q^2, 0, 0) = 1$ and $\lambda(q^2, 0, 0) = 1$
so $P_{1,2}^\mu = (Q/2)(t^\mu \pm n^\mu_L)$.

To change between the two sets of variables we use
\begin{align}
\df^4 P_1\,\df^4 P_2
&= \frac{\lambda(q^2, P_1^2, P_2^2)}{8}\,\df\Omega\,\df^4(P_1 + P_2)\,\df P_1^2\,\df P_2^2
\,,\end{align}
where $\df\Omega \equiv \df\cos\theta\, \df\varphi$.
The differential quantities introduced in \sec{lepton_definitions} are
related by
\begin{align} \label{eq:P1P2_to_thetaphi}
\sigma_{\rm fact}(q, \theta, \varphi)
&\equiv \frac{\df\sigma}{\df^4 q\, \df\cos\theta\, \df\varphi}
\,,\qquad
\sigma_{\rm fact}(P_1, P_2)
\equiv \frac{\df\sigma}{\df^4 P_1\, \df^4 P_2}
\,,\nn\\
\sigma_{\rm fact}(q, \theta, \varphi)
&= \frac{1}{8} \int\!\df P_1^2\, \df P_2^2\, \lambda(q^2, P_1^2, P_2^2)\, \sigma_{\rm fact}(P_1, P_2)
\,,\end{align}
and analogously
\begin{align}
F^{\mu\nu}(q, \theta, \varphi)
&= \frac{1}{8}  \int\!\df P_1^2\, \df P_2^2\, \lambda(q^2, P_1^2, P_2^2)\, F^{\mu\nu}(P_1, P_2)
\,.\end{align}

So far, we have assumed generic off-shell lepton momenta. If the lepton definition
is required to produce on-shell momenta, $P_{1,2}^2 = m_{1,2}^2$, this imposes
two additional constraints on the projection. In this case, we can rewrite the
lepton measurement as
\begin{align} \label{eq:on_shell_measurement}
&\delta^4[P_1 - \cP_1(\Phi_L)]\,\delta^4[P_2 - \cP_2(\Phi_L)]
\nn\\ &\qquad
= \frac{8}{\lambda(q^2, P_1^2, P_2^2)}\, \delta^2[\Omega - \hat \Omega(\Phi_L)]\,\delta(P_1^2 - m_1^2)\,\delta(P_2^2 - m_2^2)\, \delta^4(q - P_1 - P_2)
\,,\end{align}
where $\Omega$ represents the orientation of $\vec n_L$. Hence, in the on-shell
case, the Born projection reduces to choosing this orientation, whilst the
energies and total three-momenta are determined by the on-shell
and Born four-momentum conditions. In other words,
choosing a specific on-shell Born projection amounts to choosing a specific definition of
the angles in the vector-boson rest frame in terms of which the angular decomposition
is carried out.

Plugging \eq{on_shell_measurement} into \eq{Fmunu_general},
$F^{\mu\nu}(P_1, P_2)$ becomes proportional to $\delta(P_{1,2}^2 - m_{1,2}^2)$,
\begin{align}
F^{\mu\nu}(P_1, P_2)
&= \frac{8}{\lambda(q^2, m_1^2, m_2^2)}\,\delta(P_1^2 - m_1^2)\,\delta(P_2^2 - m_2^2)
\int\!\dd{\Phi_L(q)}\, \L^{\mu \nu}(\Phi_L)\, \delta^2[\Omega - \hat \Omega(\Phi_L)]
\,,\end{align}
and $F^{\mu\nu}(q, \theta, \varphi)$ reduces to
\begin{align}
F^{\mu\nu}(q, \theta, \varphi)
&= \int\!\dd{\Phi_L(q)}\, \L^{\mu \nu}(\Phi_L)\,
\delta^2[\Omega - \hat \Omega(\Phi_L)]
\,.\end{align}
In the off-shell case, $F^{\mu\nu}$ simply depends on the two additional free variables
$P_1^2(\Phi_L)$ and $P_2^2(\Phi_L)$.
Since they are scalars, they do not affect the Lorentz tensor structure
of the angular decomposition. Therefore, the only difference now compared to the
on-shell case is that the leptonic structure functions and resulting angular coefficients in general
also depend on $P_{1,2}^2$. If the leptonic measurement $\O(P_1, P_2)$ allows for
off-shell lepton momenta but does not put an explicit constraint on $P_{1,2}^2$,
they can be integrated over. In that case, the difference to the on-shell case
becomes largely a matter of practical or calculational convenience.

\subsubsection{Clustering Procedures}

We now discuss general procedures for constructing the Born projection.
The possibilities for such a construction are actually quite general.
Any two maps $\cP_1(\Phi_L)$
and $\cP_2(\Phi_L)$ that satisfy the relation~\eqref{eq:BPL_condition}
and that are IR safe are valid projections. As there
are many conceivable ways for doing so, our discussion here is not meant to be
exhaustive.

We first consider a generic off-shell projection, which we can think
of as clustering the leptonic final state $L$ into two disjoint sets $L_1$ and
$L_2$ with $L = L_1 \cup L_2$. Broadly speaking, we can distinguish two kinds of
strategies for doing so:
\begin{itemize}
\item[a)] We can use a local or iterative clustering procedure analogous to a QCD jet
algorithm, where in each iteration step the photon that is closest to any lepton
(according to some distance measure) is clustered with that lepton, adding its
momentum to the lepton momentum. This proceeds until all photons are clustered
with one of the leptons.

\item[b)] We can use a global partitioning scheme, where we
pick a seed axis $\vec n$ and partition $L$
into two hemispheres based on whether each particle is closer to
$\vec n$ or $-\vec n$ (according to some distance measure).
The final lepton momenta $P_{1,2}$ are then given by the total four-momentum
in each hemisphere.
Depending on the axis choice and distance measure, the direction of $\vec P_1$
after partitioning is in general not guaranteed to align with $\vec n$. We then
update the axis to align with $\vec P_1$ and repeat the partitioning until
either a stable solution is obtained or some other stopping criterion is met
(the simplest being a certain maximum number of axis updates).
\end{itemize}
We can also combine these, e.g., by using the final lepton direction resulting
from a) as the seed axis for b). Regardless of the precise procedure adopted, the
resulting lepton momenta $P_{1,2}$, will be off shell and overall four-momentum
conservation guarantees that they satisfy $q = P_1 + P_2$.%
\footnote{%
This holds as long as the four-momenta of all particles in $L_{1,2}$ are simply
added up to obtain the final $P_{1,2}$.
In principle, other schemes are possible to recombine the four-momenta.
For example, during an iterative clustering one might want to always
keep the intermediate combined lepton momentum on shell.
Since other recombination schemes necessarily violate four-momentum
conservation in intermediate steps, the overall four-momentum conservation
is not necessarily guaranteed and needs to be explicitly enforced.
}

We also have to ensure that the clustering produces a valid dilepton pair, which
means the clustering or partitioning must be suitably flavor aware to avoid
unphysical clusterings. In particular, the primary lepton pair must be excluded
from being clustered together, which would yield an unphysical state containing
only photons. If $L$ contains additional lepton pairs from photon splittings,
they must be clustered by allowed flavors. If there are several lepton pairs of
the primary flavor, the outcome of the clustering procedure effectively serves
to decide which of them is chosen as the primary one.

If an on-shell projection is desired, we can take any off-shell projection and
further project its result onto corresponding on-shell momenta. As mentioned
before, the simplest way of doing so is to retain the final lepton direction in
the Collins-Soper frame and use it to construct the associated on-shell momenta. Thus, the
clustering procedure is effectively used to determine $\vec n_L$. In case b),
when the seed axis is aligned with the total hemisphere momenta, the
partitioning becomes redundant and one simply has $\vec n_L = \vec n$.

\subsubsection{Example Projections}
\label{sec:thrust-proj}

We now give the concrete projections we use for our numerical and analytical
results in \secs{result}{calculation}.

\paragraph{Thrust projection for $Z/\gamma^* \, {\to} \,\, \ell^+ \ell^-$ .}

For $Z/\gamma^* \, {\to} \,\, \ell^+ \ell^-$ we follow the projection given in
\refcite{Ebert:2020dfc}, which uses the thrust axis to determine $\vec n_L$ and
define the angles $(\theta, \varphi)$.
The generic flavor-blind thrust axis is defined as usual,
\begin{equation} \label{eq:def-thrust-axis}
\vec{n}_L
 = \argmin_{\vec{n} \in S^2} \sum_{i \in L} (E_i - \abs{\vec n\cdot \vec p_i})
 = \argmax_{\vec{n} \in S^2} \sum_{i \in L} |\vec{n} \cdot \vec{p}_i|
\,,\end{equation}
where the sum runs over all particles in $L$ and all quantities are defined in
the Collins-Soper frame, for which we use
the boost definition (see \refcite{Ebert:2020dfc} for details).
In the second step above, we exploited that $\sum_{i\in L} E_i = Q$ is independent of $\vec n$.
To make the thrust axis flavor aware,
we simply exclude any direction $\vec{n}$ where both leptons are in the same
hemisphere. With secondary lepton pairs in the final state, we
exclude any direction where the total lepton number
in the two hemispheres is different from $\pm 1$.

Once the axis is determined, the partitioning uses the same underlying metric, namely
\begin{align} \label{eq:thrust-partitioning}
P_1^\mu(\vec n_L) = \sum_{i\in L} p_i^\mu\,\Theta(\vec n\cdot\vec p_i)
\,,\qquad
P_2^\mu(\vec n_L) = \sum_{i\in L} p_i^\mu\,\Theta(- \vec n\cdot\vec p_i) = q^\mu - P_1^\mu(\vec n_L)
\,.\end{align}
One advantage of using the thrust axis and partitioning is that $\vec
P_{1,2}(\vec n_L)$ are always guaranteed to align with $\pm \vec n_L$. Another
computational advantage is that the metric is linear in the momenta. The momenta
in \eq{thrust-partitioning} provide the off-shell version of the thrust
projection. We will use the corresponding on-shell version, which just uses
$\vec n_L$.

For many particles in the final state, the global thrust minimization quickly becomes
computationally nontrivial. In this case,
the repartitioning strategy b) described in the previous subsection provides
a convenient algorithm that starting from some seed axis converges to a local thrust minimum.
For our numerical results in \sec{result} we use the exact thrust minimization for
up to two additional photons in the final state. For three or more photons, we
use the repartitioning strategy until the axis is aligned with the hemisphere momenta.
The seed axis is taken to be aligned along $\vec p_1 - \vec p_2$,
which effectively ensures that the primary leptons are in different hemispheres.

\paragraph{Inclusive projection for $W\!\to\ell\nu$.}

With only a single charged lepton in the Born final state, we can define an even
simpler projection, where all QED FSR is clustered with the charged lepton and
the neutrino's bare momentum is used,
\begin{equation}
P_\nu = p_\nu
\,,\qquad
P_\ell = q - P_\nu
\,.\end{equation}
These are the off-shell momenta. We will use the corresponding on-shell momenta
with the direction
\begin{equation}
\vec n_L = \frac{\vec p_\nu}{\abs{\vec p_\nu}}
\,.\end{equation}

As an aside, one could in principle also consider this type of projection
for an $\ell^+\ell^-$ Born final state, by using a Born or dressed lepton definition
for, say, $P_1$ and cluster the remaining final state with $P_2$ by taking $P_2 = q - P_1$.
Although such a projection would satisfy the angular decomposition and also reconstruct
the vector-boson momentum $q$, it would still yield the enhanced QED FSR corrections
inherent to Born or dressed leptons for single-lepton observables.
Furthermore, such an extremely asymmetric treatment of the two charged leptons
seems quite undesirable in general.

\subsection{Angular Decomposition}
\label{sec:angular-decomp}

With the generalized angular variables
$\theta, \varphi$ defined for the final state $L$,
we can now perform an angular decomposition
and write the Born-projected leptonic tensor $F^{\mu \nu}(q, \theta, \varphi)$
as a combination of the angular functions $g_i(\theta, \varphi)$, analogously to the LO case.
$F^{\mu \nu}(q, \theta, \varphi)$
is a rank-2 Lorentz tensor constructed out of the Lorentz vectors $P_1$ and $P_2$.
By virtue of \eq{born-momenta},
we can equivalently consider it as a general rank-2 Lorentz tensor constructed
out of the two orthogonal Lorentz vectors $t$ and $n_L(\theta, \varphi)$.
Making its dependence on $n_L$ explicit, we can write
\begin{align} \label{eq:F-form-n-general}
    F^{\mu \nu}(q, \theta, \varphi) &
    = \sum_{j} \calF^{\mu \nu}_{j; \alpha_1 \ldots \alpha_j}
    n_L^{\alpha_1} \cdots n_L^{\alpha_j}
    \nn \\&
    = \calF_{0}^{\mu \nu}
    + \calF^{\mu \nu}_{1; \alpha_1} n_L^{\alpha_1}
    + \calF^{\mu \nu}_{2; \alpha_1 \alpha_2} n_L^{\alpha_1} n_L^{\alpha_2}
    + \cdots
    \, .
\end{align}
The coefficient tensors $\calF^{\mu \nu}_{j; \alpha_1 \ldots \alpha_j}$
are independent of $n_L$ and can therefore only be constructed from the vector
$t^\mu$, the metric $g^{\mu\nu}$, and the Levi-Civita tensor $\epsilon^{\mu\nu\rho\sigma}$.
However,
the $\alpha_i$ indices are contracted with $n_L^\alpha$,
which strongly restricts the possible combinations for $\calF_j$.
The orthogonality relation $t \cdot n_L = 0$ prevents the vector $t$
from carrying any of the $\alpha$ indices.
Similarly, if a metric carries two $\alpha$ indices,
their contraction with the corresponding $n_L$ vectors reduces to
\begin{equation*}
    g_{\alpha_i \alpha_j}
    n_L^{\alpha_i} n_L^{\alpha_j}
    = n_L^2 = - 1
    \, ,
\end{equation*}
and therefore removes the two explicit powers of $n_L$.
Thus a metric carrying an $\alpha$
index must also carry either the $\mu$ or $\nu$ index.
Finally, by antisymmetry, a Levi-Civita symbol cannot contain two
indices contracted with $n_L$, since
\begin{equation*}
    \epsilon_{\ldots \alpha_i \ldots \alpha_j \ldots}
    n_L^{\alpha_i} n_L^{\alpha_j} = 0
    \, .
\end{equation*}
And, since there is only one extra available vector, $t$,
any $\epsilon$ must carry at least two free indices.
Consequently, after all reducible contractions have been eliminated,
each remaining $\alpha_i$ index must ultimately be associated with
one of the two free tensor indices $\mu$ and $\nu$.
A rank-2 tensor can therefore contain at most two irreducible powers of $n_L$.
It follows that the expansion terminates at quadratic order,
\begin{equation} \label{eq:F-from-n}
    F^{\mu \nu}(q, \theta, \varphi)
    = \mathcal{F}_0^{\mu \nu}
    + \calF^{\mu \nu}_{1; \alpha_1} n_L^{\alpha_1}
    + \calF^{\mu \nu}_{2; \alpha_1 \alpha_2} n_L^{\alpha_1} n_L^{\alpha_2}
    \, .
\end{equation}
The crucial point is that all the dependence of
$F^{\mu \nu}$ on the angles $\theta$
and $\varphi$ resides in the vector $n_L$.
Since the $\calF_j$ tensors are independent of $n_L$,
they are by definition independent of $\theta$ and $\varphi$.
We can therefore see from \eq{F-from-n} that $F^{\mu \nu}$ can contain
at most 10 angular structures,
\begin{equation*}
    1,
    \quad
    n_x,
    \quad
    n_y,
    \quad
    n_z,
    \quad
    n_x^2,
    \quad
    n_y^2,
    \quad
    n_z^2,
    \quad
    n_x n_y,
    \quad
    n_x n_z,
    \quad
    n_y n_z \, .
\end{equation*}
These are not all independent, since $n_x^2 + n_y^2 + n_z^2 = 1$,
leaving 9 linearly independent angular functions.
Equivalently, these nine functions correspond to the $l = 0$,
$l = 1$, and $l = 2$ spherical components, with dimensions $1 + 3 + 5 = 9$.
This is the usual decomposition of a rank-2 tensor into the trace,
antisymmetric, and traceless-symmetric components.

Thus, the leptonic tensor can be decomposed as
\begin{equation} \label{eq:Fimunu}
    F^{\mu \nu}(q, \theta, \varphi)
    = \frac{3}{16 \pi} \sum_i F_i^{\mu \nu}(q)\, g_i(\theta, \varphi) \, .
\end{equation}
Following the usual conventions,
we define the 9 angular functions $g_i(\theta, \varphi)$ as follows:%
\footnote{%
    The definition used here for $g_0$
    differs from the one used in \refcite{Ebert:2020dfc}.%
}
\begin{gather}
	\begin{array}{rcl@{\quad}rcl}
	g_{-1}(\theta,\varphi)
    	&=& 1+n_z^2
    	= 1+\cos^2(\theta),
	&
	g_0(\theta,\varphi)
    	&=& \dfrac{1}{2}(1-3n_z^2)
    	= \dfrac{1}{2}(1-3\cos^2(\theta)),
	\\[0.5em]
	g_1(\theta,\varphi)
    	&=& 2n_xn_z
    	= \sin(2\theta)\cos(\varphi),
	&
	g_2(\theta,\varphi)
    	&=& \dfrac{1}{2}(n_x^2-n_y^2)
    	= \dfrac{1}{2}\sin^2(\theta)\cos(2\varphi),
	\\[0.5em]
	g_3(\theta,\varphi)
    	&=& n_x
    	= \sin(\theta)\cos(\varphi),
	&
	g_4(\theta,\varphi)
    	&=& n_z
    	= \cos(\theta),
	\\[0.5em]
	g_5(\theta,\varphi)
    	&=& 2n_xn_y
    	= \sin^2(\theta)\sin(2\varphi),
	&
	g_6(\theta,\varphi)
    	&=& 2n_yn_z
    	= \sin(2\theta)\sin(\varphi),
    \end{array}
    \notag \\
    g_7(\theta, \varphi) = n_y = \sin(\theta) \sin(\varphi)
\label{eq:g-func}
\end{gather}
where $g_{3, 4, 7}$ span the $l = 1$ components,
$g_{0, 1, 2, 5, 6}$ span the $l = 2$ components,
while $g_{-1}$ contains both $l = 0$ and $l = 2$ contributions.

Substituting \eq{Fimunu} into \eq{sigmaLO_thetaphi},
we obtain the angular decomposition at the level of the cross section
\begin{align} \label{eq:ang-sigma}
    \sigma_{\rm fact}(q, \theta, \varphi)
    &= \frac{3}{16 \pi} \sum_i \biggl[
        \frac{1}{2 \Ecm^2} \sum_{VV'}
        W_{VV' \, \mu \nu}(q) F^{\mu \nu}_{i, VV'}(q)
    \biggr] g_i(\theta, \varphi)
    \nn \\
    &\equiv \frac{3}{16 \pi} \sum_i \sigma_i(q)\, g_i(\theta, \varphi) \, ,
\end{align}
where $\sigma_i(q)$ are the angular cross sections.

\Eq{F-from-n} can still be simplified quite a bit.
For example, since $t \cdot n_L = 0$,
the coefficient $\calF^{\mu \nu}_{2; \alpha_1 \alpha_2}$ must have the form
$
    \calF^{\mu \nu}_{2; \alpha_1 \alpha_2}
    \sim \delta^\mu_{\alpha_1} \delta^{\vmu \nu}_{\alpha_2}
$.
By imposing the conditions $t_\mu F^{\mu \nu} = t_\nu F^{\mu \nu} = 0$,
we can uniquely write the coefficients in \eq{F-from-n} as
\begin{equation} \label{eq:F-basis}
    \calF_0^{\mu \nu} \sim t^\mu t^\nu - g^{\mu \nu}, \qquad
    \calF^{\mu \nu}_{1; \alpha} \sim
    \epsilon^{\mu \nu}{}_{\alpha \beta} t^\beta,
    \qquad
    \calF^{\mu \nu}_{2; \alpha_1 \alpha_2}
    \sim \delta^\mu_{\alpha_1} \delta^\nu_{\alpha_2} \, .
\end{equation}
This leads us to the expression for the conserved part of the Born-projected
leptonic tensor,
\begin{align} \label{eq:F-decomp}
    F_{VV'}^{\mu \nu}(q, \theta, \varphi) &
    = \frac{3}{8 \pi} \Bigl[
        (t^\mu t^\nu - n_L^\mu n_L^\nu - g^{\mu \nu}) F_{+, VV'}(q^2)
        + (t^\mu t^\nu - g^{\mu \nu}) F_{\spar, VV'}(q^2) \nn \\&
\phantom{=\frac{3}{8 \pi} \Bigl[}
        + \img \epsilon^{\mu \nu}{}_{\alpha \beta} \,
        n_{L}^\alpha \, t^\beta F_{-, VV'}(q^2)
    \Bigr] \nn \\&
    \equiv \frac{3}{8 \pi} \big[
        \mathcal{P}_+^{\mu \nu} F^{\vphantom{\nu}}_{+, VV'}(q^2)
        + \mathcal{P}_\spar^{\mu \nu} F^{\vphantom{\nu}}_{\spar, VV'}(q^2)
        + \mathcal{P}_-^{\mu \nu} F^{\vphantom{\nu}}_{-, VV'}(q^2)
    \big] \, .
\end{align}
The form factors $F_i(q^2)$
are scalar functions that depend only on $q^2$, while the dependence on $n_L$,
and hence the angular variables, is entirely encoded in the projectors
$\mathcal{P}_a^{\mu \nu}$.

\subsection{Helicity Decomposition}
\label{sec:helicity-decomp}

Complementary to the angular decomposition described in the previous section,
we can decompose the leptonic and hadronic tensors in helicity space.
Since they are rank-2 tensors in a 4-dimensional space,
a completely general tensor has $4^2 = 16$ independent components.
However, the three physical polarization vectors of a massive spin-1 boson
span the subspace orthogonal to its four-momentum $q$.

If the leptonic and hadronic tensors are conserved,
their contractions with $q^\mu$ vanish, and they can therefore be restricted
to this subspace.
In this case, only $3^2 = 9$ independent components are required.
For massive electroweak gauge bosons, however, the corresponding currents
need not be conserved in general, and additional components proportional
to $q^\mu$ or $q^\nu$ may be present.
In the following,
we restrict our attention to the nine-dimensional subspace orthogonal to $q^\mu$.
At LO, these are precisely the only nonzero components for massless leptons.
Thus, even if massive leptons are considered,
the nonconserved terms are suppressed by the lepton masses.
At higher-order EW, they can become nonzero even in the massless case.
However, since they must vanish for on-shell vector bosons,
they belong to the nonresonant terms and are suppressed by $1 - q^2 / m_V^2$.

Following the CS tensor decomposition of \refcite{Ebert:2020dfc}, we
define two transverse polarizations $\epsilon_{\pm}$
and a longitudinal polarization $\epsilon_0$,
which in the Collins-Soper frame are given by
\begin{equation}
 \epsilon^\mu_{\pm} = \frac{1}{\sqrt{2}}(0, 1, \mp \img, 0)_{\rm CS}
 \,,\qquad
    \epsilon^\mu_0 = (0, 0, 0, 1)_{\rm CS} \, .
\end{equation}
They span the three-dimensional vector space orthogonal to $q^\mu$.
Their outer products therefore span the corresponding
9-dimensional space of rank-2 tensors.
A convenient basis for this space is given by the following nine projectors:
\begin{gather}
    \begin{array}{rcl@{\quad} rcl}
    P_{-1}^{\mu \nu}
    &=& \frac{1}{2} \left(
        \epsilon_+^{* \mu} \epsilon_+^\nu + \epsilon_-^{* \mu} \epsilon_-^\nu
    \right),
    &
    P_{0}^{\mu \nu} &=& \frac{1}{2} \epsilon_0^{* \mu} \epsilon_0^\nu,
    \\[0.5em]
    P_{1}^{\mu \nu}
    &=& \frac{-1}{2 \sqrt{2}} \left(
        \epsilon_+^{* \mu} \epsilon_0^\nu
        + \epsilon_0^{* \mu} \epsilon_+^\nu
        + \epsilon_-^{* \mu} \epsilon_0^\nu
        + \epsilon_0^{* \mu} \epsilon_-^\nu
    \right),
    &
    P_{2}^{\mu \nu}
    &=& \frac{-1}{4} \left(
        \epsilon_+^{* \mu} \epsilon_-^\nu + \epsilon_-^{* \mu} \epsilon_+^\nu
    \right),
    \\[0.5em]
    P_{3}^{\mu \nu}
    &=& \frac{-1}{4 \sqrt{2}} \left(
        \epsilon_+^{* \mu} \epsilon_0^\nu
        + \epsilon_0^{* \mu} \epsilon_+^\nu
        - \epsilon_-^{* \mu} \epsilon_0^\nu
        - \epsilon_0^{* \mu} \epsilon_-^\nu
    \right),
    &
    P_{4}^{\mu \nu}
    &=& \frac{1}{4} \left(
        \epsilon_+^{* \mu} \epsilon_+^\nu - \epsilon_-^{* \mu} \epsilon_-^\nu
    \right),
    \\[0.5em]
    P_{5}^{\mu \nu}
    &=& \frac{\img}{2} \left(
        \epsilon_+^{* \mu} \epsilon_-^\nu - \epsilon_-^{* \mu} \epsilon_+^\nu
    \right),
    &
    P_{6}^{\mu \nu}
    &=& \frac{\img}{2 \sqrt{2}} \left(
        \epsilon_+^{* \mu} \epsilon_0^\nu
        - \epsilon_0^{* \mu} \epsilon_+^\nu
        - \epsilon_-^{* \mu} \epsilon_0^\nu
        + \epsilon_0^{* \mu} \epsilon_-^\nu
    \right),
    \end{array}
    \notag \\
    P_{7}^{\mu \nu}
    = \frac{\img}{4 \sqrt{2}} \left(
        \epsilon_+^{* \mu} \epsilon_0^\nu
        - \epsilon_0^{* \mu} \epsilon_+^\nu
        + \epsilon_-^{* \mu} \epsilon_0^\nu
        - \epsilon_0^{* \mu} \epsilon_-^\nu
    \right)
\,,\end{gather}
which is the basis used in \refcite{Ebert:2020dfc}.
The projectors are chosen to map onto the standard angular structures $g_i$ (except for $i = 0$),
to isolate the leading-power contributions (into the $i = -1, 4$ components),
and to be mutually orthogonal. That is, they are their own inverses up to a normalization factor,
$P_h^{\mu\nu} \tilde P_{h'\,\mu\nu} = \delta_{hh'}$, with
\begin{equation}
\begin{array}{rcl@{\qquad}rcl@{\qquad}rcl}
\tilde{P}_{-1}^{\mu \nu}
    &=& 2 P_{-1}^{\mu \nu},
&
\tilde{P}_{0}^{\mu \nu}
    &=& 4 P_{0}^{\mu \nu},
&
\tilde{P}_{1}^{\mu \nu}
    &=& 2 P_{1}^{\mu \nu},
\\[0.5em]
\tilde{P}_{2}^{\mu \nu}
    &=& 8 P_{2}^{\mu \nu},
&
\tilde{P}_{3}^{\mu \nu}
    & = & - 8 P_{3}^{\mu \nu},
&
\tilde{P}_{4}^{\mu \nu}
    & = & - 8 P_{4}^{\mu \nu},
\\[0.5em]
\tilde{P}_{5}^{\mu \nu}
    & = & 2 P_{5}^{\mu \nu},
&
\tilde{P}_{6}^{\mu \nu}
    & = & 2 P_{6}^{\mu \nu},
&
\tilde{P}_{7}^{\mu \nu}
    &=& - 8 P_{7}^{\mu \nu}
    \, .
\end{array}
\end{equation}

Of course, any basis spanning the transverse tensor space would be equally valid.
In \sec{lepton_definitions} we used a slightly different basis, defined as
\begin{align}
\Pi^{\mu \nu}_{\rm incl} & = P^{\mu \nu}_{-1}
\,,\qquad
 \Pi^{\mu \nu}_0 = P_0^{\mu \nu} - \frac{1}{2} P_{-1}^{\mu \nu}
\,,\qquad
 \Pi^{\mu \nu}_{i\geq 1} = P^{\mu \nu}_{i\geq 1}
\,,\end{align}
which is convenient for our purposes as it maps directly onto the
standard angular structures $g_i(\theta, \varphi)$ in \eq{g-func}.
Similarly, their inverse projectors are given by
\begin{equation} \label{eq:helicity-proj}
\tilde{\Pi}^{\mu \nu}_{\rm incl}
= \tilde{P}^{\mu \nu}_{-1} + \frac{1}{2} \tilde{P}^{\mu \nu}_0
\,,\qquad
\tilde{\Pi}^{\mu \nu}_0
= \tilde{P}^{\mu \nu}_0
\,,\qquad
\tilde{\Pi}^{\mu \nu}_{i\geq 1}
= \tilde{P}^{\mu \nu}_{i\geq 1}
\,.\end{equation}
We now decompose the hadronic and leptonic tensors into 9 components%
\footnote{%
    The $\Pi_{\mu\nu}$ basis has been chosen such that the components $W_{\rm incl}$
    and $W_i$ are the same as in \refcite{Ebert:2020dfc}
    regardless of the basis used.
}
\begin{equation}
\begin{aligned}
    W^{\mu \nu}(q) &= \sum_h \Pi_h^{\mu \nu} W^\vmu_h(q)
    \,,\qquad &
    W^\vmu_h(q) &= \tilde{\Pi}_h^{\mu \nu} W_{\mu \nu}(q)
    \,,\\
    F^{\mu \nu}(q, \theta, \varphi) &= \sum_h \tilde{\Pi}_h^{\mu \nu} F^\vmu_h(q, \theta, \varphi)
    \,,\qquad &
    F^\vmu_h(q, \theta, \varphi) &= \Pi_h^{\mu \nu} F_{\mu \nu}(q, \theta, \varphi) \, .
\end{aligned}
\end{equation}
Substituting this into \eq{sigmaLO_thetaphi}, we obtain the helicity decomposition
of the cross sections,
\begin{align} \label{eq:hel-sigma}
    \sigma_{\rm fact}(q, \theta, \varphi)
    =
        \frac{1}{2 \Ecm^2} \sum_{h} \sum_{VV'} W_{h, VV'}(q)
        F_{h, VV'}(q, \theta, \varphi)
    \equiv \sum_h \sigma_h(q, \theta, \varphi)
\,,\end{align}
where $\sigma_h(q, \theta, \varphi)$ are the helicity cross sections.

Unlike the angular decomposition discussed in the previous section,
the helicity decomposition does not rely on a two-particle leptonic final state
and therefore does not need to be modified in the presence of FSR.
For the transverse sector considered here, it follows directly from
the factorization of the hadronic and leptonic tensors in \eq{lep-hadr-fact}.
Their rank-2 Lorentz structure, in turn, follows from the fact
that the intermediate boson has spin 1 and that its polarization is
described by a four-vector $\epsilon^\mu_\lambda$.

The angular decomposition, on the other hand, requires more than
the existence of a rank-2 leptonic tensor.
It additionally assumes an effective two-particle kinematics,
so that the angular dependence can be expressed entirely in terms of
the vectors $t$ and $n_L$, as in~\eq{F-from-n}.
For a radiative leptonic final state,
the Born projection provides precisely such a mapping
onto a 2-particle phase space.

In this sense,
the helicity decomposition is more general than the angular decomposition.
In particular, there is no need to introduce Born-projected leptons
in order to define the helicity components,
which are already well-defined for an arbitrary final state $L$,
as we already mentioned in the discussion following \eq{sigmai_beyondLO}.
By contrast, the angular decomposition is more restrictive,
since the conventional decomposition in terms of a single pair of angles,
$\theta$ and $\varphi$, presupposes two-particle kinematics.
At the same time, it provides additional information by making
the angular dependence of the final state explicit.
The definition of Born-projected leptons is therefore useful because
it allows us to recover such angular decomposition
even for arbitrary radiative final states.

We can combine the two decompositions by taking the tensors
$F_i^{\mu \nu}$ appearing in \eq{Fimunu}
and decomposing each of them into nine helicity components, giving the relation
\begin{equation} \label{eq:F_hi}
    F^{\mu \nu}(q, \theta, \varphi)
    = \frac{3}{16 \pi} \sum_{h, i}
    \tilde{\Pi}_h^{\mu \nu}\, F^\vmu_{h i}(q^2)\,
    g^\vmu_i(\theta, \varphi) \, .
\end{equation}
This formula is the most general case of
\eqs{Fmunu_angular}{Fmunu_angular_general}.
With it we can rewrite the angular
and helicity cross sections from \eqs{ang-sigma}{hel-sigma} as
\begin{align}
    \sigma_i(q)
    &= \frac{1}{2 \Ecm^2} \sum_h \sum_{VV'} W_{h, VV'}(q)\,
    F^\vmu_{h i, VV'}(q^2)
\,,\nn\\
    \sigma_h(q, \theta, \varphi)
    &= \frac{1}{2 \Ecm^2} \sum_i \sum_{VV'}
    W_{h, VV'}(q)\, F_{h i, VV'}(q^2)\, g_i(\theta, \varphi) \, .
\end{align}

Actually, as we can see in \eq{Fmunu_angular_general},
almost all the nondiagonal entries from $F_{h i}(q^2)$ vanish.
This is due to the specific choices for $\tilde{\Pi}_h$ and $g_i$.
We will see in the next section that,
in fact, there exist bases for the projectors
and angular functions that completely diagonalize the $F_{h i}(q^2)$ matrix.

\subsection{Relation Between the Decompositions}
\label{sec:hel-ang-rel}

The fact that there are exactly nine coefficients in both the angular
and the helicity decompositions is not a coincidence.
Both decompositions are consequences
of the spin-1 nature of the intermediate resonance.
In particular, as we saw in the previous sections,
both decompositions follow from the fact that the leptonic tensor has rank-2.
This suggests a clear relation between the two decompositions,
even if they act on two different spaces.
The helicity decomposition tells us that $F^{\mu \nu}(q, \theta, \varphi)$
has only 9 components in the 16-dimensional space of rank-2 tensors,
while the angular decomposition tells us that it has only 9 components
in the infinite-dimensional space of functions $f(\theta, \varphi)$.
However, there is a one-to-one correspondence between the
coefficients of the two decompositions
if one respects the spherical symmetry of the problem.

For the angular decomposition,
we already saw in \sec{angular-decomp} that the angular functions
$g_i$ are linear combinations of the spherical harmonics, $Y_l^m$.
The spherical harmonics have well-defined angular momentum numbers
and transform nicely under rotations; thus, they serve as a well-behaved basis.

For the helicity decomposition, we saw that tensor $F^{\mu \nu}$
can be written as a combination of nine tensors
$\tilde{\Pi}$ defined in terms of the polarization tensors $\epsilon_\lambda$.
Since the polarizations carry well-defined angular momentum,
it is natural to construct these tensors
using the Clebsch-Gordan coefficients, yielding
\begin{equation}
    \tilde{\Pi}^{\mu \nu}_{(j, m)}
    = \sum_{\lambda, \lambda'} (-1)^{(1 - \lambda)(1 - \lambda')}
    C^{j, m}_{1, \lambda; 1, \lambda'}
    \epsilon_{-\lambda}^{* \mu} \epsilon_{\lambda'}^{\nu}
    \, .
\end{equation}
The explicit expressions for these tensors are given by
\begin{equation}
\begin{array}{rcl@{\qquad}rcl}
\tilde{\Pi}^{\mu \nu}_{(2, 2)}
    &=& \epsilon_-^{*\mu}\epsilon_+^\nu,
&
\tilde{\Pi}^{\mu \nu}_{(2, 1)}
    &=& \dfrac{1}{\sqrt{2}}
    \left(
        \epsilon_-^{*\mu}\epsilon_0^\nu
        + \epsilon_0^{*\mu}\epsilon_+^\nu
    \right),
\\[0.5em]
\tilde{\Pi}^{\mu \nu}_{(2, 0)}
    &=& \dfrac{1}{\sqrt{6}}
    \left(
        \epsilon_-^{*\mu}\epsilon_-^\nu
        - 2\epsilon_0^{*\mu}\epsilon_0^\nu
        + \epsilon_+^{*\mu}\epsilon_+^\nu
    \right),
&
\tilde{\Pi}^{\mu \nu}_{(2, - 1)}
    &=& \dfrac{1}{\sqrt{2}}
    \left(
        \epsilon_0^{*\mu}\epsilon_-^\nu
        + \epsilon_+^{*\mu}\epsilon_0^\nu
    \right),
\\[0.5em]
\tilde{\Pi}^{\mu \nu}_{(2, - 2)}
    &=& \epsilon_+^{*\mu}\epsilon_-^\nu,
&
\tilde{\Pi}^{\mu \nu}_{(1, 1)}
    &=& \dfrac{1}{\sqrt{2}}
    \left(
        \epsilon_-^{*\mu}\epsilon_0^\nu
        - \epsilon_0^{*\mu}\epsilon_+^\nu
    \right),
\\[0.5em]
\tilde{\Pi}^{\mu \nu}_{(1, 0)}
    &=& \dfrac{1}{\sqrt{2}}
    \left(
        \epsilon_-^{*\mu}\epsilon_-^\nu
        - \epsilon_+^{*\mu}\epsilon_+^\nu
    \right),
&
\tilde{\Pi}^{\mu \nu}_{(1, - 1)}
    &=& \dfrac{1}{\sqrt{2}}
    \left(
        \epsilon_0^{*\mu}\epsilon_-^\nu
        - \epsilon_+^{*\mu}\epsilon_0^\nu
    \right),
\\[0.5em]
\multicolumn{6}{c}{
    \tilde{\Pi}^{\mu \nu}_{(0, 0)}
    = \dfrac{1}{\sqrt{3}}
    \left(
        \epsilon_-^{*\mu}\epsilon_-^\nu
        + \epsilon_0^{*\mu}\epsilon_0^\nu
        + \epsilon_+^{*\mu}\epsilon_+^\nu
    \right)
    \, ,
}
\end{array}
\end{equation}
while their inverses,
which serve as the projectors to project the tensor into a specific component,
are given by $\Pi^{\mu \nu}_{(j, m)} = (-1)^j \tilde{\Pi}^{\mu \nu}_{(j, - m)}$
and satisfy
\begin{equation}
    \tilde{\Pi}_{(j, m)}^{\mu \nu}\, \Pi^\vmu_{(j', m') \mu \nu}
    = \delta^\vmu_{j, j'}\, \delta^\vmu_{m, m'}
    \, .
\end{equation}

Since both the helicity
and angular components can be labelled with angular momentum
numbers $(j, m)$, it is logical to expect a one-to-one
relation between the components with equal numbers.
In particular, one can check that indeed the two bases satisfy the relation
\begin{equation}
    F^{\mu \nu}(q, \theta, \varphi)
    = \sum_{j, m} \lambda_{(j, m)}(q^2)\,
    \tilde{\Pi}^{\mu \nu}_{(j, m)}\, Y_j^{m}(\theta, \varphi) \, ,
\end{equation}
where the coefficients $\lambda_{(j, m)}$ are given by
\begin{equation}
    \lambda_{(j, m)} = \sqrt{\frac{3}{8 \pi}} \begin{pmatrix}
        -\frac{F_+}{\sqrt{5}}, & \frac{F_+}{\sqrt{5}},
        & \frac{F_+}{\sqrt{5}}, & - \frac{F_+}{\sqrt{5}},
        & - \frac{F_+}{\sqrt{5}}, & F_-, & F_-, & - F_-,
        & \frac{2 F_+ + 3 F_\spar}{\sqrt{2}}
    \end{pmatrix}
    \, .
\end{equation}
This makes the one-to-one correspondence between the helicity components
and the angular components manifest in the $(j,m)$ basis.
The two decompositions have essentially
the same origin: Since we have a spin-1 resonance,
the amplitudes describe a spin-1 quantum state, and its squared
amplitude can therefore be decomposed according to
$1 \otimes 1 = 0 \oplus 1 \oplus 2$.
Of course, the choice of basis for the helicity
and angular decompositions is a priori arbitrary.
In a generic basis, one must use the form in \eq{F_hi},
where the coefficients $F_{hi}$ are related to $\lambda_{(j, m)}$ by
\begin{equation}
    F_{hi}(q^2)
    = \frac{16 \pi}{3} \sum_{j, m} \left(\mathbf{M}_\Pi\right)_{h}^{(j, m)}
    \lambda_{(j, m)}(q^2) (\mathbf{M}_g)_{i}^{(j, m)} \, ,
\end{equation}
with $\mathbf{M}_\Pi$
and $\mathbf{M}_g$ are the corresponding change-of-basis matrices
\begin{equation}
    \tilde{\Pi}^{\mu \nu}_{(j, m)}
    = \sum_h \left(\mathbf{M}_\Pi\right)_{h}^{(j, m)}
    \tilde{\Pi}^{\mu \nu}_{h}
    \, ,
    \qquad
    Y_j^m(\theta, \varphi)
    = \sum_i (\mathbf{M}_g)_{i}^{(j, m)} g^\vmu_i(\theta, \varphi) \, .
\end{equation}
For the specific bases defined in \eqs{g-func}{helicity-proj}, we obtain
\begin{equation}
    F_{hi} = \begin{pmatrix}
        F_+ + \frac{3}{2} F_\spar & F_\spar & 0 & 0 & 0 & 0 & 0 & 0 & 0 \\
        0 & F_+ & 0 & 0 & 0 & 0 & 0 & 0 & 0 \\
        0 & 0 & F_+ & 0 & 0 & 0 & 0 & 0 & 0 \\
        0 & 0 & 0 & F_+ & 0 & 0 & 0 & 0 & 0 \\
        0 & 0 & 0 & 0 & F_- & 0 & 0 & 0 & 0 \\
        0 & 0 & 0 & 0 & 0 & F_- & 0 & 0 & 0 \\
        0 & 0 & 0 & 0 & 0 & 0 & F_+ & 0 & 0 \\
        0 & 0 & 0 & 0 & 0 & 0 & 0 & F_+ & 0 \\
        0 & 0 & 0 & 0 & 0 & 0 & 0 & 0 & F_- \\
    \end{pmatrix}
    \, .
\end{equation}
This matrix,
when substituted into \eq{F_hi},
exactly corresponds to \eq{Fmunu_angular_general},
and in the LO case where $F_\spar$ vanishes,
it reduces to the diagonal form of \eq{Fmunu_angular}.

\section{Numerical Results}
\label{sec:result}

In this section, we study the numerical performance of Born-projected leptons
and demonstrate that in comparison to bare or dressed leptons they indeed behave
very similarly to MC-Born leptons by closely retaining the Born-level kinematics.
Using $W$ and $Z$ event samples with multiple photon emissions generated by \photos,
we investigate the QED FSR corrections for the different lepton definitions
using several representative leptonic Drell-Yan observables.

\subsection{Numerical Setup}

We use two Drell-Yan event samples with a total of $10^{7}$ events each for
$p p \, {\to} \, Z/\gamma^* \, {\to} \,\, \ell^+ \ell^-$ and
$p p \, {\to} \, W^- \, {\to} \,\, \ell^- \bar{\nu}_\ell$.
The events for the Born processes are generated with\linebreak
\pythia~8.316~\cite{Bierlich:2022pfr}
with the invariant-mass requirements
$60 \GeV \, {<} \, Q \, {<} \, 120 \GeV$ for the $Z$ sample
and $40 \GeV \, {<} \, Q \, {<} \, 120 \GeV$ for the $W^{-}$ sample,
where $Q = \sqrt{q^2}$ denotes the $Z$ or $W$ invariant mass.
No further cuts are applied at generation level.

At the \pythia~parton-level, the QCD and QED
initial-state showers and corresponding matrix-element corrections are turned on,
while QCD and QED final-state showers, multiparton interactions (MPI), and
hadronization are switched off.
This provides an event sample with a nontrivial, realistic $q_T$ spectrum and
a LO EW decay. The final-state leptons produced at this stage are defined to
be the \textbf{MC-Born leptons}.

The \pythia\ events are then passed to \photos~3.64~\cite{Golonka:2005pn, Golonka:2006tw, Davidson:2010ew},
which adds multiple photon emissions from the charged leptons at the decay vertices.
We configure \photos~to generate FSR only, leaving the ISR generated by \pythia\
unchanged. Note that \photos\ generates real photon emissions down to a small cutoff
on the photon energy but without changing the overall cross section,
so in particular no virtual NLO QED corrections are included at any stage.

Starting from the post-FSR events, we reconstruct
bare, dressed, and Born-projected leptons.
The final post-FSR leptons are taken as the \textbf{bare leptons}.
\textbf{Dressed leptons} are obtained by adding to each charged lepton all photons
within a cone of radius $R = 0.1$.
In the $Z$ case, a photon within the cone of both leptons is assigned to the closer one.
\textbf{Born-projected leptons} are obtained using the on-shell projections discussed in
\sec{thrust-proj}, i.e., the flavor-aware thrust projection for $Z/\gamma^* \, {\to} \, \ell^+\ell^-$
and the inclusive projection for $W^- {\to} \, \ell^-\bar\nu_\ell$.%

Note that the result for MC-Born leptons in our setup will by definition always be
identical to the LO QED result, so their QED corrections predicted by \photos\
will always vanish by definition. We stress that this \emph{does not} mean that
MC-Born leptons will have no QED corrections when measured in real data, only
that it is (obviously) not possible to predict corrections not captured by \photos\
by using \photos. This is precisely the conundrum with MC-Born leptons already
discussed in \sec{considerations}.
In a measurement, when the detector-level leptons are corrected to MC-Born level using
a specific MC program, this ``removes'' the QED corrections captured by it, leaving any corrections
not captured by it, such as virtual or other finite nonlogarithmic corrections.
This ties the definition of the measured MC-Born lepton to the specifically used
MC program.

In the following, we only show results for the muon channel,
namely $Z/\gamma^* \, {\to} \, \mu^{+} \mu^{-}$
and $W^{-} {\to} \, \mu^{-} \bar{\nu}_{\mu}$, as they allow a direct comparison
of all four lepton definitions.
We have also performed the same study for electrons, where we observe that
the results for dressed and Born-projected leptons are the same as for muons.

The input parameters used in the simulations are
$\Ecm = 13\TeV$, \textsc{CTEQ6L} parton distribution functions~\cite{Pumplin:2002vw},
and
\begin{equation}
\begin{aligned}
    m_Z & = 91.1876 \GeV \, , \qquad & \Gamma_Z & = 2.4952 \GeV \, , \\
    m_W & = 80.379 \GeV \, , & \Gamma_W & = 2.085 \GeV \, , \\
    m_{\mu} & = 0.10566 \GeV, & G_F & = 1.16637 \times 10^{-5} \GeV^{-2} \, .
\end{aligned}
\end{equation}
For the hard interaction we take $\mu_F = \mu_R = Q$, and
the electromagnetic coupling evaluated at $Q$, $\alpha \equiv \alpha(Q)$.
All \pythia\ options not explicitly listed above are left at their default values.

\subsection{Event Kinematics}

\begin{figure}[t]
\begin{subfigure}{\rescalethreeplots}
\includegraphics[width=\textwidth]{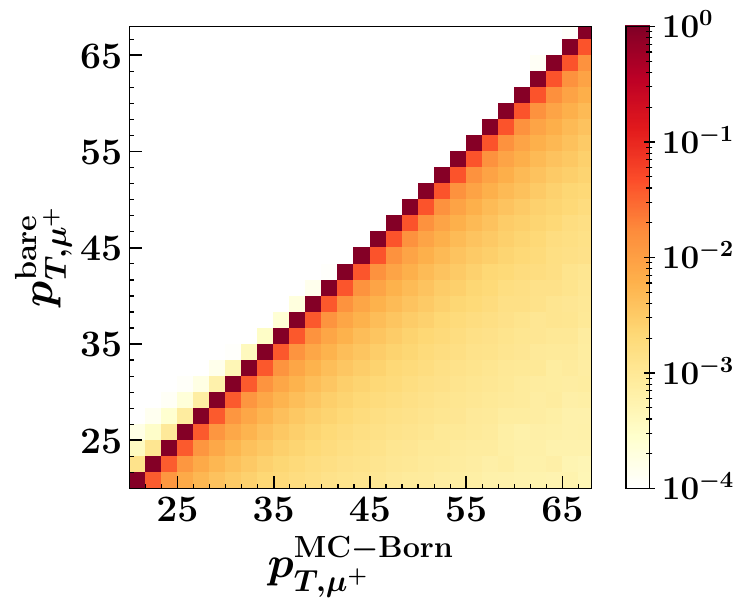}%
\caption{bare leptons}
\end{subfigure}%
\begin{subfigure}{\rescalethreeplots}
\includegraphics[width=\textwidth]{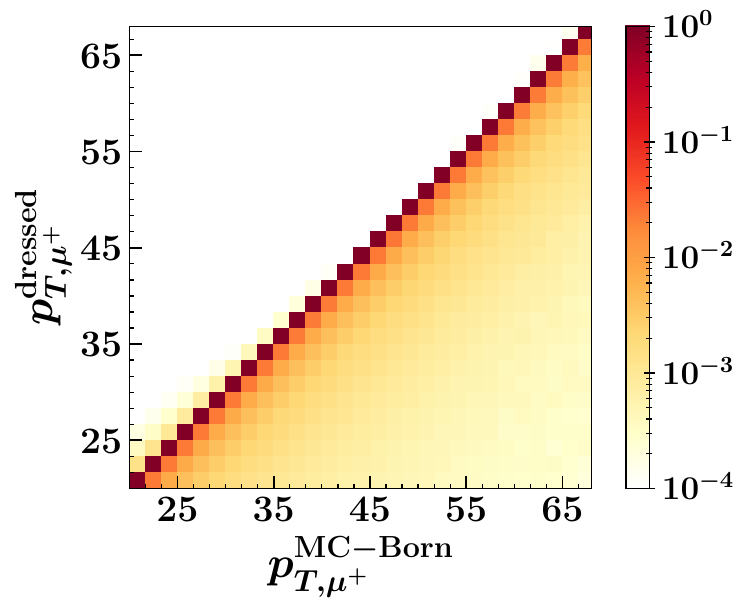}%
\caption{dressed leptons}
\end{subfigure}%
\begin{subfigure}{\rescalethreeplots}
\includegraphics[width=\textwidth]{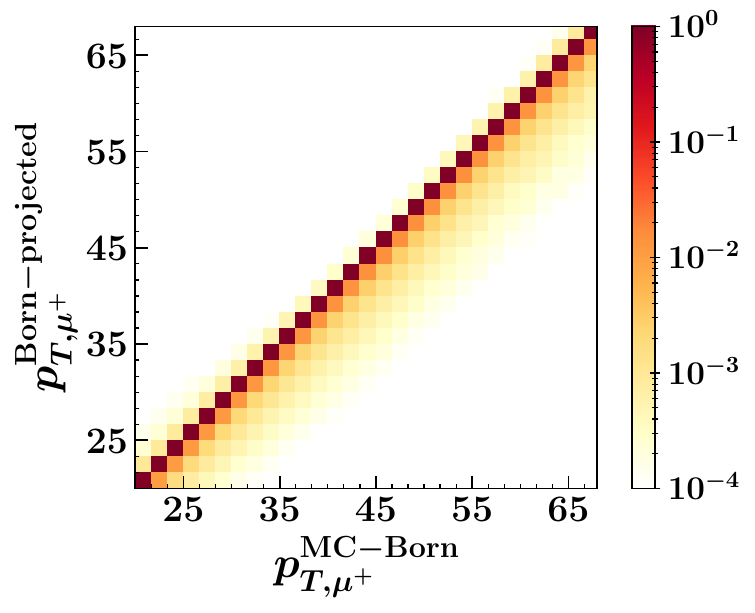}%
\caption{Born-projected leptons}
\end{subfigure}
\caption{%
Comparison of the $\mu^+$ transverse momentum with the corresponding MC-Born value
for different post-FSR lepton definitions in
$Z \, {\to} \, \mu^+ \mu^- \! + n \gamma$ events.
The color scale indicates the normalized event density in each bin.
}
\label{fig:matrix_born_Z}
\end{figure}

\begin{figure}[t]
\begin{subfigure}{\rescalethreeplots}
\includegraphics[width=\textwidth]{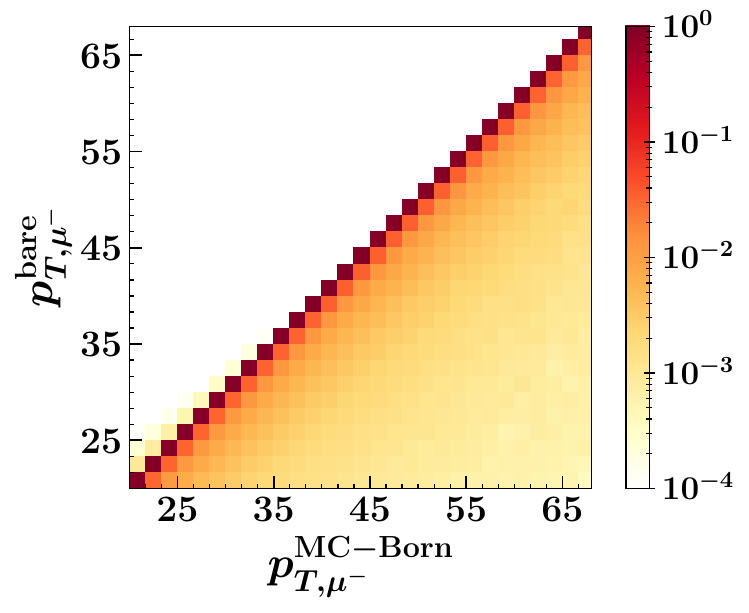}%
\caption{bare leptons}
\end{subfigure}%
\begin{subfigure}{\rescalethreeplots}
\includegraphics[width=\textwidth]{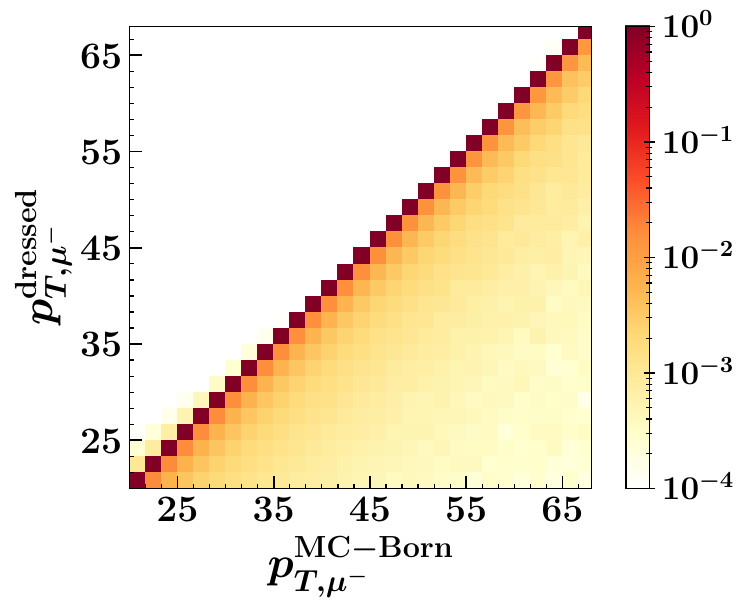}%
\caption{dressed leptons}
\end{subfigure}%
\begin{subfigure}{\rescalethreeplots}
\includegraphics[width=\textwidth]{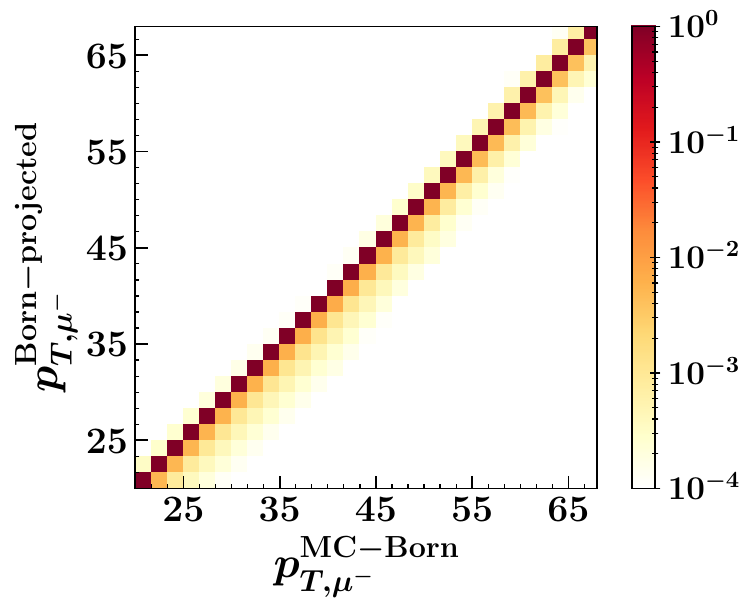}%
\caption{Born-projected leptons}
\end{subfigure}
\caption{%
Comparison of the $\mu^-$ transverse momentum with the corresponding MC-Born value
for different post-FSR lepton definitions in
$W^{-} {\to} \, \mu^-\bar{\nu}_{\mu} + n \gamma$ events.
The color scale indicates the normalized event density in each bin.
}
\label{fig:matrix_born_W}
\end{figure}

We start by comparing the different post-FSR lepton definitions with the
corresponding MC-Born kinematics on an event-by-event basis. In
\figs{matrix_born_Z}{matrix_born_W} we show the post-FSR lepton transverse
momentum, $p_{T,\ell}$, as a
function of the pre-FSR MC-Born lepton $p_T$ for $Z$ and $W$ events,
respectively. The idea is to provide a direct illustration of the kinematic
effects induced by photon radiation for the different post-FSR lepton
definitions compared with the pre-FSR MC-Born configuration.

In each panel, the diagonal corresponds to events for which the lepton $p_T$
obtained with the respective lepton definition agrees with its MC-Born value,
while going away from the diagonal they get more and more different.
As we might expect, bare leptons exhibit a sizeable population below the diagonal,
reflecting all the events where a nontrivial amount of momentum is carried away by FSR photons.
Including nearby photons in the dressed-lepton definition partially compensates for this effect
and consequently there is a somewhat reduced but still sizeable off-diagonal population.
In contrast, Born-projected leptons are much more strongly localized on the diagonal,
with only a small fraction of events next to the diagonal and negligibly few events
far away from it, showing a close agreement between the Born projected and MC-Born
event kinematics.

\subsection{Differential Distributions}

\begin{figure}[t]
\includegraphics[width=0.5\textwidth]{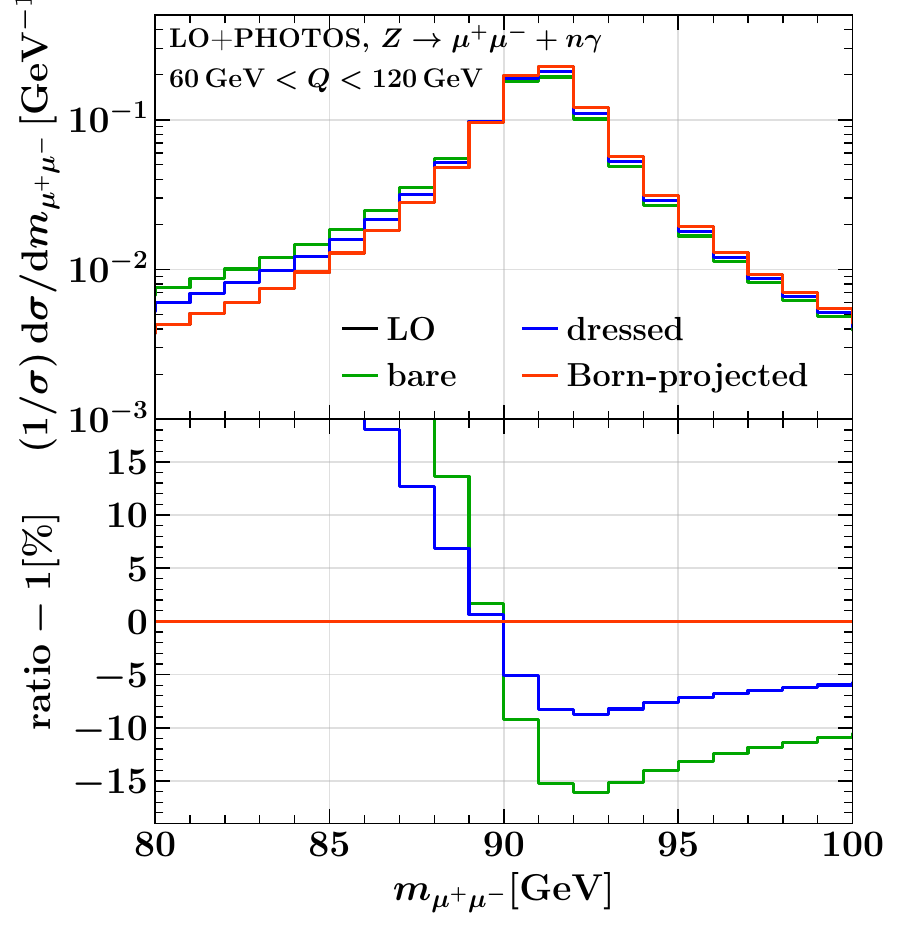}%
\hfill%
\includegraphics[width=0.495\textwidth]{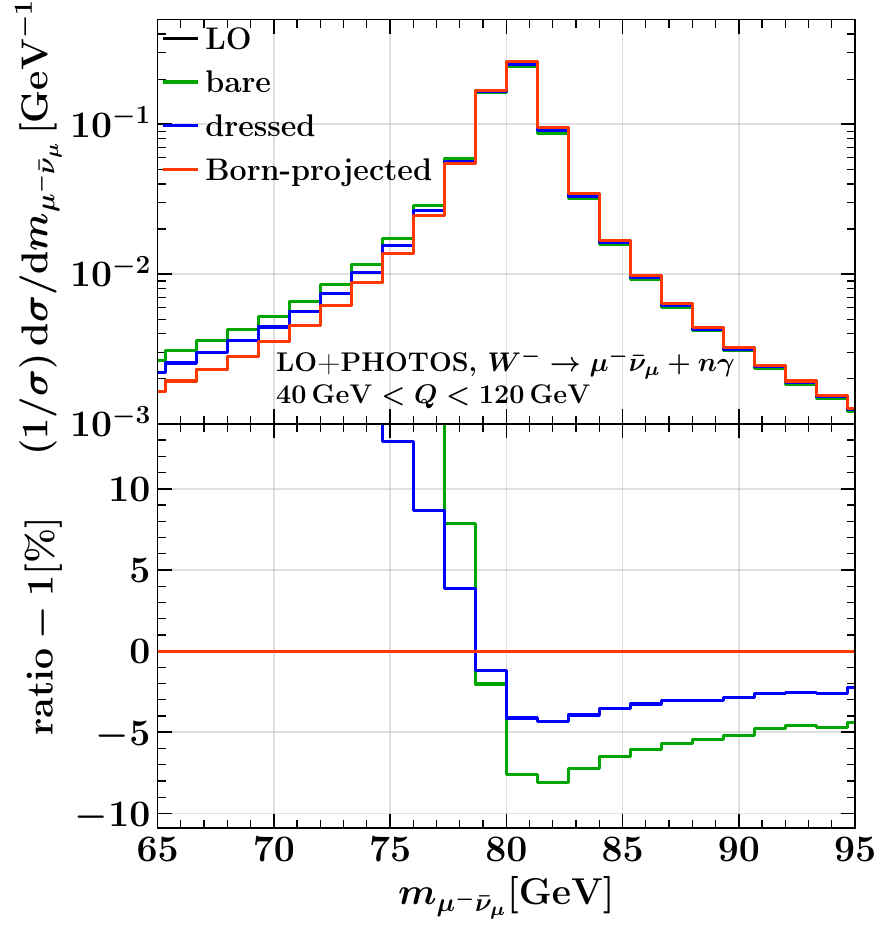}%
\caption{Dilepton invariant-mass distribution at LO QED (black) and after
QED FSR for bare (green), dressed (blue), and Born-projected (red) leptons
for the $Z$ (left) and the $W$ (right).
The lower panels show the relative difference to the LO result.
}
\label{fig:mll_mu}
\end{figure}

\begin{figure}[t]
\includegraphics[width=0.5\textwidth]{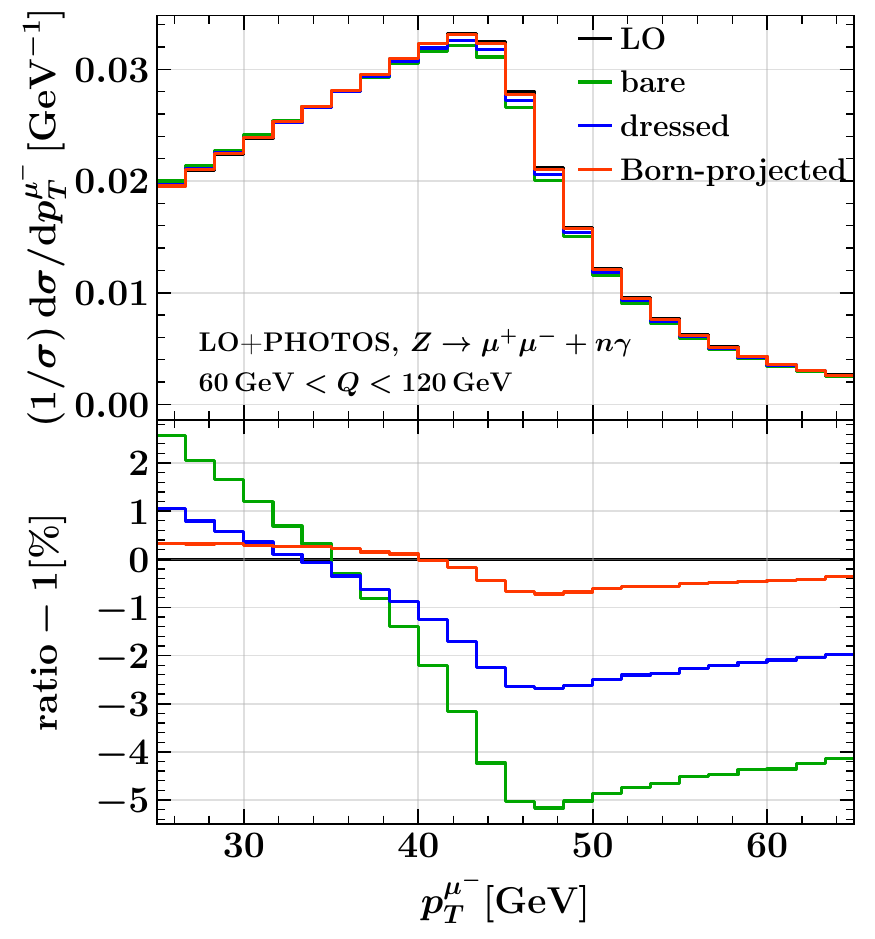}%
\hfill%
\includegraphics[width=0.5\textwidth]{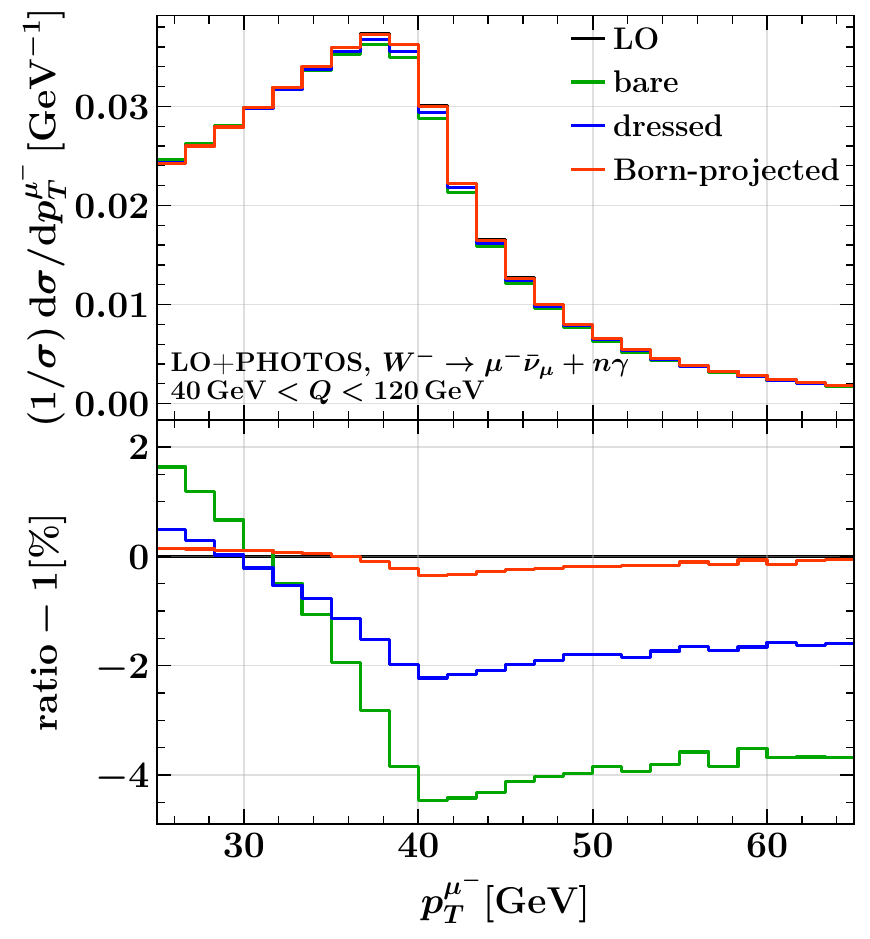}%
\caption{Single charged-lepton $p_T$ distribution at LO QED (black) and after
QED FSR for bare (green), dressed (blue), and Born-projected (red) leptons
for the $Z$ (left) and the $W$ (right).
The lower panels show the relative difference to the LO result.
}
\label{fig:pT_mu}
\end{figure}

\begin{figure}[t]
\includegraphics[width=0.5\textwidth]{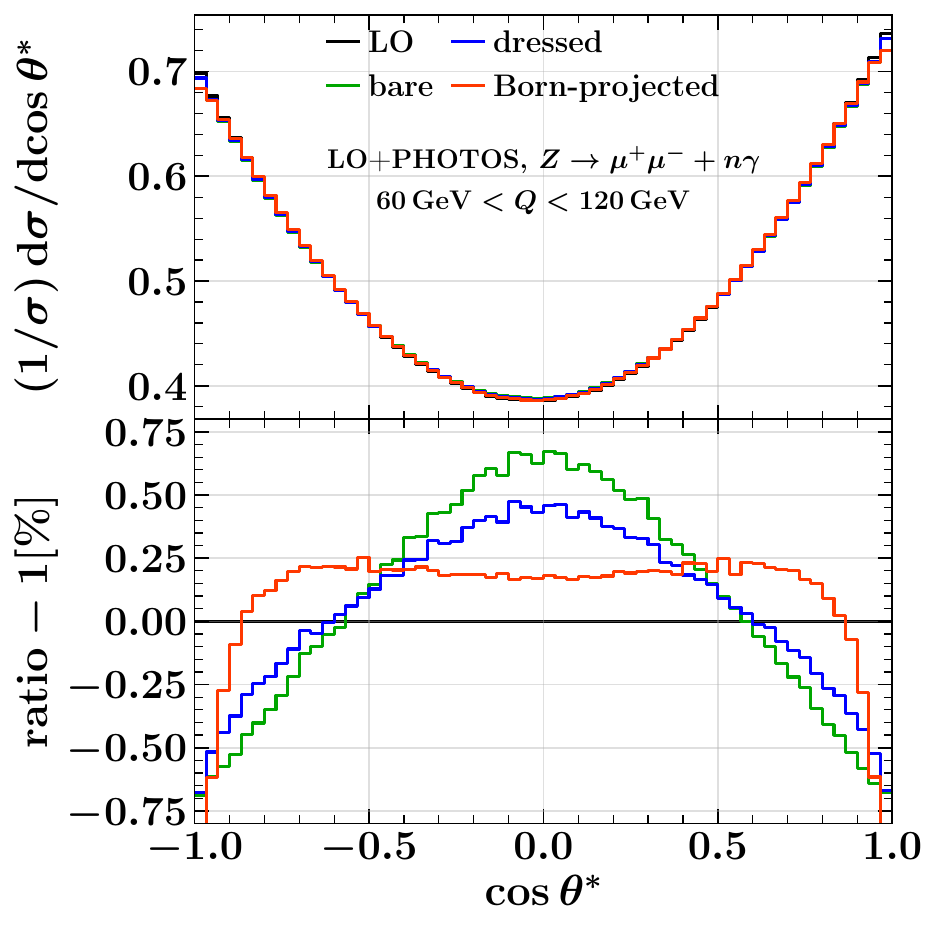}%
\hfill%
\includegraphics[width=0.5\textwidth]{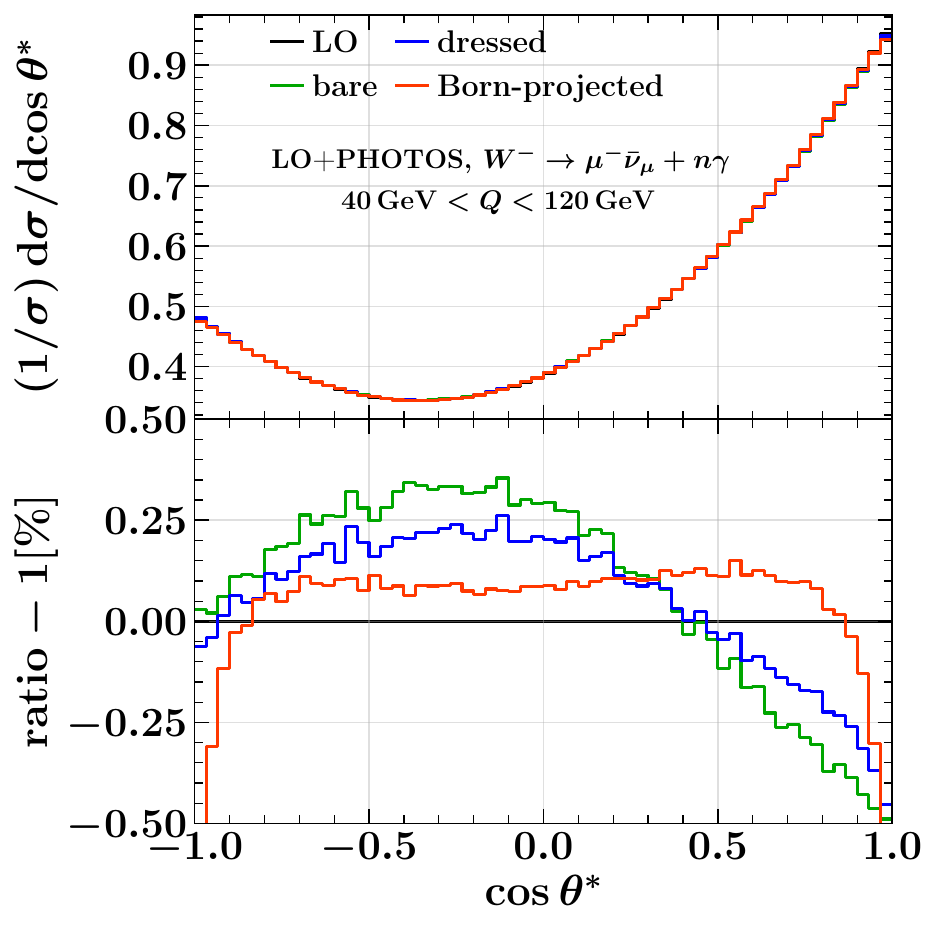}%
\caption{Distribution in the Collins-Soper angle $\theta^{*}$ at LO QED
(black) and after QED FSR for bare (green), dressed (blue), and Born-projected
(red) leptons for the $Z$ (left) and the $W$ (right).
The lower panels show the relative difference to the LO result.
}
\label{fig:costheta}
\end{figure}

We now compare the FSR effects for the different post-FSR lepton definitions for several
important differential distributions for both $Z$ and $W$ events.
The dilepton invariant mass, $m_{\ell\ell}$ and transverse momentum, $p_T^{\ell\ell}$,
are shown in \figs{mll_mu}{qT_mu}.
The single (charged) lepton transverse momentum, $p_T^\ell$, is shown in \fig{pT_mu}.
The Collins-Soper angle, $\theta^{*}$, and the associated
forward-backward asymmetry, $A_{\rm FB}$, are shown in \figs{costheta}{AFB}.

As already mentioned, \photos\ accurately models the effects of multiple photon emissions
without altering the total cross section, so it effectively computes the QED
corrections to the shape of the distributions. We therefore always show
normalized distributions (upper panels), where the normalization is the same LO total cross
section in all cases. We also show the difference to the LO QED result
(lower panels), which shows the QED FSR corrections predicted by \photos\
for a given leptonic observable obtained from a specific lepton definition.

The dilepton invariant-mass distribution in \fig{mll_mu} illustrates
the well-known kinematic effect already mentioned in \sec{bareDressed}.
Once photon radiation is included, the dilepton invariant mass for bare and dressed
leptons is no longer equal to the
Born-level invariant mass $Q$, which smears out the Breit-Wigner peak leading to
large relative corrections in the tails of $\ord{10\%}$ or more.
The size of this effect depends on how much momentum is carried away by photons
not clustered with the leptons. Hence,
it is largest for bare leptons and smaller but still sizeable for dressed
leptons. In contrast, for Born-projected leptons the dilepton invariant mass
by construction reproduces the boson invariant mass exactly.
Accordingly, there are no QED FSR corrections to the shape of their dilepton
distribution. This is confirmed in \fig{mll_mu}, where their result coincides
with the LO QED result.

\begin{figure}[t]
\includegraphics[width=0.5\textwidth]{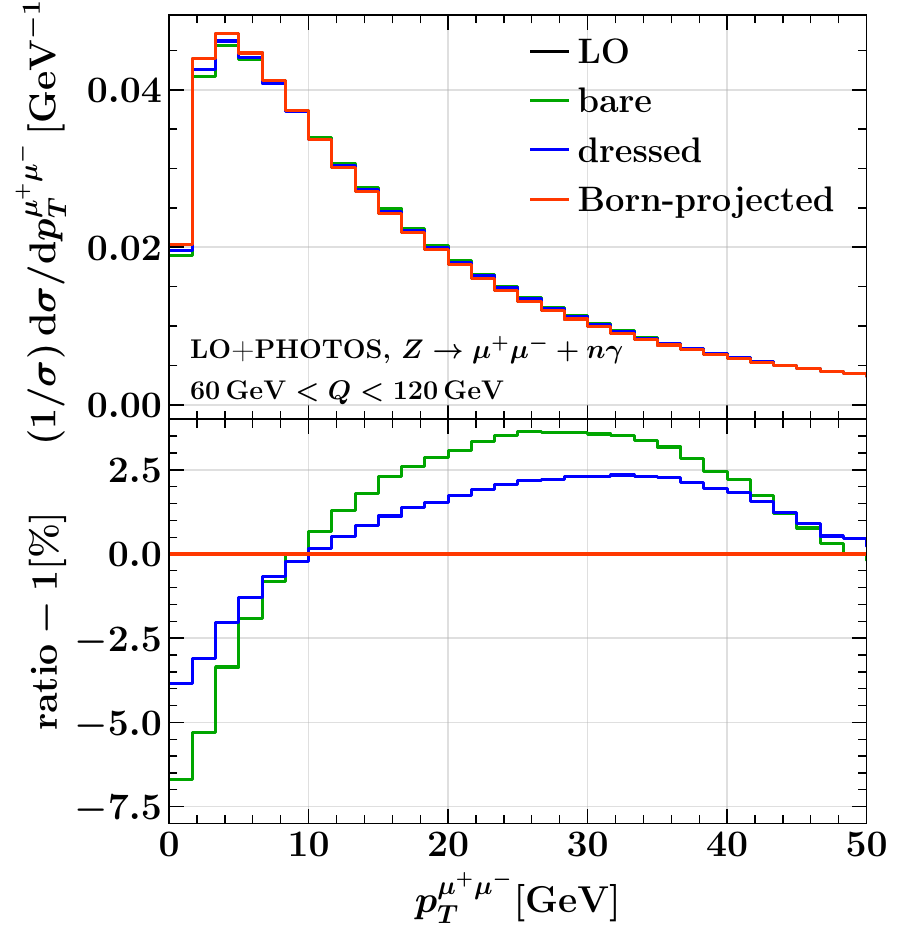}%
\hfill%
\includegraphics[width=0.495\textwidth]{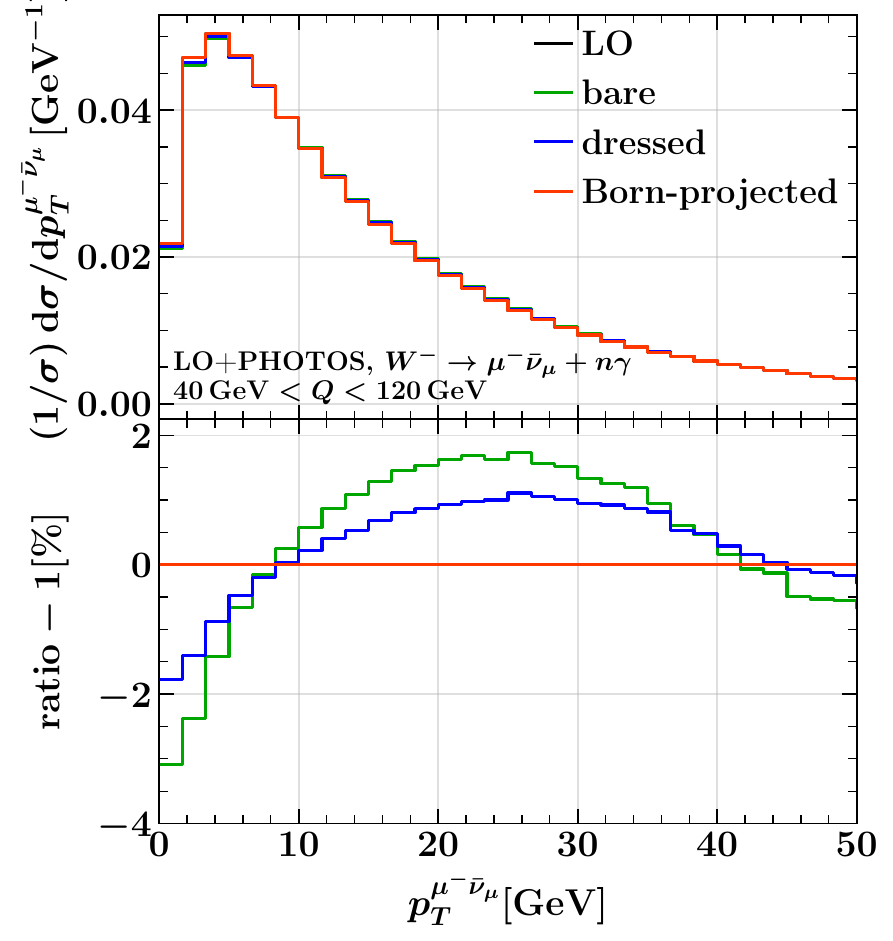}%
\caption{Dilepton $p_T$ distribution at LO QED (black) and after
QED FSR for bare (green), dressed (blue), and Born-projected (red) leptons
for the $Z$ (left) and the $W$ (right).
The lower panels show the relative difference to the LO result.
}
\label{fig:qT_mu}
\end{figure}

An analogous effect is observed for the dilepton $p_T$ distributions in \fig{qT_mu}.
Here, the dilepton $p_T$ differs from the vector-boson $q_T$ due to
the momentum carried away by unclustered FSR photons. This smears out the peak
leading to larger relative corrections above and below the peak. The overall
effect here is smaller than for the dilepton invariant mass because the latter
is much more strongly peaked. Nevertheless, the several-percent
corrections due to QED FSR effects observed for bare and dressed leptons are large
compared to the sub-percent level of theoretical precision for this distribution
desired by high-precision analyses.
In contrast, Born-projected leptons reproduce the boson $q_T$ exactly, so there
are no QED FSR corrections to the shape of their dilepton $p_T$ distribution.

So far, we considered dilepton distributions for which
the observed agreement between Born-projected leptons and LO QED is not
accidental but by construction. We next consider single-lepton observables, for
which also Born-projected leptons receive QED FSR corrections. It is worth
noting that these corrections in principle also depend on the specific Born
projection.

The charged-lepton $p_T$ distribution is shown in \fig{pT_mu} and
reflects the same general behavior already seen in \figs{matrix_born_Z}{matrix_born_W}.
Bare leptons are the most strongly affected by FSR corrections,
while for dressed leptons the corrections are half in size.
In contrast, for Born-projected leptons the corrections are an order of
magnitude smaller than for bare leptons.

We next consider the Collins-Soper angle, which describes the decay angle
of the $Z$ and $W$ bosons. It is defined explicitly as
\begin{align}
    \cos \theta^{*} = \frac{|p_{\ell \ell}^z|}{p_{\ell \ell}^z}
    \frac{2}{m_{\ell \ell} \sqrt{m^2_{\ell \ell} + p_{T, \ell \ell}^2}}
    \bigl(
        p^{+}_{\vphantom{\bar{\ell}} \ell} p^{-}_{\bar{\ell}}
        - p^{-}_{\vphantom{\bar{\ell}} \ell} p^{+}_{\bar{\ell}}
    \bigr) \, ,
\end{align}
where $p^{\pm}_i = 1 / \sqrt{2} (P^t_i \pm P^z_i )$, with
$i = \ell, \bar{\ell}$, $p_{\ell\ell} = P_\ell + P_{\bar\ell}$, and
$m_{\ell\ell}^2 = p_{\ell\ell}^2$.
Up to the sign $|p_{\ell \ell}^z| / p_{\ell \ell}^z$,
this expression returns the angle between $P_{\ell}$
and the $z$ axis in the \emph{dilepton} rest
frame (assuming that the leptons are massless).
For Born leptons, this expression is equivalent to the standard definition
of the Collins-Soper angle $\theta$ used in \sec{angular-decomp}, whereas for bare
and dressed leptons it provides an analogous angle in the dilepton frame.%
\footnote{%
    This angular variable is commonly used in the literature when
    studying QED corrections to Drell-Yan~\cite{Baur:1997wa, Armadillo:2024ncf},
    but it differs from older conventions used for $e^+e^-$
    collisions~\cite{Bohm:1989pb, Bardin:1990fu}.
}
The resulting angular distributions exhibit markedly different behaviors
in neutral- and charged-current Drell-Yan.
QED FSR induces a nontrivial angular dependence for bare leptons,
leading to noticeable distortions of the LO shape, which are again
somewhat mitigated for dressed leptons.
In contrast, Born-projected leptons yield a substantially flatter ratio over most
of the angular range,
with larger residual differences near $|\cos \theta^{*}| = 1$,
where small kinematic changes can induce sizeable migrations.

\begin{figure}[t]
\includegraphics[width=0.48\textwidth]{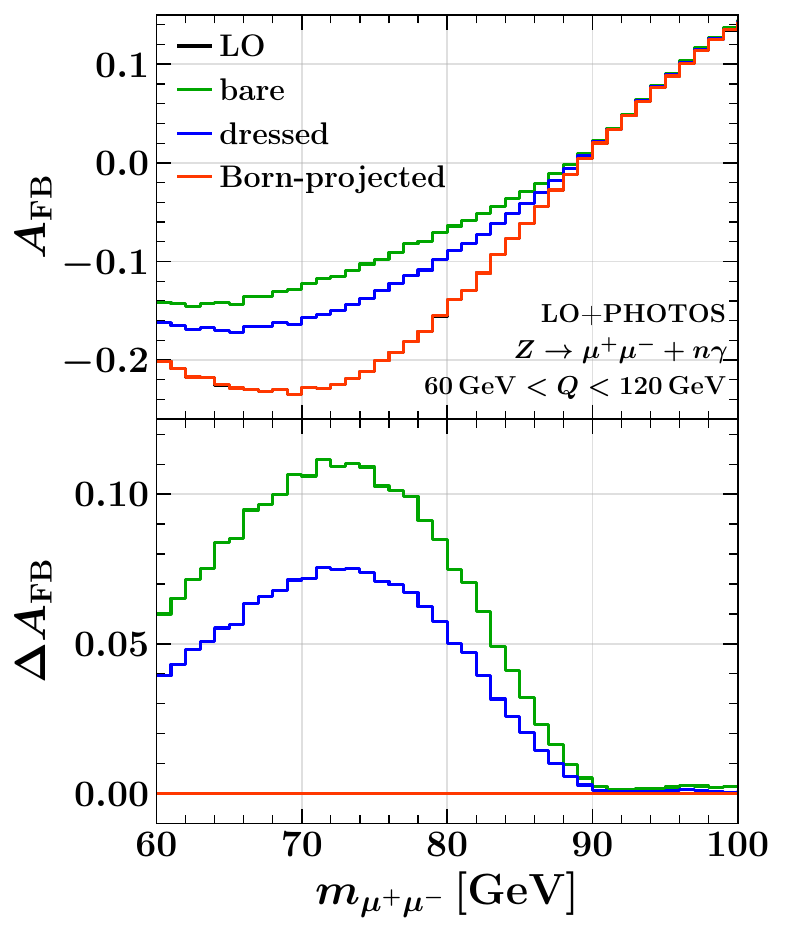}%
\hfill
\includegraphics[width=0.5\textwidth]{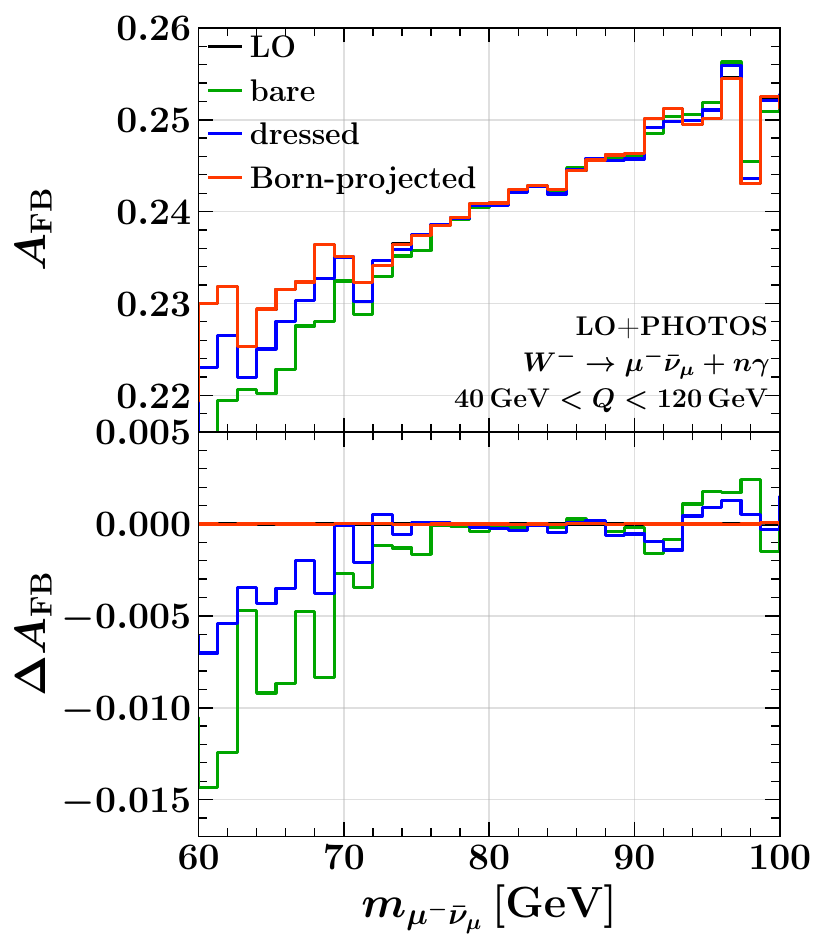}%
\caption{Forward-backward asymmetry as a function of the dilepton invariant mass
at LO QED (black) and after QED FSR for bare (green), dressed (blue), and
Born-projected (red) leptons for the $Z$ (left) and the $W$ (right). The lower
panels show the absolute difference to the LO result.
}
\label{fig:AFB}
\end{figure}

The dependence on the lepton definition is also visible in the forward-backward
asymmetry $A_{\rm FB}$, shown in \fig{AFB}. We define the asymmetry as
\begin{align} \label{eq:AFB}
    A_{\rm FB}(m_{\ell \ell})
    = \frac{\sigma_{\rm F}(m_{\ell \ell}) - \sigma_{\rm B} (m_{\ell \ell})}
    {\sigma_{\rm F}(m_{\ell \ell}) + \sigma_{\rm B}(m_{\ell \ell})} \, ,
\end{align}
where $\sigma_{\rm F}(m_{\ell \ell})$ (forward) is the cross section integrated over positive values
of $\cos \theta^{*}$, while $\sigma_{\rm B}(m_{\ell \ell})$ (backward) is obtained by integration
over negative values.
In each $m_{\ell \ell}$ bin, $\sigma_{\rm F,B}$ is the integral over the corresponding bin.
Therefore, $A_{\rm FB}$ is defined as the ratio of the two integrals.

The differences observed in \fig{AFB} can in principle arise from two different effects
that are important to distinguish.
On the one hand, different lepton definitions can lead to different values of the
$A_{\rm FB}$ observable itself. Since the forward and backward contributions are separated by the sign of
$\cos\theta^*$, QED FSR can affect the asymmetry by inducing
migrations across the boundary between the two regions.
The size of these migrations depends on the adopted lepton definition.
The Born-projected definition reduces the FSR-induced migrations in
$\cos\theta^{*}$ and, consequently, between the forward and backward regions.
This does not imply that the resulting $A_{\rm FB}$ necessarily coincides with
its Born-level value; rather, the forward-backward classification becomes less
sensitive to the kinematic modifications induced by photon radiation.

On the other hand, since $A_{\rm FB}$ is shown as a function of $m_{\ell \ell}$,
it is also affected by the fact that the dilepton invariant
mass depends on the lepton definition, as we have seen in \fig{mll_mu}.
We have checked that this second effect is by far the dominant one.%
\footnote{%
For the $Z$, no appreciable difference remains even for bare and dressed leptons
once the migrations in $m_{\ell\ell}$ are accounted for. This is because the $\cos\theta^*$
distribution is very symmetric around the forward-backward
boundary at $\cos\theta^* = 0$, so a comparable number of events end up
migrating from forward to backward and vice versa with no net change in the
$A_{\rm FB}$.
For the $W$, a small residual effect persists for bare and dressed leptons
because its $\cos\theta^*$ distribution is asymmetric around
$\cos \theta^* = 0$, and consequently, more events migrate from the forward to the backward region
than in the opposite direction, leading to a small systematic reduction of the
$A_{\rm FB}$.
}
This explains the sizeable corrections for bare
and dressed leptons visible in \fig{AFB}, while Born-projected leptons
reproduce the LO result perfectly.

To summarize our numerical studies, the impact of QED FSR strongly depends
on the lepton definition as well as on the leptonic observable under consideration.
While bare and dressed leptons are well-defined lepton definitions, they are
effectively very exclusive observables with respect to real photon radiation and
as a result suffer from enhanced QED FSR corrections. In contrast, Born-projected
leptons are inclusive in the photon emissions avoiding such large enhancements.
In particular, they exactly reproduce the underlying boson kinematics
such that dilepton observables receive no shape corrections from QED FSR.
These properties are vividly confirmed by our numerical results demonstrating
that Born-projected leptons can serve as a viable and theoretically well-defined
replacement of MC-Born leptons in practical applications.

\section{Analytical Calculation}
\label{sec:calculation}

In this section, we calculate the NLO QED corrections to the Born-projected
leptonic tensor for both neutral-current and charged-current Drell-Yan.

At tree level, the matrix elements for the vector-boson propagation and subsequent
decay $V \to L$ can be written as
\begin{equation}
    \M_{V \to L}^\mu
    = e \frac{P_V(q^2)}{q^2} \bar{u}(p_1) \gamma^\mu (v_V - a_V \gamma^5) v(p_2)
\end{equation}
where $P_V$ denotes the $V$-boson propagator,
\begin{equation}
    P_V(q^2) = \frac{q^2}{q^2 - m_V^2 + \img m_V \Gamma_V} \, ,
\end{equation}
and $v_V$ and $a_V$ denote the vector and axial-vector couplings
for the different bosons,
\begin{equation}
\begin{aligned}
    v_\gamma &= - Q_\ell\,,
    \qquad&
    a_\gamma &= 0\,,
    \\
    v_Z &= \frac{I^3_\ell - 2 Q_\ell s_W^2}{2 s_W c_W}\,,
    \qquad&
    a_Z &= \frac{I^3_\ell}{2 s_W c_W}\,,
    \\
    v_W &= a_W = \frac{1}{2 \sqrt{2} s_W}
    \, .
\end{aligned}
\end{equation}

Squaring the amplitude and summing over polarizations in the final state,
we get the differential leptonic tensor defined in \eq{leptonic-tensor},
\begin{equation}
    \L^{\mu \nu}_{VV'}(\{p_1, p_2\})
    = 4 e^2 \frac{P_V^*(q^2) P_{V'}(q^2)}{q^4} \big[
        \mathcal{C}^+_{VV'} (
            p_1^\mu p_2^\nu + p_1^\nu p_2^\mu - g^{\mu \nu} (p_1 \cdot p_2)
        )
        + \img \mathcal{C}^-_{VV'} \epsilon^{\mu \nu p_1 p_2}
    \big]
    \, ,
\end{equation}
with
\begin{equation}
    \mathcal{C}^+_{VV'} = v_V v_{V'} + a_{V} a_{V'} \, ,
    \qquad
    \mathcal{C}^-_{VV'} = v_V a_{V'} + v_{V'} a_V
    \, .
\end{equation}
As discussed in \sec{BPL-kinematics},
the Born projection at LO reduces to $P_1 = p_1 = \frac{Q}{2} (t + n)$,
$P_2 = p_2 = \frac{Q}{2} (t - n)$,
where we have used the massless version of \eq{born-momenta}.
The projected leptonic tensor is given by \eq{Fmunu_LO}
\begin{equation}
    F^{\mu \nu}_{VV'}(P_1, P_2)
    = \frac{1}{(2 \pi)^2}\, \L^{\mu \nu}_{VV'}(\{P_1, P_2\})\,
    \delta_+(P_1^2)\, \delta_+(P_2^2) \, ,
\end{equation}
which leads to the following form factors,
as defined in \eq{F-decomp}
\begin{equation} \label{eq:Fcoeff-Z-LO}
    F_{\pm, VV'}(q^2)
    = \mathcal{N}_{VV'}(q^2)\,q^2\, \mathcal{C}^\pm_{VV'} \,,
    \qquad
    F_{\spar, VV'} (q^2) = 0
    \, ,
\end{equation}
where
\begin{equation}
\mathcal{N}_{VV'}(q^2)= \frac{2 \alpha}{3} \frac{P_V^*(q^2) P_{V'}(q^2)}{q^4}
\,.\end{equation}

In this section we will provide the NLO corrections to these form factors.
Since our focus is on the use of Born-projected leptons,
which enter only in the calculation of real emissions,
we restrict our discussion to these
and provide only a minimal treatment of the virtual corrections.
We leave the complete calculation
of the NLO EW corrections to the form factors for a follow-up paper.

\subsection{Born Projection}

As introduced in \sec{thrust-proj}, we want to use a flavor-aware
thrust to project the final state into a Born configuration.
At NLO, our final state is $\ell^-(p_1) \ell^+(p_2) + \gamma(k)$.
Since all final-state particles are treated as massless, the standard flavor-blind
thrust axis is given by
\begin{equation}
    \vec{n}_L \propto
    \begin{cases}
        \hat{p}_1 \quad & E_1 = \max \{E_1, E_2, E_\gamma\} \\
        \hat{p}_2 \quad & E_2 = \max \{E_1, E_2, E_\gamma\} \\
        \hat{k}   \quad & E_\gamma = \max \{E_1, E_2, E_\gamma\} \\
    \end{cases}
    \, ,
\end{equation}
where the hat in $\hat{p}$ denotes a unit vector.
However, as mentioned before, the third case would result in one
Born-projected lepton being defined as the photon,
while the other is defined as the $\ell^+ \ell^-$ combination.
To avoid this unphysical projection,
we restrict ourselves to the first two cases for the flavor-aware
thrust axis, using the definition
\begin{equation}
    \vec{n}_L =
    \begin{cases}
        \hat{p}_1 & \quad E_1 \geq E_2 \\
        -\hat{p}_2 & \quad  E_2 \geq E_1 \\
    \end{cases}\, .
\end{equation}
The sign of the thrust axis is, of course, irrelevant.
Here, we fix the signs such that
$P_1 = \frac{Q}{2}(t + n_L)$ has the correct soft limit, $P_1 \to p_1$.
The process is, however, symmetric under the exchange of $\ell^+$ and $\ell^-$.
Consequently, the contributions from the two regions are identical,
and it is sufficient to consider the integral over the first region only.

For the charged current,
the final state is instead $\ell(p_1) \nu(p_2) + \gamma(k)$,
and the projection we proposed in \sec{thrust-proj} is given as
$\vec{n}_L = \hat{p}_1$ over the full phase space.
\\
We will thus assume $\vec{n}_L = \hat{p}_1$ for the rest of the section.

Since we are taking the leptons to be massless,
the real contributions are IR divergent.
We use dimensional regularization to regulate both IR
and UV divergences in this calculation.
Thus, we need the phase-space measure in $D = 4 - 2 \varepsilon$ dimensions.
Let us define, as customary,
$x_i = \frac{2}{Q} E_i$ as the energy fraction of particle $i$,
and parametrize $\vec{p}_1$
and $\vec{p}_2$ in spherical coordinates as follows:
\begin{equation}
\begin{aligned}
    \dd[D - 1]{\vec{p}_1} &
    = |\vec{p}_1|^{D - 2} \dd{|\vec{p}_1|} \dd{\Omega_{1}^{D - 2}},
    \\
    \dd[D - 1]{\vec{p}_2} &
    = |\vec{p}_2|^{D - 2} \sin[D - 3](\theta_{12})
    \dd{|\vec{p}_2|} \dd{\theta_{12}} \dd{\Omega_{2}^{D - 3}}
    \, ,
\end{aligned}
\end{equation}
where $\theta_{12}$ is the angle between $\vec{p}_1$ and $\vec{p}_2$.
Then the phase-space measure can be written as
\begin{equation} \label{eq:phase-space-measure}
    \dd{\Phi_3}(q^2)
    = \frac{
        q^{2}
    }{32 (2 \pi)^{5}} \biggl(\frac{8 \pi^2}{q^2} \biggr)^{2 \varepsilon}
    \frac{\dd{x_1} \dd{x_2}}{
        [(1 - x_1) (1 - x_2) (1 - x_3)]^\varepsilon
    } \dd{\Omega_{1}^{D - 2}} \dd{\Omega_{2}^{D - 3}}
    \, .
\end{equation}
The delta function in \eq{Fmunu_general},
which projects the leptonic tensor, can be rewritten as
\begin{equation} \label{eq:projection-delta}
    \Ddelta[D]{P_1 - \cP_1(\Phi_L)}
    = 8 \biggl(\frac{Q}{2} \biggr)^{2 \varepsilon} \Ddelta[D - 2]{
        \Omega - \Omega_1}
    \delta \bigl(P_1^2 \bigr) \delta \bigl(P_2^2 \bigr)
    \,,
\end{equation}
where $\hat\Omega(\Phi_L) = \Omega_1$.
Thus, the projection takes care of the integral over $\Omega_1$
and fixes the direction of $P_1$ to coincide with $\hat p_1$.

The momenta of the final-state particles are then given by
\begin{equation}
\begin{gathered}
    p_1^\mu = \frac{Q}{2} x_1 (t^\mu + n_L^\mu),
    \qquad
    p_2^\mu
    = \frac{Q}{2} x_2 (
        t^\mu + \cos(\theta_{12}) n_L^\mu + \sin(\theta_{12}) n_\perp^\mu
    ),
    \\
    k^\mu = q^\mu - p_1^\mu - p_2^\mu
    \, .
\end{gathered}
\end{equation}
The dependence on $\Omega_{2}$ enters exclusively through $n_\perp$,
so the integration over $\Omega_{2}$ can be performed straightforwardly.
We are therefore left with the integrations over the energy fractions $x_1$
and $x_2$.
For the $W$ decay, the resulting integral is
\begin{equation} \label{eq:ps-integral-W}
    F_{\pm\spar, WW}(q^2)
    = \int_0^1 \int_{1 - x_2}^1
    \frac{\dd{F_{\pm\spar, WW}}(q^2)}{\dd{x_1} \dd{x_2}} \dd{x_1} \dd{x_2}
    \, ,
\end{equation}
where the integration region covers the full phase space.
For the $Z$ decay, instead, we can exploit the symmetry
between the two phase-space regions and write
\begin{equation} \label{eq:ps-integral-Z}
    F_{\pm\spar, VV'}(q^2)
    = 2 \int_\frac{1}{2}^1 \int_{1 - x_2}^{x_2}
    \frac{\dd{F_{\pm\spar, VV'}}(q^2)}{\dd{x_1} \dd{x_2}} \dd{x_1} \dd{x_2}
    \, .
\end{equation}

\subsection{Real Contributions}

\subsubsection{Neutral Current}

\begin{figure}
    \centering
    \includegraphics{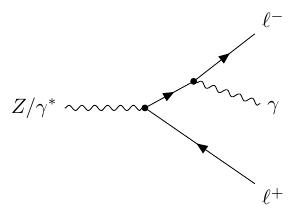}
    \hspace{20pt}
    \includegraphics{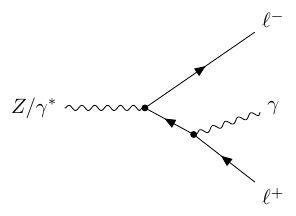}
    \caption{%
        Real-emission diagrams for neutral-current Drell-Yan
        $Z/\gamma^* \to \ell^- \ell^+$.%
    }
    \label{fig:Z-real}
\end{figure}

The real-emission diagrams for the neutral-current process are shown
in \fig{Z-real}.
The corresponding amplitude is
\begin{equation}
    \M_{V \to \ell \ell \gamma}^\mu
    = \frac{P_V(q^2)}{q^2} Q_\ell e^2 \epsilon_\alpha^*(k) \bar{u}(p_1) \Biggl(
        \frac{
            \gamma^\alpha (\s{k} + \s{p}_1) \gamma^\mu
        }{(k + p_1)^2}
        - \frac{
            \gamma^\mu (\s{k} + \s{p}_2) \gamma^\alpha
        }{(k + p_2)^2}
    \Biggr) (v_V - a_V \gamma^5) v(p_2)
    \, ,
\end{equation}
with $V, V' \in \{\gamma, Z\}$.
Combining the amplitude above with the phase-space measure in \eq{phase-space-measure}
and the projection defined in \eq{projection-delta},
the form factors can be obtained by integrating \eq{Fmunu_general}
over the real-emission phase space, following the procedure described in this section.
Further details of the integration are given in \app{integral-details}.

The resulting real-emission contributions to the three form factors are
\begin{align} \label{eq:Fcoef-Z-real}
    F_{+, VV'}^{\real}(q^2)
    &= \mathcal{N}_{VV'}(q^2) \frac{\alpha Q_\ell^2 q^2}{\pi} \, \mathcal{C}^+_{VV'} \biggl(
        \frac{4 \pi \mu^2}{q^2 e^{\gamma_E}}
    \biggr)^\varepsilon \biggl(
        \frac{1}{\varepsilon^2}
        + \frac{3}{2 \varepsilon}
        - \frac{7 \pi^2}{12}
        - \frac{17}{4}
        + 12 \ln 2
    \biggr)
    + \order{\varepsilon}
    \, ,
\nonumber \\
    F_{\spar, VV'}^{\real}(q^2)
    &= \mathcal{N}_{VV'}(q^2) \frac{\alpha Q_\ell^2 q^2}{\pi} \, \mathcal{C}^+_{VV'}
    \bigl(6 - 8 \ln 2 \bigr)
    + \order{\varepsilon}
    \, ,
\\
    F_{-, VV'}^{\real}(q^2)
    &= \mathcal{N}_{VV'}(q^2) \frac{\alpha Q_\ell^2 q^2}{\pi} \, \mathcal{C}^-_{VV'} \biggl(
        \frac{4 \pi \mu^2}{q^2 e^{\gamma_E}}
    \biggr)^\varepsilon \biggl(
        \frac{1}{\varepsilon^2}
        + \frac{3}{2 \varepsilon}
        - \frac{7 \pi^2}{12}
        + \frac{15}{4}
        + \ln 2
    \biggr)
    + \order{\varepsilon}
    \, . \nonumber
\end{align}

\subsubsection{Charged Current}

\begin{figure}
    \centering
    \includegraphics{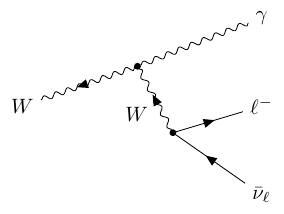}
    \hspace{20pt}
    \includegraphics{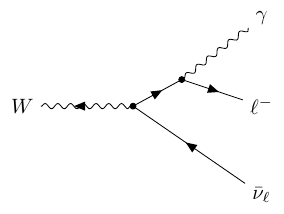}
    \caption{%
        Real-emission diagrams for massless charged-current Drell-Yan
        $W^- \to \ell^- \bar{\nu}_\ell$.%
    }
    \label{fig:W-real}
\end{figure}

The same analysis can be carried out for the charged-current case.
The corresponding diagrams are shown in \fig{W-real}
and the amplitude is
\begin{multline}
    \M^\mu_{W \to \ell \nu \gamma}
    = - \frac{P_W(q^2)}{q^2} \frac{e^2}{\sqrt{2} s_W} \epsilon_\alpha^*(k) \Biggl[
        \bar{u}(p_1) \gamma^\nu P_L v(p_2) \img D_{W, \nu \beta}(q - k)
        \mathcal{V}^{\mu \alpha \beta}(q, k) \\
        + Q_\ell \frac{
            \bar{u}(p_1) \gamma^\alpha (\s{k} + \s{p}_1)
            \gamma^\mu P_L v(p_2)
        }{(p_1 + k)^2}
    \Biggr]
    \, ,
\end{multline}
where
\begin{equation} \label{eq:non-abel-coupling}
    \mathcal{V}^{\mu \alpha \beta}(q, k)
    = g^{\mu \alpha}(q + k)^\beta
    + g^{\alpha \beta}(q - 2 k)^\mu
    + g^{\mu \beta} (k - 2 q)^\alpha \, ,
\end{equation}
\begin{equation} \label{eq:W-prop}
    D^{\nu \beta}_W(k)
    = \frac{-\img}{k^2 - m_W^2} \left(
        g^{\nu \beta} - (1 - \xi_W) \frac{k^\nu k^\beta}{k^2 - \xi_W m_W^2}
    \right) \, .
\end{equation}
In a general gauge, an additional diagram involving the Goldstone boson should
in principle be included.
Its coupling to the lepton is, however, proportional to the lepton mass
and therefore vanishes in the massless-lepton approximation adopted here.
For the same reason, the gauge-dependent term of the $W$ propagator of the first
diagram does not contribute.
Indeed,
\begin{equation}
    \bar{u}(p_1) (\s{q} - \s{k}) P_L v(p_2)
    = \bar{u}(p_1) (\s{p}_1 + \s{p}_2) P_L v(p_2)
    = \bar{u}(p_1) P_R \s{p}_2 v(p_2)
    = 0
    \, .
\end{equation}
Here we have used the anticommutativity of $\gamma^5$ to move the chiral
projector through the Dirac matrices.\footnote{%
	At NLO, this manipulation is sufficient for the present calculation,
	since no evanescent contributions associated with the treatment of
	$\gamma^5$ enter the result.%
}

An important difference with respect to the neutral-current case is that now
gauge invariance requires the $W$ decay to be evaluated
for a physical on-shell $W$. To see this explicitly,
the decay current $\M^{\mu \alpha}_{W \to \ell \nu \gamma}$ does not by itself
satisfy the electromagnetic Ward identity,
\begin{equation} \label{eq:ward-id-W}
    k_\alpha \M^{\mu \alpha}_{W \to \ell \nu \gamma}
    = \frac{q^\mu q^\alpha}{2 k \cdot q} \bar{u}(p_1) \gamma_\alpha P_L v(p_2)
    \, .
\end{equation}
The right-hand side is proportional to $q^{\mu}$ and therefore vanishes
once contracted with a physical on-shell $W$ polarization vector,
$q \cdot \epsilon(q) = 0$. Hence, we follow the standard pole approximation
for EW corrections, which in our case means the leptonic tensor is constructed
from the decay amplitude evaluated for an on-shell $W$, while the dependence on
the full off-shell virtuality $q^2$ of the intermediate $W$ boson is retained in
the propagator factor $P_W(q^2)$.

The real-emission diagrams for the $W$ boson decay
yield
\begin{align} \label{eq:Fcoef-W-real}
    F_{+, WW}^{\real}(q^2)
    &= \mathcal{N}_{WW}(q^2) \frac{\alpha m^2_W}{8 \pi s_W^2} \biggl(
        \frac{4 \pi \mu^2}{m^2_W e^{\gamma_E}}
    \biggr)^\varepsilon \biggl(
        \frac{1}{\varepsilon^2}
        + \frac{5}{2 \varepsilon}
        + \frac{569 - 55 \pi^2}{12}
    \biggr)
    + \order{\varepsilon}
    \, ,
\nonumber \\
    F_{\spar, WW}^{\real}(q^2)
    &= \mathcal{N}_{WW}(q^2) \frac{\alpha m^2_W}{8 \pi s_W^2} \biggl(
        \frac{8 \pi^2}{3} - 26
    \biggr)
    + \order{\varepsilon}
    \, ,
\\
    F_{-, WW}^{\real}(q^2)
    &= \mathcal{N}_{WW}(q^2) \frac{\alpha m^2_W}{8 \pi s_W^2} \biggl(
        \frac{4 \pi \mu^2}{m^2_W e^{\gamma_E}}
    \biggr)^\varepsilon \biggl(
        \frac{1}{\varepsilon^2}
        + \frac{5}{2 \varepsilon}
        - \frac{99 - 13 \pi^2}{12}
    \biggr)
    + \order{\varepsilon}
    \, .
\nonumber
\end{align}

As expected, the form factors contain infrared divergences,
with a double pole corresponding to soft and collinear divergences.
At this order, $F_{\spar}(q^2)$ receives its leading contribution and
does not yet contain IR divergences.
Finite physical results are obtained only after combining the real-emission
contributions with the corresponding virtual corrections.
Provided that the Born projection is defined in an infrared safe manner,
the combination should be finite.

\subsection{Virtual contribution}

\begin{figure}
\centering
\includegraphics{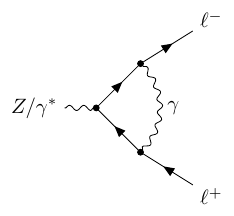}
\hspace{20pt}
\includegraphics{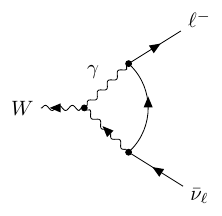}
\caption{%
    IR divergent virtual contributions for the neutral-
    and charged-current Drell-Yan.%
}
\label{fig:ZW-virt}
\end{figure}

Similar to the LO discussion, the Born projection for the
virtual corrections is trivial since they have Born-like final-state kinematics.
We therefore restrict the discussion here to the QED contribution, which contains
all infrared-divergent terms,
with the aim of showing explicitly the cancellation of the infrared poles
against the corresponding real-emission contributions.
The virtual diagrams generally also contain UV divergences, which
are removed by the appropriate counterterms.
In the following, we assume a renormalization scheme in which the
counterterms do not include additional IR poles.
Since our purpose here is solely to track the infrared singularity structure,
we omit the UV divergent terms
and the associated counterterms from the discussion.
This means that in the following,
the $\varepsilon$ poles denote only $\varepsilon_{\rm IR}$ poles,
we will keep the notation $\varepsilon$ for simplicity.

\subsubsection{Neutral Current}

The single virtual QED diagram for the neutral current is shown in \fig{ZW-virt} on the left.
The corresponding amplitude is given by
\begin{equation}
    \M^\mu_{V \to \ell \ell} = - e^3 Q_\ell^2 \int \frac{
        \bar{u}(p_1) \gamma^\alpha
        \s{l} \gamma^\mu (v_V - a_V \gamma^5)
        (\s{l} - \s{q}) \gamma^\beta v(p_2)
    }{l^2 (l - q)^2} D_{\gamma, \alpha \beta}(l - p_1)
    \frac{\dd[D]{l}}{(2 \pi)^D}
    \, ,
\end{equation}
where, again, $V, V' \in \{\gamma, Z\}$ and, analogous to \eq{W-prop},
\begin{equation} \label{eq:A-prop}
    D^{\alpha \beta}_\gamma(k)
    = \frac{-\img}{k^2} \left(
        g^{\alpha \beta} - (1 - \xi_\gamma) \frac{k^\alpha k^\beta}{k^2}
    \right) \, .
\end{equation}
Performing the loop integral and combining this with the LO amplitude,
we get the following corrections to the form factors:
\begin{align} \label{eq:Fcoef-Z-virt}
    F_{\pm, VV'}^{\virt}(q^2) &
    = \mathcal{N}_{VV'}(q^2) \frac{\alpha Q_\ell^2 q^2}{\pi}
    \, \mathcal{C}^\pm_{VV'} \biggl[
        \biggl(
        \frac{4 \pi \mu^2}{q^2 e^{\gamma_E}}
    \biggr)^\varepsilon \biggl(
        - \frac{1}{\varepsilon^2}
        - \frac{3}{2 \varepsilon}
        + \frac{7 \pi^2}{12}
        - 4
    \biggr) - \frac{\xi_\gamma}{2 \varepsilon} \biggr]
    + \order{\varepsilon}
    \, ,
\nn \\
    F_{\spar, VV'}^{\virt}(q^2) & = 0 \, .
\end{align}
The lepton self-energy also contains IR divergences.
Since they are not absorbed into the counterterms,
they remain in the residue of the renormalized lepton propagator at the pole.
The corresponding residue is
\begin{equation}
    R_{\ell \ell} = 1 + \xi_\gamma \frac{Q_\ell^2 \alpha}{4 \pi \varepsilon}
    \, ,
\end{equation}
modifying the Born form factors, \eq{Fcoeff-Z-LO}, to
\begin{equation} \label{eq:Fcoef-Z-born}
    F_{\pm, VV'}^{\born}(q^2)
    = \mathcal{N}_{VV'}(q^2)\, q^2
    \, \mathcal{C}^\pm_{VV'}\, R_{\ell \ell}^2
    = \mathcal{N}_{VV'}(q^2)\,q^2 \, \mathcal{C}^\pm_{VV'} \biggl(
        1 + \frac{Q_\ell^2 \alpha}{\pi} \frac{\xi_\gamma}{2 \varepsilon}
    \biggr)
    + \order{\varepsilon}
    \, ,
\end{equation}
which cancels the gauge-dependent infrared pole of the virtual contribution.

\subsubsection{Charged Current}

The same analysis can be carried out for the charged-current process.
In the massless-lepton limit, only a single virtual vertex
diagram contributes, shown in \fig{ZW-virt} on the right.
Working in a general gauge, its amplitude is
\begin{equation}
    \M_{W \to \ell \nu}^\mu
    = \frac{\img e^3 Q_\ell}{\sqrt{2} s_W} \int
    \mathcal{V}^{\mu \nu \lambda}(q, l)
    D_{\gamma, \alpha \nu}(l) D_{W, \beta \lambda}(l - q) \frac{
        \bar{u}(p_1) \gamma_\alpha (\s{p}_1 - \s{l}) \gamma_\beta P_L v(p_2)
    }{
        (l - p_1)^2
    } \frac{\dd[D]{l}}{(2 \pi)^D}
    \, ,
\end{equation}
where $\mathcal{V}$ and $D$ are given by \eqss{non-abel-coupling}{W-prop}{A-prop}.
Performing the loop integration and projecting onto the
corresponding form factors, we obtain the virtual corrections.
In contrast to the neutral-current case, however,
there is no unique separation of this contribution into
individually meaningful pure weak and QED parts.
We therefore compute only the infrared-singular diagrams,
since these are the relevant ones
for the cancellation against the real-emission contribution.
This subset of diagrams, however, is not UV finite or gauge invariant;
thus we will not show their finite contributions.

The IR divergent parts are
\begin{equation}
\begin{aligned}
    F_{\pm, WW}^{\virt}(q^2) &
    = \mathcal{N}_{WW}(q^2) \frac{\alpha m^2_W}{8 \pi s_W^2}
     \biggl[\biggl(
        \frac{4 \pi \mu^2}{m^2_W e^{\gamma_E}}
    \biggr)^\varepsilon \biggl(
        - \frac{1}{\varepsilon^2}
        - \frac{1}{\varepsilon}
    \biggr) - \frac{\xi_\gamma}{\varepsilon} \biggr]
    + \order{\varepsilon^0}
    \, ,
\\
    F_{\spar, WW}^{\virt}(q^2) & = 0 \, .
\end{aligned}
\end{equation}
As for the neutral-current case,
the self-energies have IR divergences that remain after the UV renormalization,
so they need to be included by the wave-function renormalization.
In this case, we need to account not only for the lepton wave function,
$R_{\ell \ell}$, but also for the $W$-boson wave function, $R_{WW}$.
The residues are given by
\begin{equation}
    R_{\ell \ell} = 1 + \xi_\gamma \frac{Q_\ell^2 \alpha}{4 \pi \varepsilon},
    \qquad
    R_{WW} = 1 + \frac{\alpha (\xi_\gamma - 3)}{4 \pi \varepsilon}
    \, ,
\end{equation}
leading to the following Born contribution:
\begin{align}
    F_{\pm, WW}^{\born}(q^2)
    &= \mathcal{N}_{WW}(q^2) \frac{m^2_W}{4 s_W^2} R_{\ell \ell} R_{WW}
\nonumber \\
    &= \mathcal{N}_{WW}(q^2) \frac{m^2_W}{4 s_W^2} \bigg[
        1 + \frac{\alpha}{\pi} \frac{(2 \xi_\gamma - 3)}{4 \varepsilon}
    \bigg]
    + \order{\varepsilon^0}
    \, .
\end{align}
Combining them with the virtual diagram, we obtain
\begin{equation}
    F_{\pm, WW}^{\born + \virt}(q^2)
    = \mathcal{N}_{WW}(q^2) \frac{m^2_W}{4 s_W^2} \biggl(
        1
        + \frac{\alpha}{2 \pi} \biggl[\biggl(
            \frac{4 \pi \mu^2}{m^2_W e^{\gamma_E}}
        \biggr)^\varepsilon \biggl(
            - \frac{1}{\varepsilon^2}
            - \frac{5}{2 \varepsilon}
        \biggr) \biggr]
    \biggr) + \order{\varepsilon^0}
    \, ,
\end{equation}
which cancels the IR divergence in \eq{Fcoef-W-real}.

\subsection{Final Results}

Combining our results for the neutral-current case, \eqss{Fcoef-Z-real}{Fcoef-Z-virt}{Fcoef-Z-born},
we obtain our final results for the leptonic form factors appearing in \eq{F-decomp}
including NLO QED corrections for $V, V' \in \{\gamma, Z\}$,
\begin{align}
    F_{+, VV'}(q^2)
    &= \mathcal{N}_{VV'}(q^2)\,q^2 \, \mathcal{C}^+_{VV'} \biggl[
        1
        + \frac{3 \alpha Q_\ell^2}{4 \pi} \bigl(16 \ln 2 - 11 \bigr)
    \biggr]
    \, ,
\nonumber \\
    F_{\spar, VV'}(q^2)
    &= \mathcal{N}_{VV'}(q^2)\,q^2 \, \mathcal{C}^+_{VV'}
    \frac{\alpha Q_\ell^2}{2 \pi}
    \bigl(12 - 16 \ln 2 \bigr)
    \, ,
\\
    F_{-, VV'}(q^2)
    &= \mathcal{N}_{VV'}(q^2)\,q^2 \, \mathcal{C}^-_{VV'} \biggl[
        1 + \frac{\alpha Q_\ell^2}{4 \pi} \bigl(4 \ln 2 - 1 \bigr)
    \biggr]
    \, .
\nonumber
\end{align}
As a cross-check, they reproduce the well-known
correction for the inclusive decay rate \cite{Albert:1979ix},
\begin{equation}
    F_{\incl, VV'}(q^2)
    = F_{+, VV'}(q^2) + \frac{3}{2} F_{\spar, VV'}(q^2)
    = \mathcal{N}_{VV'}(q^2) \, \mathcal{C}^+_{VV'} q^2 \bigg[
        1 + \frac{3 \alpha Q_\ell^2}{4 \pi}
    \bigg] \, .
\end{equation}

An important detail to mention is the renormalization scheme we use for the
electromagnetic coupling $\alpha$.
For the $\gamma^*$ case, we did not include any vacuum polarization diagrams
in the calculation for the virtual contributions.
These contributions are implicitly absorbed into the renormalized $\alpha$.
Therefore, the $\alpha$ we use is the effective coupling at the scale $Q$,
$\alpha \equiv \alpha(Q)$.
The case for the $Z$ is slightly different. We use the same definition of $\alpha$,
although there are no QED contributions to the vacuum polarization.
Therefore the value used for $\alpha$ is a priori still arbitrary and only fixed
once the full EW virtual corrections are included.
In other words, the renormalization scheme we use for $\alpha$
is implicitly defining the exact way the EW NLO contributions are separated
into QED and purely weak ones.

The same form factors can be used to determine the
NLO QED correction induced by final-state radiation on
the forward-backward asymmetry.
Substituting the cross section from
\eq{angular-decomp-generalized} into the definition \eq{AFB},
the asymmetry can be written as
\begin{equation}
    A_{\rm FB}(q)
    = \frac{3}{8} A_4 (q)
    = \frac{3}{8} 
        \frac{\sigma_{4}(q)}{\sigma_{\rm incl}(q)}
    \, .
\end{equation}
Using \eq{sigma_i}, we can further rewrite it as
\begin{equation}
    A_{\rm FB}(q)
    = \frac{3}{8} \frac{\sum_{V, V'} W_{4, VV'}(q) F_{-, VV'}(q^2)}{
        \sum_{V, V'} W_{\incl, VV'}(q) F_{\incl, VV'}(q^2)
    }
    \, .
\end{equation}
Finally, since the QED final-state radiation
corrections factorize universally from the production process,
the asymmetry can be expressed directly in terms of its LO value
\begin{equation}
    A_{\rm FB}^{\rm NLO_{FSR}}(q)
    = A_{\rm FB}^{\rm LO_{QED}}(q) \bigg[
        \frac{
            4 \pi + \alpha Q_\ell^2 (4 \ln 2 - 1)
        }{4 \pi + 3 \alpha Q_\ell^2}
    \bigg]
    = A_{\rm FB}^{\rm LO_{QED}}(q) \bigg[
        1 - \frac{\alpha Q_\ell^2}{\pi} \bigl(1 - \ln 2 \bigr)
    \bigg]
    \, .
\end{equation}
While EW corrections to the $A_{\rm FB}$
have been computed using numerical methods
\cite{Baur:2001ze, Armadillo:2024ncf}, using Born-projected leptons we are able
to obtain a simple analytic result for the QED FSR corrections to the
forward-backward asymmetry.

\section{Conclusions}
\label{sec:conclusions}

Drell-Yan is among the most precisely measured processes at the LHC,
and the increasing experimental and theoretical precision makes the consistent
combination of the highest available resummed$+$fixed-order QCD predictions with
EW and QCD$\times$EW corrections increasingly important.
In particular, QED radiation from the final-state leptons represents one of
the dominant EW effects due to its direct impact on the definition of experimentally
reconstructed leptonic observables.

EW corrections generally spoil the strict separation between production and decay
dynamics and the angular decomposition, which are at the backbone of the
theoretical modeling in many high-precision experimental analyses of Drell-Yan.
We have presented a general framework for consistently incorporating EW corrections
to production and decay into the factorized description commonly adopted in
precision QCD calculations of the production process.
The two basic ingredients are the standard pole approximation for EW corrections
combined with the notion of Born-projected leptons.
This allows the production of the vector boson and its subsequent EW decay to be treated as
separate building blocks, while preserving the angular decomposition
needed to retain the full spin correlations and kinematic dependence of the process.
We also discussed the remaining sources of nonfactorizable corrections,
and how they can be systematically included as small corrections once they become relevant.

One of the key features of Born-projected leptons is that they allow us to
generalize the LO notion of the angular decomposition
to radiative final states and, more generally, to higher orders
in EW perturbation theory. 
The resulting angular coefficients have a precise perturbative
definition even in the presence of FSR.
This feature is particularly relevant from the experimental point of view.
Angular coefficients and related observables are routinely extracted using
MC-Born leptons that rely on pre-FSR Monte Carlo information. As we have discussed,
this is primarily due to practical necessities but it comes at the high price
of rendering further theoretical interpretation or systematic improvements
beyond LO EW extremely difficult, if not impossible.

In contrast, Born-projected leptons provide a theoretically
well-defined post-FSR lepton definition. Formally, they can be considered
as well-defined pseudo-observables that preserve the kinematic interpretation
of Born-level observables.
They therefore provide a natural interface between theory predictions and experimental
analyses, independently of a specific Monte Carlo, offering
a drop-in replacement for MC-Born leptons with the same practical
advantages but in addition a well-defined theoretical interpretation.

We applied our framework to the QED FSR corrections to the leptonic final state.
We studied a specific definition of Born-projected leptons for both neutral- and
charged-current Drell-Yan processes. We investigated their performance for
several key Drell-Yan observables in the presence of multi-photon
radiation using \photos, demonstrating that the sizeable
distortions induced by QED FSR effects that are common for bare or dressed
leptons are absent for Born-project leptons.

We also derived analytical results for the NLO QED corrections to all
angular coefficients including the forward-backward asymmetry.
This illustrates how Born-projected leptons allow
QED FSR effects to be treated analytically for arbitrary leptonic observables
while at the same time retaining the full dependence on the vector-boson kinematics.
These results can also provide a reference baseline for studying alternative lepton
definitions and their associated FSR corrections.
The inclusion of other EW corrections and the combination with higher-order QCD
corrections on the production side are natural next steps,
which we leave to future work.

In summary, we hope that Born-projected leptons will become a common
theoretical and experimental interface in future precision measurements and
interpretations in Drell-Yan. Furthermore, the basic ideas developed here can
also be applied to other more complicated color-singlet processes, e.g., to
diboson processes by using suitably defined Born-projected leptons for each boson
in conjunction with the double-pole approximation for EW corrections.


\acknowledgments
This project has received funding from the European Research Council (ERC)
under the European Union's Horizon 2020 research and innovation programme
(Grant agreement No. 101002090 COLORFREE) and from the Deutsche
Forschungsgemeinschaft (DFG, German Research Foundation) under Germany’s
Excellence Strategy -- EXC 2121 ``Quantum Universe'' -- 390833306.

We thank the Erwin-Schrödinger International Institute for Mathematics
and Physics at the University of Vienna for partial
support during the Programme ``New Paradigms for Harnessing
Quantum Field Theory at Colliders'', July 27 - August 28, 2026.

\appendix

\section{Integration of the Real-Emission Contribution}
\label{app:integral-details}

In this appendix,
we provide further details on the evaluation of the integrals over $x_1$
and $x_2$ appearing in \eq{ps-integral-W} and \eq{ps-integral-Z}.
The strategy used is essentially the same for the neutral- and charged-current cases,
with only minor differences arising from the corresponding integrands and integration limits.

We begin with neutral-current Drell-Yan production.
The integrand can be written in the form
\begin{equation*}
    \frac{\dd{F_{\pm\spar, VV'}}}{\dd{x_1} \dd{x_2}}
    \sim \frac{g(x_1, x_2; \varepsilon)}{
        (1 - x_1)^{1 + \varepsilon}(1 - x_2)^{1 + \varepsilon}
    }
    \, ,
\end{equation*}
where the integration region, as defined in
\eq{ps-integral-Z}, is given by
\begin{equation*}
    R
    = \left\{
        (x_1, x_2) \, \middle|\,
        \tfrac{1}{2} \leq x_1 \leq 1, \ 1 - x_1 \leq x_2 \leq x_1
    \right\}
    \, .
\end{equation*}
The integrand has a collinear singularity at $x_1 = 1$,
corresponding to a photon emitted collinear to $p_2$.
In addition, it has a singularity at $x_1 = x_2 = 1$,
corresponding to a soft-photon emission.
To isolate these singularities, the integral can be decomposed as
\begin{equation*}
    I(\varepsilon)
    = \int_R \frac{g(x_1, x_2; \varepsilon)}{
        (1 - x_1)^{1 + \varepsilon}(1 - x_2)^{1 + \varepsilon}
    } \dd{x_1} \dd{x_2}
    = c_0(\varepsilon) I_0(\varepsilon)
    + c_1(\varepsilon) I_1(\varepsilon)
    - c_2(\varepsilon)
    + c_3(\varepsilon)
    \, ,
\end{equation*}
where the integrals $I_0$ and $I_1$ are independent of the specific function $g$;
\begin{align*}
    I_0(\varepsilon)
    &= \int_R \frac{1}{
        (1 - x_1)^{1 + \varepsilon}(1 - x_2)^{1 + \varepsilon}
    } \dd{x_1} \dd{x_2} \nonumber \\
    &= \frac{-1}{2 \varepsilon^2} \Bigl(
        4^\varepsilon
        + 2 \varepsilon B_{\frac{1}{2}}(-\varepsilon, 1 - \varepsilon)
    \Bigr) 
    = \frac{1}{2 \varepsilon^2} - \frac{\pi^2}{12} + \order{\varepsilon}
    \, , \\
    I_1(\varepsilon)
    &= \int_{\frac{1}{2}}^{1} \frac{1}{(1 - x_1)^{1 + \varepsilon}} \dd{x_1}
    = - \frac{2^\varepsilon}{\varepsilon}
    = \frac{-1}{\varepsilon} - \ln 2 + \order{\varepsilon}
    \, .
\end{align*}
The dependence on $g$ is instead contained in the functions $c(\varepsilon)$,
\begin{align*}
    c_0(\varepsilon) &= g(1, 1; \varepsilon) \\
    c_1(\varepsilon)
    &= \int_0^1 \frac{
        g(1, x_2; \varepsilon) - g(1, 1; \varepsilon)
    }{(1 - x_2)^{1 + \varepsilon}} \dd{x_2} \\
    c_2(\varepsilon)
    &= \int_{R^c} \frac{g(1, x_2; \varepsilon) - g(1, 1; \varepsilon)}{
        (1 - x_1)^{1 + \varepsilon}(1 - x_2)^{1 + \varepsilon}
    } \dd{x_1} \dd{x_2} \\
    c_3(\varepsilon)
    &= \int_R \frac{g(x_1, x_2; \varepsilon) - g(1, x_2; \varepsilon)}{
        (1 - x_1)^{1 + \varepsilon}(1 - x_2)^{1 + \varepsilon}
    } \dd{x_1} \dd{x_2}
    \, ,
\end{align*}
where $R^c$ denotes the complement of the physical integration region
$[\tfrac{1}{2}, 1] \! \times \![0, 1] - R$.
This decomposition is valid for an arbitrary function $g$, provided that the corresponding
functions $c(\varepsilon)$ are well defined.
For the specific integrands encountered
in the present calculation,
these functions are analytic.
They can therefore be expanded in
$\varepsilon$ before performing the remaining integrations, considerably simplifying their evaluation.
For the $F_+$ component, the corresponding integral is
\begin{align*}
    g_+(x_1, x_2; \varepsilon)
    = \frac{e^{\varepsilon \gamma_E}}{\Gamma(1 - \varepsilon)} \frac{1}{
        x_{1}^{2} (1 - x_{3})^{\varepsilon}
    } \bigl( &
        6 (1 - x_{2})^{2}
        - 6 x_{1} (2 - x_{2}) (1 - x_{2})
        + x_{1}^{4} \\&
        + x_{1}^{2} (6 (1 - x_2) + x^2_{2})
        - \varepsilon (2 - x_{1} x_{3} - 2 x_{2})^{2}
    \bigr)
    \, ,
\end{align*}
where we remind the reader that $x_3 = 2 - x_1 - x_2$.
This leads to the coefficients
\begin{align*}
    c_0(\varepsilon)
    &= 2 - \frac{\pi^2}{6} \varepsilon^2 + \order{\varepsilon^3} \\
    c_1(\varepsilon)
    &= - \frac{3}{2}
    + \varepsilon \biggl(\frac{\pi^2}{3} - \frac{7}{2} \biggr)
    + \order{\varepsilon^2} \\
    c_2(\varepsilon) &= - \frac{3}{2} + \order{\varepsilon} \\
    c_3(\varepsilon) &= \frac{42 \ln 2 - 37}{4} + \order{\varepsilon}
    \, ,
\end{align*}
which yields
\begin{equation*}
    I_+(\varepsilon)
    = \frac{1}{\varepsilon^2}
    + \frac{3}{2 \varepsilon}
    - \biggl(\frac{17}{4} + \frac{7 \pi^2}{12} - 12 \ln 2 \biggr)
    + \order{\varepsilon}
    \, ,
\end{equation*}
corresponding to the first expression in \eq{Fcoef-Z-real}.\\
Similarly, for the $F_-$ component, the
corresponding function is
\begin{align*}
    g_-(x_1, x_2; \varepsilon)
    =
    - \frac{e^{\varepsilon \gamma_E}}{\Gamma(2 - \varepsilon)}
    \frac{1}{x_1 (1 - x_3)^{\varepsilon}} \bigl(
        & 2(1 - x_2) x_2 - x_1 (2 - x_2) x_2 - x_1^3 \\&
        - 2 \varepsilon (
            1 - x_1 (3 - (2 - x_1) x_1) + (2 - x_1) x_1 x_2 - x_2^2
        ) \\&
        + \varepsilon^2 x_3 (2 - x_1 (4 - x_1 - 3 x_2) - 2 x_2)
    \bigr)
    \, ,
\end{align*}
leading to the coefficients
\begin{align*}
    c_0(\varepsilon)
    &= 2 - \frac{\pi^2}{6} \varepsilon^2 + \order{\varepsilon^3} \\
    c_1(\varepsilon)
    &= - \frac{3}{2}
    + \varepsilon \biggl(\frac{\pi^2}{3} - \frac{7}{2} \biggr)
    + \order{\varepsilon^2} \\
    c_2(\varepsilon) &= - \frac{3}{2} + \order{\varepsilon} \\
    c_3(\varepsilon) &= - \frac{2 \ln 2 + 5}{4} + \order{\varepsilon}
    \, .
\end{align*}
The integral for the $F_-$ component then evaluates to
\begin{equation*}
    I_-(\varepsilon)
    = \frac{1}{\varepsilon^2}
    + \frac{3}{2 \varepsilon}
    + \biggl(\frac{15}{4} - \frac{7 \pi^2}{12} + \ln 2 \biggr)
    + \order{\varepsilon}
    \, ,
\end{equation*}
reproducing the expression in \eq{Fcoef-Z-real}.

The charged-current process can be treated following the same strategy.
The main difference is that the corresponding integrand takes the form
\begin{equation*}
    \frac{\dd{F_{\pm\spar, WW}}}{\dd{x_1} \dd{x_2}}
    \sim \frac{g(x_1, x_2; \varepsilon)}{
        (1 - x_1)^{-1 + \varepsilon}(1 - x_2)^{1 + \varepsilon}
        (x_1 + x_2 - 2)^2
    }
    \, ,
\end{equation*}
and the integration extends over the full phase space
\begin{equation*}
    R
    = \left\{
        (x_1, x_2) \, \middle|\, 0 \leq x_1 \leq 1, \ 1 - x_1 \leq x_2 \leq 1
    \right\}
    \, .
\end{equation*}
In this case, the integrand develops a collinear singularity at $x_2 = 1$,
corresponding to photon emission collinear to the charged lepton, as well as
a singularity at $x_1 = x_2 = 1$.
As in the neutral-current case, the integral can be decomposed as
\begin{align*}
    I(\varepsilon) &
    = \int_R \frac{g(x_1, x_2; \varepsilon)}{
        (1 - x_1)^{-1 + \varepsilon}(1 - x_2)^{1 + \varepsilon}
        (x_1 + x_2 - 2)^2
    } \dd{x_1} \dd{x_2} \\&
    = c_0(\varepsilon) I_0(\varepsilon)
    + c_1(\varepsilon) I_1(\varepsilon)
    - c_2(\varepsilon)
    + c_3(\varepsilon)
\end{align*}
with
\begin{align*}
    I_0(\varepsilon) &
    = \int_R \frac{1}{
        (1 - x_1)^{-1 + \varepsilon}(1 - x_2)^{1 + \varepsilon}
        (x_1 + x_2 - 2)^2
    } \dd{x_1} \dd{x_2} \\&
    = \int_0^1 \int_0^1 \frac{u(v - 1)^2}{
        (u^2 v (1 - v))^{1 + \varepsilon}
    } \dd{u} \dd{v}
    = - \frac{
        \Gamma(2 - \varepsilon) \Gamma(-\varepsilon)
    }{2 \varepsilon \Gamma(2 - 2 \varepsilon)}
    = \frac{1}{2 \varepsilon^2}
    + \frac{1}{2 \varepsilon}
    + \frac{12 - \pi^2}{12}
    + \order{\varepsilon}
    \, ,
\end{align*}
\begin{equation*}
    I_1(\varepsilon)
    = \int_0^1 \frac{1}{(1 - x_2)^{1 + \varepsilon}} \dd{x_2}
    = - \frac{1}{\varepsilon}
\end{equation*}
and
\begin{align*}
    c_0(\varepsilon) &= g(1, 1; \varepsilon) \\
    c_1(\varepsilon)
    &= \int_0^1 \frac{
        g(x_1, 1; \varepsilon) - g(1, 1; \varepsilon)
    }{(1 - x_1)^{1 + \varepsilon}} \dd{x_1} \\
    c_2(\varepsilon)
    &= \int_{R^c} \frac{g(x_1, 1; \varepsilon) - g(1, 1; \varepsilon)}{
        (1 - x_1)^{1 + \varepsilon}(1 - x_2)^{1 + \varepsilon}
    } \dd{x_1} \dd{x_2} \\
    c_3(\varepsilon)
    &= \int_R \frac{g(x_1, x_2; \varepsilon) - g(1, 1; \varepsilon)}{
        (1 - x_1)^{-1 + \varepsilon}(1 - x_2)^{1 + \varepsilon}(x_1 + x_2 - 2)^2
    }
    - \frac{g(x_1, 1; \varepsilon) - g(1, 1; \varepsilon)}{
        (1 - x_1)^{1 + \varepsilon}(1 - x_2)^{1 + \varepsilon}
    } \dd{x_1} \dd{x_2}
    \, ,
\end{align*}
where, as before, the complementary region is defined by $R^c = [0, 1] \! \times \![0, 1] - R$.

\addcontentsline{toc}{section}{References}
\bibliographystyle{jhep}
\bibliography{scetlib, refs}

\end{document}